\documentclass[a4paper,11pt]{article}

\usepackage{jheppub} 

\usepackage[T1]{fontenc} 
\usepackage{slashed}
\usepackage{cancel}
\usepackage{lipsum}
\usepackage{graphicx}
\usepackage{dcolumn}
\usepackage{bm}
\usepackage[dvipsnames,usenames]{xcolor}
\usepackage{amsmath}
\usepackage{amssymb} 
\usepackage{hyperref}
\usepackage{bbold}
\usepackage{algpseudocode}
\usepackage{mathtools}
\usepackage{multirow}
\usepackage{caption}
\usepackage{subcaption}
\usepackage[compat=1.1.0]{tikz-feynman}

\DeclareMathOperator\arctanh{arctanh}

\DeclareMathOperator\PolyLog{Li_{2}}

\newcommand{\fd}[3]{\begin{subfigure}[b]{#1\textwidth}\centering\input{diagramsalpha2/#2}\caption{#3}\end{subfigure}}
\newcommand{\nc}{\newcommand}
\newcommand{\rc}{\renewcommand}
\nc{\bfx}{{\bf x}}
\nc{\bfy}{{\bf y}}
\nc{\bfz}{{\bf z}}
\nc{\bfxh}{{\bf \hat{x}}}
\nc{\bfyh}{{\bf \hat{y}}}
\nc{\bfzh}{{\bf \hat{z}}}
\nc{\bfj}{{\bf j}}
\nc{\bfr}{{\bf r}}
\nc{\bfR}{{\bf R}}
\nc{\bfk}{{\bf k}}
\nc{\bfq}{{\bf q}}
\nc{\bfp}{{\bf p}}
\nc{\bfv}{{\bf v}}
\nc{\bfvh}{{\bf \hat{v}}}
\nc{\bfqh}{{\bf \hat{q}}}

\nc{\mel}[3]{\langle #1 | #2 | #3 \rangle}
\nc{\rme}[1]{\lange || #1 || \rangle}
\nc{\nuc}[2]{^{#1}{\rm #2}}
\nc{\me}[1]{\mel{\nuc{6}{Li}}{#1}{\nuc{6}{He}}}
\nc{\mee}[1]{\mel{\nuc{6}{Li},10}{#1}{\nuc{6}{He},00}}
\nc{\ord}[1]{\mathcal{O}(#1)}
\rc{\Re}{{\rm Re}}
\rc{\Im}{{\rm Im}}

\renewcommand{\Re}{{\rm Re}}
\renewcommand{\Im}{{\rm Im}}
\DeclareMathOperator{\Li}{Li_2}
\newcommand{\Lam}{\Lambda_\beta}
\newcommand{\lE}{\ell_{\bar E}}
\newcommand{\vm}{v_{-1}}

\allowdisplaybreaks[4]

\newcommand{\hpl}[2]{H_{#1}\left( #2\right)}

\preprint{ZU-TH 53/26}

\title{\boldmath
$\mathcal{O}(\alpha^2)$ ultrasoft-photon corrections to neutron and nuclear beta decays}

\author[a,b]{\`O. L. Crosas}
\author[c]{E. Mereghetti}

\affiliation[a]{Physik-Institut, Universität Zürich, Winterthurerstrasse 190, CH-8057 Zürich, Switzerland}
\affiliation[b]{PSI Center for Neutron and Muon Sciences, 5232 Villigen PSI, Switzerland}
\affiliation[c]{Theoretical Division, Los Alamos National Laboratory, Los Alamos, NM 87545, USA }

\emailAdd{oscar.laracrosas@physik.uzh.ch}
\emailAdd{emereghetti@lanl.gov}

\abstract{
We calculate $\mathcal{O}(\alpha^2)$ radiative corrections to neutron and superallowed nuclear $\beta$ decays from low-energy virtual and real photons, in a heavy-particle effective field theory (EFT) with nucleon or nuclear degrees of freedom. We obtain corrections to the decay rate, the electron energy spectrum, the electron-neutrino correlation $a$ and, for the neutron, the beta asymmetry $A$, as functions of the electron energy. The virtual-virtual diagrams, the soft limit of real-virtual and the double-soft limit of real-real emission are given in closed form in terms of harmonic polylogarithms of weight up to four. The remaining contributions, with at least one hard photon or, where energetically allowed, emission of an $e^+e^-$ pair, are provided numerically. Our results reproduce the known $\mathcal{O}(\alpha^2 Z)$ corrections in the same formalism and agree with the recent $\mathcal{O}(\alpha^2)$ calculation of the rate and spectrum by Cao et al. At the accuracy required by tests of Cabibbo-Kobayashi-Maskawa unitarity, $\mathcal{O}(\alpha^2 Z)$ corrections are important even for neutron decay, where $Z=1$, while the remaining $\mathcal{O}(\alpha^2)$ corrections affect $V_{ud}$ at the $\sim 10^{-5}$ level. For the $\beta$-$\nu$ correlation we account for the reconstruction of the neutrino momentum from the recoiling proton or nucleus. The $\mathcal{O}(\alpha^2 Z)$ corrections to the correlations become relevant once their relative experimental precision reaches $0.05\%$, while the genuinely new $Z$-independent corrections shift $A$ and $a$ by about $10^{-5}$, well below experimental goals. The largest missing corrections now arise at $\mathcal{O}(\alpha^3 Z^2)$ or at $\mathcal{O}(\alpha)$ times higher orders in the heavy-particle EFT expansion, and the framework presented here can be extended to include them.

}

\begin{document} 
\maketitle
\flushbottom

\section{Introduction}

Low-energy precision tests of the Standard Model (SM) provide a very powerful tool to look for physics beyond 
the Standard Model, that can compete with direct searches at high energy colliders. 
Tests of the unitarity of the Cabibbo-Kobayashi-Maskawa (CKM) quark mixing matrix 
\cite{Cabibbo:1963yz,Kobayashi:1973fv} have historically played an important role in this context~\cite{Czarnecki:2004cw,Towner:2010zz,ParticleDataGroup:2024cfk, Hocker:2001xe,UTfit:2005ras,Seng:2018yzq,Seng:2018qru,Hardy:2020qwl,Cirigliano:2022yyo}.  
For first-row unitarity tests,
the $V_{ud}$ and $V_{us}$ 
elements are currently determined from neutron and nuclear $\beta$ decays, and from the decays of pions and kaons. 
Experimental progress in the measurement of the neutron lifetime \cite{UCNt:2021pcg,Pattie:2017vsj} and decay parameters \cite{Markisch:2018ndu,UCNA:2017obv}, and the highly accurate measurements of $0^+ \rightarrow 0^+$  \cite{Hardy:2020qwl} and kaon decay rates \cite{FlaviaNetWorkingGrouponKaonDecays:2010lot,Moulson:2017ive,Cirigliano:2022yyo} require equally accurate theoretical calculations of perturbative and nonperturbative corrections to nuclear and mesonic decay processes. 
The calculation of these corrections has a long history~\cite{Kinoshita:1958ru,Sirlin:1967zz,Sirlin:1967zza,Abers:1968zz,Jaus:1970tah,Sirlin:1977sv,Sirlin:1981ie,Wilkinson:1982hu,Sirlin:1986cc,Towner:1992xm,
Wilkinson:1993hxz,Wilkinson:1993fva,Czarnecki:2004cw,Marciano:2005ec,Towner:2010zz}. The improved determination of the nonperturbative contributions to the single nucleon $\gamma W$ box \cite{
Seng:2018yzq,Seng:2018qru}, which significantly shifted the central value and reduced the error on the neutron vector coupling, leading to a $\sim 3\sigma$ tension with the SM, 
spurred renewed interest in this field and called for a broader re-evaluation of the theoretical ingredients required for the extraction of $V_{ud}$  \cite{
Seng:2018yzq,Seng:2018qru,Gorchtein:2018fxl,Seng:2022cnq,Ma:2023kfr,Seng:2023cvt,Hill:2023acw,Cirigliano:2023fnz,Cirigliano:2024rfk,Cirigliano:2024msg,Borah:2024ghn,Gennari:2024sbn,Moretti:2025ghw,Novario:2026wrt,Novario:2026wfm,Cirigliano:2026ios}.
 The multiscale nature of weak decay processes suggests framing the problem using a tower of Effective Field Theories (EFTs)~\cite{Hill:2023acw,Cirigliano:2023fnz,Cirigliano:2024rfk,Cirigliano:2024msg}, which allows one to isolate the corrections arising from the different physical scales inherent in these processes. 
In recent years, new calculations of quark-level QCD and QED corrections have appeared~\cite{Moretti:2025ghw,Cirigliano:2026ios}. In the regime in which QCD becomes strongly coupled, dispersive and lattice QCD methods have been applied to the calculation of the pion, kaon and single nucleon $\gamma W$ box \cite{Ma:2021azh,Ma:2023kfr,Yoo:2023gln}.
At lower energy, the most important corrections arise from the exchanges of photons with different virtualities. Photons with energy or momentum close to the nuclear scale, $|\vec q_\gamma| \sim k_F$, where $q_\gamma$ denotes the photon momentum and $k_F \sim 100$ MeV the typical momentum of nucleons inside nuclei,
are sensitive to the structure of nuclei. The nuclear structure dependent correction $\delta_{\text{NS}}$ has been re-evaluated in both the EFT \cite{Cirigliano:2024msg,King:2025fph,Novario:2026wrt,Novario:2026wfm,Chambers-Wall:2026qfv}
and dispersive formalism \cite{Seng:2022cnq,Gennari:2024sbn}, while new proposals for the calculation of the Coulomb correction $\delta_C$ have been put forward \cite{Seng:2022epj,Seng:2026hwk,Piarulli:2026abq}.
Finally, low-energy photons, with energy close to the electron mass or to the reaction $\mathcal Q$ value, 
which we call ``ultrasoft'',
can no longer resolve the hadronic or nuclear structure. Ultrasoft photon corrections can be computed perturbatively, in a low-energy EFT with mesons, nucleons or nuclei as degrees of freedom. 
The most important corrections in the ultrasoft regime arise from the Fermi and Sirlin functions \cite{Fermi:1934hr,Sirlin:1967zza}. A general field theory treatment of the Fermi function was developed in Refs.~\cite{Hill:2023acw,Hill:2023bfh},
while the Sirlin function was re-derived in Heavy Baryon Chiral Perturbation Theory in Refs.~\cite{Ando:2004rk,Cirigliano:2022hob}.
One of the advantages of the EFT formalism is that it can be systematically extended to higher orders, both in the perturbative expansion and in the expansion in $1/k_F$. $\mathcal O(\alpha^2 Z)$ corrections to superallowed decays were obtained in Refs.~\cite{Crosas:2025xyv,Cao:2025zxs}.
In this paper, we extend the calculation of Ref.~\cite{Crosas:2025xyv}
to derive the full $\mathcal O(\alpha^2)$ corrections to neutron and superallowed $\beta$ decays, including $Z$-independent terms and decay correlations. 
Decay correlations involving the neutrino momentum, such as the $\beta$-$\nu$ correlation $a$, are, however, not measured directly: experiments such as aSPECT~\cite{Beck:2019xye,Beck:2023hnt}, aCORN~\cite{Hassan:2020hrj} and Nab~\cite{Nab:2018toa} infer the antineutrino momentum from the recoiling proton. Real photons carry part of the momentum balance and move events between bins of the reconstructed angle, an effect known at $\mathcal O(\alpha)$~\cite{Gluck:2022ogz}. We extend the analysis of this migration to $\mathcal O(\alpha^2)$ for neutron decay.
For the corrections to the rate and electron spectrum, our results agree with the recent calculation of Ref.~\cite{Cao:2026iuy}, which adopted a similar formalism.

The paper is organized as follows. In Section~\ref{sec:Lagrangian} we review the heavy-particle Lagrangian for neutron and $0^+ \rightarrow 0^+$ nuclear decays, we discuss the single nucleon and nuclear vector couplings and their renormalization group evolution, and we summarize the results for the decay rate and decay correlations at $\mathcal O(\alpha)$. In Section~\ref{sec:results}  we provide the $\mathcal O(\alpha^2)$ corrections,  and discuss their phenomenological implications in Section~\ref{sec:pheno}, including the impact of real radiation on proton-recoil observables in Section~\ref{sec:recoil}.  
Section~\ref{sec:computational} and the Appendices contain more details on the derivation of the results. We conclude in Section~\ref{sec:conclusion}.

\section{Heavy particle Lagrangian for $0^+ \rightarrow 0^+$ transitions and neutron decay }\label{sec:Lagrangian}

Ultrasoft photons cannot resolve the 
structure of hadrons and nuclei, and are only sensitive to global properties like the hadron charge or the charge radius. 
The contribution of ultrasoft photons can thus be computed in a low-energy theory with hadronic degrees of freedom, which, at lowest order, are minimally coupled  to the photon. 
In the case of nucleon and nuclear decays, the 
scale separation between the nucleon/nucleus mass and the $\beta$ decay $\mathcal Q$ values further allows one to treat  nucleons and nuclei as non-relativistic and work in a heavy particle formalism ~\cite{Georgi:1990um,Jenkins:1990jv}.
If we further assume that we can integrate out pion dynamics~\cite{Cirigliano:2022hob}, for both nucleons and nuclei the cut-off of the heavy-particle EFT we use is about $\Lambda_{\text{EFT}} \sim k_F \sim M_\pi$. 

At leading order in $1/\Lambda_{\text{EFT}}$, the  Lagrangian can be written as 
\begin{align}\label{eq:Lag1}
    \mathcal L &= \mathcal L_{\text{QED}} + \mathcal L_n + \mathcal L_{e^-} + \mathcal L_{e^+}, 
\end{align}
where $\mathcal L_{\text{QED}}$ is the QED Lagrangian
\begin{align}
    \mathcal{L}_{\text{QED}}=- \frac{1}{4}   F^{\mu \nu} F_{\mu \nu} + \bar \nu i \slashed{\partial} \nu +
    \bar e  \left( i \slashed{D} - m_e\right)  e.
\end{align}
$\mathcal L_n$ is the neutron Lagrangian
\begin{equation}\label{eq:Lagn}
    \mathcal L_n =
    \bar N i v \cdot D N  + \delta m_N \bar N \tau_3 N 
    - \sqrt{2} G_F V_{ud} \bar e \gamma_\mu P_L \nu \, \bar N \left( g_V v^\mu - 2 g_A S^\mu \right) \tau^+ N, 
\end{equation}
where $N = (p,n)$ is the nucleon isospin doublet,
 $v^{\mu}$ and $S^{\mu}$ denote the nucleon velocity and spin, $v^{\mu} = (1, {\bf 0})$ and $S^{\mu} = (0, {\boldsymbol{ \sigma}}/2)$ in the nucleon rest frame. $\tau^a$ are isospin Pauli matrices.
 $P_L = (1-\gamma_5)/2$ is the left-handed projector
 and 
$D_\mu$ is the covariant derivative
\begin{equation}
    D_\mu = \partial_\mu + i e Q A_\mu,
\end{equation}
where $Q$ denotes the field charge.
$\delta m_N = m_n - m_p$ is the neutron-proton mass splitting, while $g_V$ and $g_A$ are the nucleon vector and axial couplings. 
The same Lagrangian, with
the nucleon fields replaced by 
nuclear fields, and with the vector and axial couplings  replaced by the Fermi and Gamow-Teller nuclear matrix elements, can be used to describe spin 1/2 mirror decays, which can provide an additional determination of $V_{ud}$ \cite{Severijns:2021lsp}. 

With $\mathcal L_{e^-}$ and $\mathcal L_{e^+}$ we denote the Lagrangians for $0^+ \rightarrow 0^+$ electron and positron emitters \cite{Crosas:2025xyv,Plestid:2024eib}.
We introduce two complex scalar fields 
$\mathcal A_{i, f}$ ($\mathcal B_{i, f}$) that describe the initial and final state $0^+$ nuclei, and express their weak and electromagnetic interactions as   
\begin{align}
    \mathcal L_{e^-} &=   \mathcal{A}_f^\dagger \, \left( i v\cdot D + \Delta \right) {\mathcal A}_f + \mathcal A_i^\dagger\, i v\cdot D {\mathcal A}_i   - \frac{2 G_F}{\sqrt{2}} V_{ud} \left(  C_V \mathcal A_f^\dagger v_\mu {\mathcal A}_i \, \bar e \gamma^\mu P_L \nu + {\rm h.c.}\right), \nonumber \\
  \mathcal L_{e^+} &=  
\mathcal{B}_f^\dagger\, \left( i v\cdot D + \Delta \right) {\mathcal B}_f + \mathcal B_i^\dagger\, i v\cdot D {\mathcal B}_i   - \frac{2 G_F}{\sqrt{2}} V_{ud} \left(  C_V \mathcal B_f^\dagger v_\mu {\mathcal B}_i \, \bar \nu \gamma^\mu P_L e + {\rm h.c.}\right). \label{eq:Lpm}
\end{align}
For both electron and positron emitters,  we denote by $Q_f = Z$ the charge of the final state nucleus, with $Z=1$ in the case of neutron decay. $Q_i = Z\mp 1$ is the charge of the initial state nucleus, where the upper sign is for electron decays and the lower for positron decays. For the electron field, $Q_e = -1$.
We choose the same conventions as
in Ref.~\cite{Crosas:2025xyv} for the nuclear mass splitting $\Delta$. $C_V$ is the nuclear-level
vector coupling, which includes nuclear structure dependent corrections such as $\delta_{\text{NS}}$ and $\delta_C$.

The Lagrangians in Eqs.~\eqref{eq:Lagn}
and \eqref{eq:Lpm} are the first order terms in an expansion in $1/\Lambda_{\text{EFT}}$. Higher order corrections, e.g. arising from recoil terms, from the nucleon magnetic moments and from weak magnetism, or from the nucleon and nuclear radii, also need to be considered to reach subpermille accuracy. We will focus here on $\mathcal O(\alpha^2)$ contributions, but stress that the EFT formalism can be extended to describe $\mathcal O(\alpha^n \mathcal Q^m/\Lambda^m_{\text{EFT}})$
corrections.

\subsection{The neutron and nuclear vector couplings}

In the case of neutron decay, $g_V$ denotes the single nucleon vector coupling. Vector current conservation implies that $g_V =1$ at leading order in $\alpha$. $g_V$ receives  corrections from matching the SM onto a low-energy EFT (LEFT)  at the electroweak scale, and from running in LEFT. 
The matching coefficient is known at $\mathcal O(\alpha)$ \cite{Sirlin:1981ie,Hill:2019xqk,Dekens:2019ept} and $\mathcal O(\alpha \alpha_s)$ \cite{Moretti:2025ghw}, while the anomalous dimension is known at
 $\mathcal O(\alpha^2)$ and
$\mathcal O(\alpha \alpha_s^2)$ \cite{Cirigliano:2023fnz,Moretti:2025ghw}. $g_V$ then receives nonperturbative corrections from the nucleon $\gamma W$ box.
At the renormalization scale $\bar\mu_\chi = m_n$, we adopt the value presented in Ref.~\cite{Novario:2026wrt},
\begin{align}\label{eq:gVerror}
g_V (\bar\mu_\chi = m_n) &= 1.01143 (12)\,,
\end{align}
which, for the nonperturbative input, used the results of various dispersive analyses~\cite{Seng:2018yzq,Seng:2018qru,Czarnecki:2019mwq,Shiells:2020fqp,Seng:2020wjq,Hayen:2020cxh} combined with a new analysis of the elastic term~\cite{Cirigliano:2023fnz}. 
The uncertainty in $g_V$ is dominated by the nonperturbative QCD contributions. 
Notice that $g_V$ is given in the $\overline{\text{MS}}_\chi$ scheme used in the chiral perturbation theory literature \cite{Gasser:1983yg}, and we can convert to $\overline{\text{MS}}$ by setting
\begin{equation}\label{eq:muchi}
    \bar{\mu}^2 = \bar \mu^2_\chi e^{-1}.
\end{equation}
A full $\mathcal O(\alpha^2)$ description of neutron decay would require, in addition to the ultrasoft corrections presented in this paper, the calculation of the LEFT matching coefficient at $\mathcal O(\alpha^2)$ and the determination of the $\gamma W$ box at the same accuracy. 
The nucleon vector coupling can be evolved to low energy using the renormalization group equation 
\begin{align}\label{eq:gVRGE}
    \mu \frac{\mathrm{d} g_V\left( \mu \right)}{\mathrm{d} \mu} &=  \gamma_V (\alpha) \  g_V \left( \mu \right), \qquad \gamma_V(\alpha) =  \sum_n \left(\frac{\alpha}{\pi}\right)^{n+1} \gamma_n.   
\end{align}
As discussed in Refs.~\cite{Cirigliano:2023fnz,Borah:2024ghn}, the anomalous dimension of $g_V$ is related to the
anomalous dimension for heavy-light currents in HQET, and it is known to four loops
\cite{Broadhurst:1991fz,Chetyrkin:2003vi,Grozin:2023dlk}. Here we will use the three-loop results
\begin{align}
    {\gamma}_0 &= -\frac{3}{4},  \nonumber \\
    {\gamma}_1 &=  \frac{5 \tilde{n}}{24} + \frac{5}{32} - \frac{\pi^2}{6}, \nonumber 
    \nonumber \\
    \gamma_2 &= \frac{1}{64} \left[ \left( -80 \zeta_4 - 36 \zeta_3 + 64 \zeta_2 - \frac{37}{3}\right) + \tilde n \left(-\frac{176}{3}\zeta_3 + \frac{448}{9}\zeta_2 + \frac{470}{9}\right) + \frac{140}{27} \tilde n^2\right],
\end{align}
where $\tilde n$ is the number of active charged particles that contribute to the running of $\alpha$. 
Strictly speaking, Eq.~\eqref{eq:gVRGE} holds in pionless EFT, and whether pion exchanges induce additional contributions at $\mathcal O(\alpha  \varepsilon_\chi^2)$, where $\varepsilon_\chi = M_\pi^2/\Lambda_\chi^2$ is the expansion parameter of chiral EFT,
or $\mathcal O(\alpha^2)$, for example via the electromagnetic pion mass splitting, remains to be determined.
To avoid possible issues with pionic contributions, in the numerical evaluations we will take the mass of the charged pions $M_{\pi^\pm }$ as our initial scale. Evolving the value above, we obtain  
\begin{equation}
   g_V(\bar\mu_\chi = M_{\pi^\pm}) = 1.01485(12).
\end{equation}
Below the pion and muon mass $\tilde n = n_\ell  =1$. For simplicity, we will assume that both muons and pions decouple at $M_{\pi^\pm}$.

The nuclear vector coupling $C_V$ contains additional contributions arising from integrating out nucleon degrees of freedom, and matching chiral EFT onto the heavy particle EFT described in Sec.~\ref{sec:Lagrangian}.
At the matching scale, which we denote by $\mu_\pi$, the vector coupling can be expressed as 
\begin{equation}
    C_V(\bar\mu_\chi = \mu_\pi) = M_F^{(0)} C_{\text{eff}}^{(g_V)}(\mu_\pi) \left(1 - \frac{1}{2} \delta_C + \frac{1}{2} \delta_{\rm NS}\right).   
\end{equation}
$M_F^{(0)}$ is the leading order Fermi matrix element, $M_F^{(0)} = \sqrt{2}$, while $\delta_C$ and $\delta_{\rm NS}$ are the Coulomb and nuclear structure dependent corrections. These corrections are nucleus-dependent, and the object of dedicated studies \cite{Hardy:2020qwl,Gennari:2024sbn,Novario:2026wrt,Piarulli:2026abq,King:2025fph,Chambers-Wall:2026qfv}. As our focus is on perturbative corrections, we will set $\delta_{\text{NS}} = \delta_C = 0$ in our numerical evaluations.
The matching coefficient  $C^{(g_V)}_\text{eff}$ is proportional to $g_V$, but receives additional $\mathcal O(\alpha^2 Z^2)$ and $\mathcal O(\alpha^2 Z)$ corrections at the nuclear scale~\cite{Cirigliano:2024msg}
\begin{align}\label{eq:Ceff}
C_\text{eff}^{(g_V)}(\mu_\pi) &= g_V(\mu_\pi)\left[c_W^{(g_V,0)}+Z c_W^{(g_V,1)}+ Z^2 c_W^{(g_V,2)}\right].
\end{align}
Updated values of the matching coefficients $c_W^{(g_V, i)}$ are given in Ref.~\cite{Novario:2026wrt}, which corrected some mistakes in the original derivation of Ref.~\cite{Cirigliano:2024msg}.
$C^{(g_V)}_{\text{eff}}$ satisfies the renormalization group equation~\cite{Borah:2024ghn}
\begin{align}\label{eq:CeffRG}
\frac{d C^{(g_V)}_\text{eff}(\mu)}{d\log \mu} &= \gamma^{(g_V)}C_\text{eff}^{(g_V)}(\mu), \nonumber \\
\gamma^{(g_V)}&= \gamma_V +\left[\sqrt{1-\alpha^2 Z(Z\mp1)}-1\right] + \frac{\alpha^3}{4\pi}Z (Z\mp1)\left(6-\frac{\pi^2}{3}\right),
\end{align}
for $\beta^\mp$ decays.
As in Refs.~\cite{Cirigliano:2024msg,Novario:2026wrt}, for numerical evaluations we will take as initial scale (in the $\overline{\text{MS}}_\chi$ scheme)
\begin{equation}\label{eq:matchscale}
    \mu_\pi = R^{-1} \exp \left(\frac{1}{2} - \gamma_E \right),
\end{equation}
with $
    R^2 = \frac{5}{3} \langle r^2 \rangle
$
and $\langle r^2 \rangle$ denotes the nuclear charge radius. The values of $\mu_\pi$ are given in 
Table~\ref{tab:Pbar}.

\subsection{Differential decay rate at tree level and at $\mathcal O(\alpha)$}\label{sec:tree}

Using the Lagrangian in Eq.~\eqref{eq:Lagn}, the tree-level decay rate for a polarized neutron, differential in the electron energy and in the electron and neutrino orientation, can be written as \cite{Jackson:1957zz}
\begin{align}\label{eq:dGamma1}
  &  \frac{d \Gamma}{d E_e d\Omega_e d \Omega_\nu} = \frac{1}{(2\pi)^5} G_F^2 |V_{ud}|^2  |g_V|^2 (E_0 -E_e)^2 E_e |\vec p_e| \,  \xi  \Bigg\{ 1   
 +   a \, \beta \cos\theta_{e\nu} \nonumber \\ & 
  +  A\,  \langle \vec \sigma \rangle \cdot \vec \beta   +  B\,  \langle \vec \sigma \rangle \cdot \hat{p}_\nu   \Bigg\},
\end{align}
where $E_0$ is the electron endpoint energy, $E_0 = (m^2_n - m^2_p + m_e^2)/(2 m_n) = 1.292581$ MeV.
$\langle \vec{\sigma} \rangle$ is the neutron polarization,  $\hat{p}_\nu = \vec p_\nu/E_\nu$ is the neutrino direction and $\vec{\beta} = \vec p_e/E_e$ is the electron velocity, with
\begin{equation}
    \beta = |\vec \beta| = \sqrt{1 - \frac{m_e^2}{E_e^2}}.
\end{equation}
$\cos\theta_{e\nu}$ is the angle between the charged lepton  and neutrino momenta 
\begin{equation}
    \cos\theta_{e\nu} = \frac{\vec p_e \cdot \vec p_\nu}{|\vec p_e|\,  E_\nu}.
\end{equation}
At leading order in $\alpha$, the decay correlations are independent of the electron energy, and are given by
\begin{align}
\xi &= \xi^{(0)} = 1 + 3 \lambda^2, &\qquad 
    a &= a^{(0)} = \frac{1 - \lambda^2}{1 + 3 \lambda^2}, \nonumber \\
 A &= A^{(0)} =  2\frac{\lambda (1- \lambda)}{1+3 \lambda^2} &\qquad    B &= B^{(0)} =  2 \frac{\lambda (1 + \lambda)}{1+ 3 \lambda^2}, 
\end{align}
where $\lambda = g_A/g_V$. With the sign conventions of Eq.~\eqref{eq:Lagn}, $\lambda>0$. 
In the case of $0^+$ decays, only the $a$ correlation survives, and we can integrate over the neutrino angles to obtain
\begin{align}
    \frac{d \Gamma}{d E_e d\cos\theta_{e\nu}} =
\frac{1}{4\pi^3} G_F^2 V^2_{ud} C_V^2  p_e E_e  \bar E^2  (1 + a\,  \beta \cos\theta_{e\nu}),
\end{align}
with $a^{(0)} = 1$, and $\bar E = E_0 - E_e$.

In the presence of electromagnetism, the above expressions can be generalized by making 
the decay correlations function of the electron energy.
In the case of superallowed decays, we write 
\begin{align}
    \frac{d \Gamma}{d E_e d\cos\theta_{e\nu}} &=
\frac{1}{4\pi^3} G_F^2 V^2_{ud} C_V^2 \, p_e E_e \bar E^2  \Bigg[ (1 + \beta\cos\theta_{e\nu}) F(\beta)  +  g(\beta,\bar E)  + a(\beta,\bar E) \beta \cos\theta_{e\nu}  \Bigg].
\label{eq:ganda}
\end{align}
The Fermi function $F(\beta)$ resums corrections at all orders in $\alpha Z$
\begin{align}
    F(\beta,\bar\mu) = \sum_{n=0}^\infty (\alpha Z)^n f^{(n)}(\beta,\bar\mu),
\end{align}
while $g$ and $a$ capture subleading corrections in $\alpha$ and $Z$. Following Ref.~\cite{Crosas:2025xyv}, we write 
\begin{align}
    g(\beta, \bar E,\bar \mu) &= \sum_{n=1}^\infty \alpha^n Z^{n-1} g^{(n)}(\beta, \bar E, \bar\mu) + \sum_{n=2}^\infty \alpha^n Z^{n-2} h^{(n)}(\beta,\bar E,\bar\mu) + \ldots \\
    a(\beta, \bar E,\bar\mu) &= \sum_{n=1}^\infty \alpha^n Z^{n-1} a^{(n)}(\beta, \bar E,\bar \mu) + \sum_{n=2}^\infty \alpha^n Z^{n-2} b^{(n)}(\beta,\bar E,\bar\mu) + \ldots.
\end{align}
Here $\alpha\equiv \alpha(\bar\mu)$ denotes the running electromagnetic coupling in the $\overline{\text{MS}}$ scheme, see Appendix~\ref{app:renorm}. 
It is further convenient to factor out the Fermi function, which
for most of the nuclei of interest is not a small correction, and define 
\begin{align}\label{eq:factorized}
    \frac{d \Gamma}{d E_e d\cos\theta_{e\nu}} &=
\frac{1}{4\pi^3} G_F^2 V^2_{ud} C_V^2 \,  p_e E_e \bar E^2 F(\beta)  \Bigg[  1 + \alpha\, \hat{g}^{(1)}(\beta,\bar E) + \alpha^2 Z\, \hat{g}^{(2)}(\beta,\bar E)
+ \alpha^2 h^{(2)}(\beta,\bar E)
\nonumber \\ & 
+  \beta \cos\theta_{e\nu}  \left( 1 + \alpha\, \hat{a}^{(1)}(\beta,\bar E) +
\alpha^2 Z \, \hat{a}^{(2)}(\beta,\bar E) + \alpha^2 b^{(2)}(\beta, \bar E) 
\right) \Bigg],
\end{align}
with $\hat{g}^{(1)} = g^{(1)}$, $\hat{a}^{(1)} = a^{(1)}$, and 
\begin{align}
    \hat{g}^{(2)}(\beta,\bar E,\bar\mu) &= g^{(2)}(\beta, \bar E,\bar\mu) - f^{(1)}(\beta,\bar\mu) \, g^{(1)}(\beta, \bar E,\bar\mu), \\
 \hat a^{(2)}(\beta,\bar E,\bar\mu) &=   a^{(2)}(\beta, \bar E,\bar\mu) - f^{(1)}(\beta,\bar\mu) \, a^{(1)}(\beta, \bar E,\bar\mu).
\end{align}
Factoring out the Fermi function only impacts $h^{(2)}$
and $b^{(2)}$ at $\mathcal O(\alpha^3 Z)$.

In the case of neutron decay, for the total rate we define 
\begin{equation}
        \xi(\beta, \bar E) = \xi^{(0)}  \left( F(\beta) + g(\beta,\bar E)  \right),
\end{equation}
while, for the decay correlations
\begin{align}
  \xi(\beta, \bar E) \hat{a}(\beta, \bar E)  &= \xi^{(0)} a^{(0)}\left( F(\beta) + a(\beta,\bar E) \right), 
  &\;   \xi(\beta, \bar E) \hat{A}(\beta, \bar E)  &= \xi^{(0)} A^{(0)}\left( F(\beta) + a(\beta,\bar E)  \right),
  \nonumber \\
   \xi(\beta, \bar E) \hat{B}(\beta, \bar E) &= \xi^{(0)}  B^{(0)} \left( F(\beta) + g(\beta,\bar E)\right), 
\end{align}
where we omitted the dependence on the renormalization scale. 
Traditionally, the Fermi function has been factored out also in the case of neutron decay. For $Z=1$, however, the dependence on $\bar \mu$  in $F(\beta)$ and $g^{(2)}$ cancels exactly, and factoring out $F(\beta)$  would induce a spurious scale dependence at $\mathcal O(\alpha^3)$, not compensated by the running of $g_V$ \cite{Cirigliano:2023fnz,Cao:2025lrw}.  
The Fermi function still captures terms that are enhanced in the non-relativistic limit $\beta \rightarrow 0$. These can be retained by using the non-relativistic Fermi function~\cite{Cirigliano:2023fnz}, which is $ \bar\mu $-independent, or by resumming $\pi \alpha/\beta$ terms as suggested in Ref.~\cite{Cao:2025lrw}. 
In the case of neutron decay, here we work at fixed order in $\alpha$. 

The decay correlations $A$ and $B$ could, in principle, receive their own independent radiative corrections. As we review in Appendix~\ref{app:equality}, for inclusive observables, fully integrated over photon radiation and $e^{+}e^-$ pair production, the radiative corrections to $A$ and $B$ reduce to $a$ and $g$, respectively. For the neutron spin-neutrino momentum correlation, this implies $\hat B = B^{(0)}$.

We now summarize the results for $\mathcal O(\alpha)$ corrections, before presenting the  two-loop results in Section~\ref{sec:results}.
A field theory derivation of the Fermi function was presented in Refs.~\cite{Hill:2023acw,Hill:2023bfh}, which obtained
 \begin{align}\label{eq:FF}
\bar{F}(\beta,\bar\mu)  &= \frac{4\eta}{(1+\eta)^2}\frac{2(1+\eta)}{\Gamma(2\eta+1)^2}|\Gamma(\eta+iy)|^2 e^{\pi y}\times \left(\frac{2 |\vec p_e|}{\bar\mu}e^{-\gamma_{E}}\right)^{2(\eta-1)},
\end{align}
with $\eta = \sqrt{1-\alpha^2 Z^2}$ and $y =\pm Z\alpha/\beta$ 
for $\beta^{\mp}$ decays. Here and in what follows, $\bar \mu$ denotes the $\overline{\text{MS}}$ renormalization scale.  
Expanding to $\mathcal O(\alpha^2)$, one finds the following. 
\begin{equation}\label{eq:Fbar2}
    \bar F(\beta,\bar\mu) = 1 \pm  \frac{\alpha \pi Z}{\beta} + \alpha^2 Z^2 \left( \frac{\pi^2}{3\beta^2} + \frac{11}{4} + \log \frac{\bar \mu}{2 E_e \beta} \right) + \ldots,
\end{equation}
We confirmed Eq.~\eqref{eq:Fbar2} by the explicit diagrammatic calculation presented in Ref.~\cite{Crosas:2025xyv} and in Sec.~\ref{sec:computational}.

The first corrections to $g$ and $a$ are given by~\cite{Sirlin:1967zza,Ando:2004rk}
\begin{align}
    g^{(1)}(\beta,\bar E) & =  \frac{1}{2\pi} \Bigg\{ \frac{3}{2} L_\mu  - \frac{4}{\beta}\left({\rm Li}_2\left(\frac{2\beta}{1+\beta}\right) + \frac{1}{4}\log^2 \frac{1+\beta}{1-\beta} \right) 
    + 2 \log \frac{m_e^2}{4\bar E^2}
+ 8 - \frac{4}{3} \frac{\bar E}{E_e}    
    \nonumber \\ + 
& \frac{1}{\beta} \log \frac{1+\beta}{1-\beta}  \left( - \log \frac{m_e^2}{4 \bar E^2} -2 + \beta^2 + \frac{\bar E^2}{12 E_e^2} + \frac{2}{3} \frac{\bar E}{E_e}\right)
    \Bigg\}, \label{eq:Sirlin1} \\
    a^{(1)}(\beta,\bar E)&= g^{(1)}(\beta,\bar E) +  \frac{1}{2\pi} \Bigg\{ \frac{1-\beta^2}{\beta^2}  \frac{1}{\beta} \log \frac{1+\beta}{1-\beta}  \left(\frac{\bar E^2}{12 E_e^2} + \frac{2}{3} \frac{\bar E}{E_e} + \beta^2\right) \nonumber \\
    &  +\frac{4}{3} \frac{\bar E}{E_e} - \frac{\bar E^2}{6 E_e^2 \beta^2} - \frac{4}{3} \frac{\bar E}{\beta^2 E_e}\label{eq:Sirlin2}
    \Bigg\}.
\end{align}
Here $L_\mu = \log \bar\mu^2/m_e^2$, and 
$m_e$ is the electron on-shell mass.
Eq.~\eqref{eq:Sirlin1} agrees with the Sirlin function~\cite{Sirlin:1967zza}, as computed in Heavy Baryon EFT~\cite{Cirigliano:2022hob,Ando:2004rk}, up to the constant $11/4$ pointed out in Ref.~\cite{Cirigliano:2022hob}. 
Similarly, the corrections to the electron-neutrino correlation agree with Refs.~\cite{Cirigliano:2022hob,Ando:2004rk}.

To discuss the scale dependence of the $\mathcal O(\alpha^2)$ corrections, it is useful to separate the one-loop
Sirlin function  into the contribution of virtual and soft photons, and the contribution of hard photons,
\begin{align}\label{eq:g1split}
4\pi\, g^{(1)}(\beta,\bar E,\bar\mu) &= 4\pi\, g^{(1)}_{\rm V+S} + 4\pi\, g^{(1)}_{\rm hard},
\end{align}
with
\begin{align}
4\pi\, g^{(1)}_{\rm V+S} &= 3 L_\mu + v^g_0 - 4 - S_1 + 2 S_0 \log\frac{\bar E}{m_e} \nonumber \\
&= 3 L_\mu + \left(- 4 + \frac{2}{\beta} \log\frac{1+\beta}{1-\beta} \right) \log \frac{4 \bar E^2}{m_e^2} + 4 + 2\,\frac{1+\beta^2}{\beta} \log\frac{1+\beta}{1-\beta} \nonumber \\
&\quad - \frac{8}{\beta} \left({\rm Li}_2\left(\frac{2\beta}{1+\beta}\right) + \frac{1}{4}\log^2 \frac{1+\beta}{1-\beta} \right), \\
4\pi\, g^{(1)}_{\rm hard} &= 2 J^g_0 = 12 - \frac{8}{3} \frac{\bar E}{E_e} + \frac{1}{\beta}  \log\frac{1+\beta}{1-\beta}  \left(-6 + \frac{4}{3} \frac{\bar E}{E_e} + \frac{1}{6} \frac{\bar E^2}{E_e^2}\right).
\end{align}
For the $\beta$-$\nu$ correlation, $a^{(1)} = a^{(1)}_{\rm V+S} + a^{(1)}_{\rm hard}$, with
\begin{align}\label{eq:a1split}
4\pi\, a^{(1)}_{\rm V+S} &= 3 L_\mu + v^a_0 - 4 - S_1 + 2 S_0 \log\frac{\bar E}{m_e} \nonumber \\
&= 3 L_\mu + \left(- 4 + \frac{2}{\beta} \log\frac{1+\beta}{1-\beta} \right) \log \frac{4 \bar E^2}{m_e^2} + 4 + \frac{4}{\beta} \log\frac{1+\beta}{1-\beta} \nonumber \\
&\quad - \frac{8}{\beta} \left({\rm Li}_2\left(\frac{2\beta}{1+\beta}\right) + \frac{1}{4}\log^2 \frac{1+\beta}{1-\beta} \right), \\
4\pi\, a^{(1)}_{\rm hard} &= 2 J^a_0 = 12 - \frac{6}{\beta}\log\frac{1+\beta}{1-\beta} + \frac{1}{6\beta^3}\,\frac{\bar E}{E_e}\left(\frac{\bar E}{E_e}+8\right)\left(\log\frac{1+\beta}{1-\beta} - 2\beta\right).
\end{align}
Here $S_{0,1}$, $v_0^{g,a}$ and $J_0^{g,a}$ are the building blocks defined in Sec.~\ref{sec:blocks}: the V+S terms collect the one-loop virtual correction and the soft-photon emission, while the hard terms are the one-photon emission beyond the soft limit. The V+S and hard pieces of $a^{(1)}$ differ from those of $g^{(1)}$ by $v_0^a-v_0^g = 2\Lambda_\beta(1/\beta-\beta)$ and $2(J_0^a-J_0^g)$, respectively, and their sum reproduces Eq.~\eqref{eq:Sirlin2}.

\section{Results}
\label{sec:results}

In this section we summarize the results for the $\mathcal O(\alpha^2 Z)$ corrections presented in Ref.~\cite{Crosas:2025xyv}, 
and present new results for the 
$\mathcal O(\alpha^2)$ contributions, that are the main result of this work.

The $\mathcal O(\alpha^2 Z)$ corrections to $g$ are given by
\begin{align}
&    g^{(2)}(\beta,\bar E) = \pm \Bigg\{
\left( \frac{5}{12 \beta} - \frac{1}{2}  \right) L_\mu - \frac{1}{2\beta} \left(2  - \frac{1}{\beta} \log\frac{1+\beta}{1-\beta}\right) \log \frac{4\bar E^2}{m_e^2}  \nonumber \\ & + \frac{4+9\beta -\beta^3}{2\beta^2} \PolyLog\left(
    \frac{1-\beta}{1+\beta}\right)  +\frac{-5 + \beta^2}{\beta} \PolyLog\left(\sqrt{  \frac{1-\beta}{1+\beta}}\right) - \frac{1}{\beta} \PolyLog\left( \left( \frac{1-\beta}{1+\beta}\right)^2\right) 
    \nonumber \\
&
- \frac{4-3\beta+ \beta^3}{2\beta^2}  \frac{\pi^2}{6} 
   - \frac{12-5\beta + \beta^3}{16\beta^2} \log^2 \frac{1+\beta}{1-\beta}  - \frac{2}{\beta^2} \log \frac{1+\beta}{1-\beta} \log \frac{2\beta}{1+\beta}  - \frac{2\beta^2 + 2}{\beta^2} \log \frac{1+\beta}{2}
   \nonumber \\
&
   + \frac{\beta^2-2}{\beta^2} \log \left( 1 + \sqrt{\frac{1-\beta}{1+\beta}}\right)    + \frac{1}{12 \beta^2} \log \frac{1+\beta}{1-\beta} \left( -18 + 10 \beta + 9 \beta^2 + 3 \beta^3 + \frac{\bar E^2}{2 E_e^2}  + 4 \frac{\bar E}{E_e}\right) \nonumber \\ &  - \frac{2}{3\beta} \frac{\bar E}{E_e}  + \left(1-\sqrt{\frac{1-\beta}{1+\beta}}\right)^3 \frac{(1+\beta)^2}{144\beta^4} \Bigg(  \sqrt{\frac{1-\beta}{1+\beta}}  (430-220 \beta-39\beta^2+48\beta^3)  \nonumber \\ &  + 434 - 652 \beta + 327 \beta^2 - 96 \beta^3 \Bigg) \Bigg\},
\label{eq:g2}
\end{align}
for electron and positron emissions, respectively.
Factoring out the Fermi function as in Eq.~\eqref{eq:factorized}, we find
\begin{align}
&       \hat{g}^{(2)}(\beta,\bar\mu) = \pm \Bigg\{
-\left( \frac{1}{3 \beta} + \frac{1}{2}  \right) L_\mu   + \frac{9 -\beta^2}{2\beta} \PolyLog\left(
    \frac{1-\beta}{1+\beta}\right) +  \frac{-5 + \beta^2}{\beta} \PolyLog\left(\sqrt{  \frac{1-\beta}{1+\beta}}\right) \nonumber \\
& - \frac{1}{\beta} \PolyLog\left( \left( \frac{1-\beta}{1+\beta}\right)^2\right) 
+ \frac{3 - \beta^2}{2\beta}  \frac{\pi^2}{6}
    - \frac{4-5\beta + \beta^3}{16\beta^2} \log^2 \frac{1+\beta}{1-\beta}   + \frac{\beta^2-2}{\beta^2} \log \left( 1 + \sqrt{\frac{1-\beta}{1+\beta}}\right) \nonumber \\
& - \frac{2\beta^2 + 2}{\beta^2} \log \frac{1+\beta}{2}   + \frac{1}{12 \beta^2} \log \frac{1+\beta}{1-\beta} \left( -6 + 10 \beta + 3 \beta^2 + 3 \beta^3 \right) - \frac{4}{\beta}  \nonumber  \\
& + \left(1-\sqrt{\frac{1-\beta}{1+\beta}}\right)^3 \frac{(1+\beta)^2}{144\beta^4} \Bigg(  \sqrt{\frac{1-\beta}{1+\beta}}  (430-220 \beta-39\beta^2+48\beta^3) \nonumber \\ &   + 434 - 652 \beta + 327 \beta^2 - 96 \beta^3 \Bigg) \Bigg\},
\label{eq:dg2}
\end{align}
where again the upper sign is for electrons, the lower for positrons. Notice that all the dependence on $\bar E$, which arises from real emission, drops out in $\hat g^{(2)}$: at $\mathcal O(\alpha^2 Z)$ it is fully contained in the product of the one-loop Fermi and Sirlin functions.
Eqs.~\eqref{eq:g2} and \eqref{eq:dg2} agree with the results of Ref.~\cite{Cao:2025zxs} in the relativistic limit, $\beta \rightarrow 1$, and with the full $\alpha^2 Z$ result recently obtained in Ref.~\cite{Cao:2026iuy}.

As we discuss in Section~\ref{sec:computational}, the $\mathcal O(\alpha^2)$ corrections receive contributions from doubly virtual (VV), real-virtual (RV), and doubly-real diagrams (RR). Depending on the $\mathcal Q$ value, $\mathcal O(\alpha^2)$ real emissions can also involve the emission of an electron-positron pair ($e^+ e^-$). We write 
\begin{equation}
    h^{(2)}(\beta,\bar E,\bar\mu) = h^{(2)} = h^{(2)}_{\rm VV+S} + h^{(2)}_{\rm hard} + h^{(2)}_{e^+e^-}.
\end{equation}
We obtain a closed form expression for the VV contributions, for the soft limit of the RV contribution, and for the RR diagrams in the limit in which both photons are soft. As these corrections have the same phase space as the VV contribution, we include all of them in the function $h^{(2)}_{\rm VV+S}$, which
is an IR-finite and, after renormalization, UV-finite function. 
$h^{(2)}_{\rm VV+S}$ can be expressed in closed form in terms of harmonic polylogarithms of weight up to 4,  where our notation for the harmonic polylogarithms is taken from Ref.~\cite{Maitre:2007kp} and discussed briefly in Appendix~\ref{sec:appdiff}. We find
\begin{align}\label{eq:h2VVS}
&    h_{\rm VV+S}^{(2)}(\beta, \bar E, \bar \mu) \nonumber \\ & = \frac{1}{(4\pi)^2} \Bigg\{ \big(\beta_0-4\gamma_0\big)\Big[4\pi\, g^{(1)}_{\rm V+S}\Big|_{L_\mu=0} + \frac32 L_\mu\Big] L_\mu - 16\,\gamma_1\, L_\mu 
 \nonumber \\ & + \left(8 - \frac{8}{\beta} \hpl{+}{\beta} + \frac{4}{\beta^2} \hpl{+,+}{\beta}\right) \log^2 \frac{4 \bar E^2}{m_e^2} \nonumber \\
 & + \Bigg[
 -16 - 8 \beta \hpl{+}{\beta} + \frac{32}{\beta}
 \hpl{0, +}{\beta} + \frac{16}{\beta}
  \hpl{-, +}{\beta}  + \frac{8 (1+\beta^2)}{\beta^2}
  \hpl{+, +}{\beta} \nonumber \\ & - \frac{32}{\beta^2}
  \hpl{0, +, +}{\beta} - \frac{16}{\beta^2}
  \hpl{-, +, +}{\beta} - \frac{16}{\beta^2}
  \hpl{+, 0, +}{\beta} - \frac{8}{\beta^2}
  \hpl{+, -, +}{\beta} 
 \Bigg] \log \frac{4 \bar E^2}{m_e^2} \nonumber \\
& + \frac{128}{\beta^2} \hpl{0, 0, +, +}{\beta} + \frac{64}{\beta^2}
 \hpl{0, -, +, +}{\beta}+ \frac{64}{\beta^2}
  \hpl{0, +, 0, +}{\beta}  + \frac{32}{\beta^2}
 \hpl{0, +, -, +}{\beta} \nonumber \\ & + \frac{64}{\beta^2}
 \hpl{-, 0, +, +}{\beta} + \frac{32}{\beta^2}
  \hpl{-, -, +, +}{\beta} + \frac{32}{\beta^2}
 \hpl{-, +, 0, +}{\beta} + \frac{16}{\beta^2}
\hpl{-, +, -, +}{\beta} \nonumber \\ & - \frac{10-2 \beta^2}{\beta}
 \hpl{+, 0, +, +}{\beta}  + \frac{3+\beta^2}{\beta}
  \hpl{+, -, +, 
    +}{\beta} - \frac{16}{\beta}
  \hpl{+, +, 0, +}{\beta} \nonumber \\ & - \frac{8}{\beta}
  \hpl{+, +, -, +}{\beta} + \frac{4}{\beta^2}
\hpl{+, +, +, +}{\beta} 
\nonumber \\
& - \frac{4 (6+7\beta^2)}{\beta^2} \hpl{0,+,+}{\beta} - \frac{2 (10 + 11 \beta^2)}{\beta^2} \hpl{-,+,+}{\beta} - \frac{2 (10 + 3\beta^2)}{3\beta} \hpl{+,+,+}{\beta} \nonumber \\
& - \frac{16 (2+\beta^2)}{\beta} \Big(2\hpl{0,+}{\beta} + \hpl{-,+}{\beta}\Big) - \frac{\pi^2 (1-\beta^2)}{\beta} \hpl{+,-}{\beta} \nonumber \\ & - \frac{2\pi^2 (5-\beta^2)}{\beta} \hpl{+,0}{\beta}
  + \frac{4 (-2 + 45 \beta^2 + 81 \beta^4)}{9 \beta^4} \hpl{+,+}{\beta} \nonumber \\
&  +\frac{4\pi^2}{\beta^2} (2-\beta^2) \hpl{0}{\beta} - 6 \pi^2 \hpl{-}{\beta} + \frac{4 (12-50\beta^2+ 69 \beta^4)}{27\beta^3}\hpl{+}{\beta}
\nonumber \\ &  + \Bigg[
 \frac{4 (2- 3\beta^2)}{9 \beta}
 \pi^2  - \frac{2 (1-\beta^2)}{\beta} \pi^2 \log(2)  + \frac{6(3-\beta^2)}{\beta} \zeta_3 
 \Bigg] \hpl{+}{\beta} \nonumber \\
 & + \frac{4\pi^2}{\beta^2}
 \left[ 4\beta \hpl{+,0}{\sqrt{\frac{1-\beta}{1+\beta}}} + \beta (9 -\beta^2) \hpl{0,+}{\sqrt{\frac{1-\beta}{1+\beta}}} \nonumber \right. \\ & \left. + \left(2 -\beta^2 +2 \beta \hpl{+}{\beta}\right) \hpl{+}{\sqrt{\frac{1-\beta}{1+\beta}}} +\frac{2-35\beta^2 - 12 \beta^4}{9\beta^2} \sqrt{1-\beta^2}  \right]  \nonumber \\
 & - 8 \zeta_3 - \pi^4 \frac{5-\beta^2}{\beta} - \frac{4 (2 + 3 \beta^2)}{\beta^2} \pi^2 \log(2) - \frac{8 - 144\beta^2 - 149 \beta^4 }{9 \beta^4} \pi^2 - \frac{384- 13775 \beta^2}{216 \beta^2}  
 \Bigg\}.
\end{align}
Here $g^{(1)}_{\rm V+S}$ is defined in Eq.~\eqref{eq:g1split}, $\beta_0=-4n_\ell/3$ and $\gamma_{0,1}$
are given in Eq.~\eqref{eq:gVRGE}, with $n_\ell=\tilde n=1$, so that $\beta_0-4\gamma_0=5/3$. In terms of harmonic polylogarithms
\begin{align}
\big(\beta_0-4\gamma_0\big)\, 4\pi\, g^{(1)}_{\rm V+S}\Big|_{L_\mu=0} - 16\,\gamma_1 &= \frac{5}{6} + \frac{8 \pi^2}{3}  + \frac{10}{3} \frac{1+\beta^2}{\beta}\hpl{+}{\beta}  - \frac{40}{3\beta}\hpl{0, +}{\beta}
\nonumber \\ & - \frac{20}{3\beta} \hpl{-, +}{\beta} + \frac{10}{3} \left(-2 + \frac{1}{\beta}\hpl{+}{\beta}\right) \log \frac{4 \bar E^2}{m_e^2}.
\end{align}
For $b^{(2)}_{\rm VV+S}$, $a^{(1)}_{\rm V+S}$ is obtained with $v_0^g\to v_0^a$, and the term
$\frac{10}{3}\frac{1+\beta^2}{\beta}\hpl{+}{\beta}$ is replaced by $\frac{20}{3\beta}\hpl{+}{\beta}$.

The remaining contributions to $h^{(2)}$, i.e.\ the hard parts of the real-virtual and double-real emission and the
real-virtual counterterms, $h^{(2)}_{\rm hard}\equiv h^{(2)}-h^{(2)}_{\rm VV+S}-h^{(2)}_{e^+e^-}$, are evaluated numerically
(Sec.~\ref{sec:computational}). Their dependence on the renormalization scale is, however, simple,
\begin{equation}
h^{(2)}_{\rm hard}(\bar\mu) = h^{(2)}_{\rm hard}(m_e) + \frac{1}{(4\pi)^2}\big(\beta_0-4\gamma_0\big)\, 4\pi g^{(1)}_{\rm hard}\, L_\mu
= h^{(2)}_{\rm hard}(m_e) + \frac{1}{(4\pi)^2}\,\frac{10}{3}\,J_0^g\, L_\mu ,
\end{equation}
and similarly for $b^{(2)}$ with $J_0^a$; the $e^+e^-$ contribution does not depend on $\bar\mu$. Combining with
Eq.~\eqref{eq:h2VVS} and using Eq.~\eqref{eq:g1split}, the full scale dependence of $h^{(2)}$ is
\begin{equation}\label{eq:h2mu}
h^{(2)}(\bar\mu) = h^{(2)}(m_e) + \frac{1}{(4\pi)^2}\Big\{\big(\beta_0-4\gamma_0\big)\Big[4\pi g^{(1)}\Big|_{L_\mu=0} + \frac32 L_\mu\Big] - 16\gamma_1\Big\} L_\mu ,
\end{equation}
and the same holds for $b^{(2)}$ with $g^{(1)}\to a^{(1)}$. Eq.~\eqref{eq:h2mu} is exactly what is required by the
renormalization group: using $d\alpha/d L_\mu=-\beta_0\alpha^2/(4\pi)$ and Eq.~\eqref{eq:gVRGE}, the combination
$g_V^2(\bar\mu)\,[1+\alpha g^{(1)}+\alpha^2 h^{(2)}]$ is independent of $\bar\mu$ at $\mathcal O(\alpha)$, because
$4\gamma_0+3=0$, and at $\mathcal O(\alpha^2)$, because of Eq.~\eqref{eq:h2mu}. The term proportional to $\beta_0$
compensates the running of $\alpha$ in $\alpha g^{(1)}$, the one proportional to $\gamma_0$ the one-loop running of
$g_V$ (or $C_V$) multiplying $\alpha g^{(1)}$, and the one proportional to $\gamma_1$ its two-loop running.

At $\beta =0$, this expression is finite and gives
\begin{equation}
    h_{\rm VV+S}^{(2)}(0,\bar E,\bar \mu) = \frac{1}{(4\pi)^2} \Bigg\{ \frac{5}{2} L_\mu^2 + \left(\frac{8}{3} \pi^2 - \frac{115}{6}\right) L_\mu + \frac{1559}{24} + \pi^2 \left(\frac{56}{3} - 40 \log(2)\right) + 28 \zeta_3 \Bigg\}.
\end{equation}

The correction to $a$, which determines radiative corrections to the electron-neutrino correlation and, for the neutron, to the $\beta$ asymmetry is given by
\begin{align}
 &   a^{(2)}(\beta,\bar E,\bar\mu) = g^{(2)}(\beta,\bar E,\bar\mu)   \pm \Biggl\{\frac{(1-\beta^2)^2}{\beta^3} \Bigg( \PolyLog{\left(-\sqrt{\frac{1-\beta}{1+\beta}}\right) } + \frac{1}{16} \log^2 \frac{1+\beta}{1-\beta} + \frac{\pi^2}{12} \Bigg)  \nonumber \\ & - 3 \frac{1-\beta^2}{\beta^2} \log\left( 1 + \sqrt{\frac{1-\beta}{1+\beta}} \right)  - \frac{2 (1-\beta^2)}{\beta^2} \log\frac{1+\beta}{2}   - \frac{\bar E^2}{12\beta^3 E_e^2}  - \frac{2}{3} \frac{1-\beta^2}{\beta^3} \frac{\bar E}{E_e} \nonumber \\
    & + \frac{1-\beta^2}{\beta^4} \log \frac{1+\beta}{1-\beta} \left( \frac{\bar E^2}{24 E_e^2} + \frac{\bar E}{3 E_e} + \beta \frac{2 - \beta+  \beta^2}{4}\right) +  (1-\beta^2)^{\frac{3}{2}} \frac{1+2\beta^2}{3\beta^4} \nonumber \\ & + \frac{1-\beta^2}{6\beta^4} (-2 - 9 \beta^2 + 12 \beta^3)\Biggr\}, 
\end{align}
and
\begin{align}
  &  \hat{a}^{(2)}(\beta, \bar \mu)  = \hat{g}^{(2)}(\beta,\bar\mu) 
  \pm \frac{1-\beta^2}{\beta^2} \Bigg\{
        \frac{(1-\beta^2)}{\beta} \Bigg( \PolyLog{\left(-\sqrt{\frac{1-\beta}{1+\beta}}\right) } + \frac{1}{16} \log^2 \frac{1+\beta}{1-\beta} + \frac{\pi^2}{12} \Bigg) \nonumber \\ &    - 3  \log\left( 1 + \sqrt{\frac{1-\beta}{1+\beta}} \right)  - 2 \log\frac{1+\beta}{2}      + \frac{2-3\beta + \beta^2}{4} \frac{1}{\beta} \log\frac{1+\beta}{1-\beta}+  (1-\beta^2)^{\frac{1}{2}} \frac{1+2\beta^2}{3\beta^2} \nonumber \\ &
+ \frac{1}{6\beta^2} (-2 - 9 \beta^2 + 12 \beta^3) \Bigg\}. \label{eq:da2}
\end{align}
Also $\hat{a}^{(2)}$ is independent of $\bar E$. 
Notice that in the massless limit, $\beta =1$, $\hat{a}^{(2)} = \hat{g}^{(2)}$.
The $\mathcal O(\alpha^2)$ correction to the $\beta$-$\nu$ correlation, $b^{(2)}_{\rm VV+S}$, is given by
\begin{align}\label{eq:b2VVS}
b^{(2)}_{\rm VV+S}(\beta,\bar{E},\bar\mu) &=\frac{1}{(4\pi)^2}\Bigg\{\big(\beta_0-4\gamma_0\big)\Big[4\pi\, a^{(1)}_{\rm V+S}\Big|_{L_\mu=0} + \frac32 L_\mu\Big] L_\mu - 16\,\gamma_1\, L_\mu \nonumber\\
& +\Bigg(8-\frac8\beta \hpl{+}{\beta}+\frac4{\beta^2}\hpl{+,+}{\beta}\Bigg)\log^2\frac{4\bar E^2}{m_e^2}\nonumber\\
&+\Bigg[-16-\frac8\beta \hpl{+}{\beta}+\frac{32}\beta \hpl{0,+}{\beta}+\frac{16}\beta \hpl{-,+}{\beta}+\frac{16}{\beta^2} \hpl{+,+}{\beta}-\frac{32}{\beta^2}\hpl{0,+,+}{\beta}\nonumber \\ & -\frac{16}{\beta^2}\hpl{-,+,+}{\beta} -\frac{16}{\beta^2}\hpl{+,0,+}{\beta}-\frac8{\beta^2} \hpl{+,-,+}{\beta}\Bigg]\log\frac{4\bar E^2}{m_e^2}\nonumber\\
&+\frac{128}{\beta^2} \hpl{0,0,+,+}{\beta}+\frac{64}{\beta^2}\big[\hpl{0,-,+,+}{\beta}+\hpl{0,+,0,+}{\beta}+\hpl{-,0,+,+}{\beta}\big]\nonumber\\
&+\frac{32}{\beta^2}\big[ \hpl{0,+,-,+}{\beta}+\hpl{-,-,+,+}{\beta}+ \hpl{-,+,0,+}{\beta}\big]+\frac{16}{\beta^2}\hpl{-,+,-,+}{\beta} \nonumber\\
& +\frac4{\beta^2}\hpl{+,+,+,+}{\beta} -\frac{2(1+3\beta^2)}{\beta^3}\hpl{+,0,+,+}{\beta} -\frac{1-5\beta^2}{\beta^3}\hpl{+,-,+,+}{\beta}\nonumber\\
&-\frac{16}\beta \hpl{+,+,0,+}{\beta}-\frac8\beta \hpl{+,+,-,+}{\beta}-\frac{4(11+2\beta^2)}{\beta^2}\hpl{0,+,+}{\beta}\nonumber\\
& -\frac{2(19+2\beta^2)}{\beta^2} \hpl{-,+,+}{\beta} -\frac{2(6+7\beta^2)}{3\beta^3} \hpl{+,+,+}{\beta} -\frac{\pi^2(1-\beta^2)}{\beta^3}\hpl{+,-}{\beta}\nonumber\\
&-\frac{48}\beta\big[2 \hpl{0,+}{\beta}+\hpl{-,+}{\beta}\big] -\frac{2\pi^2(1+3\beta^2)}{\beta^3}\hpl{+,0}{\beta} \nonumber\\
&  +\frac{16(1+21\beta^2+9\beta^4)}{9\beta^4}\hpl{+,+}{\beta} +\frac{4\pi^2(5-4\beta^2)}{\beta^2}\Bigg[\hpl{0}{\beta}+\hpl{+}{\sqrt{\frac{1-\beta}{1+\beta}}}\Bigg] \nonumber\\
&  +\frac{4\pi^2(1+3\beta^2)}{\beta^3}\hpl{0,+}{\sqrt{\frac{1-\beta}{1+\beta}}} +\frac{2\pi^2(1-4\beta^2)}{\beta^2}\hpl{-}{\beta}\nonumber\\
&+\bigg[\frac{4(55\beta^2-24)}{27\beta^3}+\frac{2\pi^2}{9\beta^3}\big(10\beta^2-12-9(1-\beta^2)\log2\big) +\frac{6(1+\beta^2)}{\beta^3}\zeta_3\bigg]\hpl{+}{\beta}\nonumber\\
&+\frac{12623}{216}+\frac{32}{9\beta^2}+\Big(4-\frac{12}{\beta^2}\Big)\zeta_3-\frac{\pi^4(1+3\beta^2)}{\beta^3}\nonumber\\
&+\pi^2\Big[\frac{65}9-8\log2+\frac{68-36\log2}{3\beta^2}+\frac{16-(16+164\beta^2)\sqrt{1-\beta^2}}{9\beta^4}\Big]\Bigg\}.
\end{align}

\begin{figure}[t]
\centering
\includegraphics[width=0.9\textwidth]{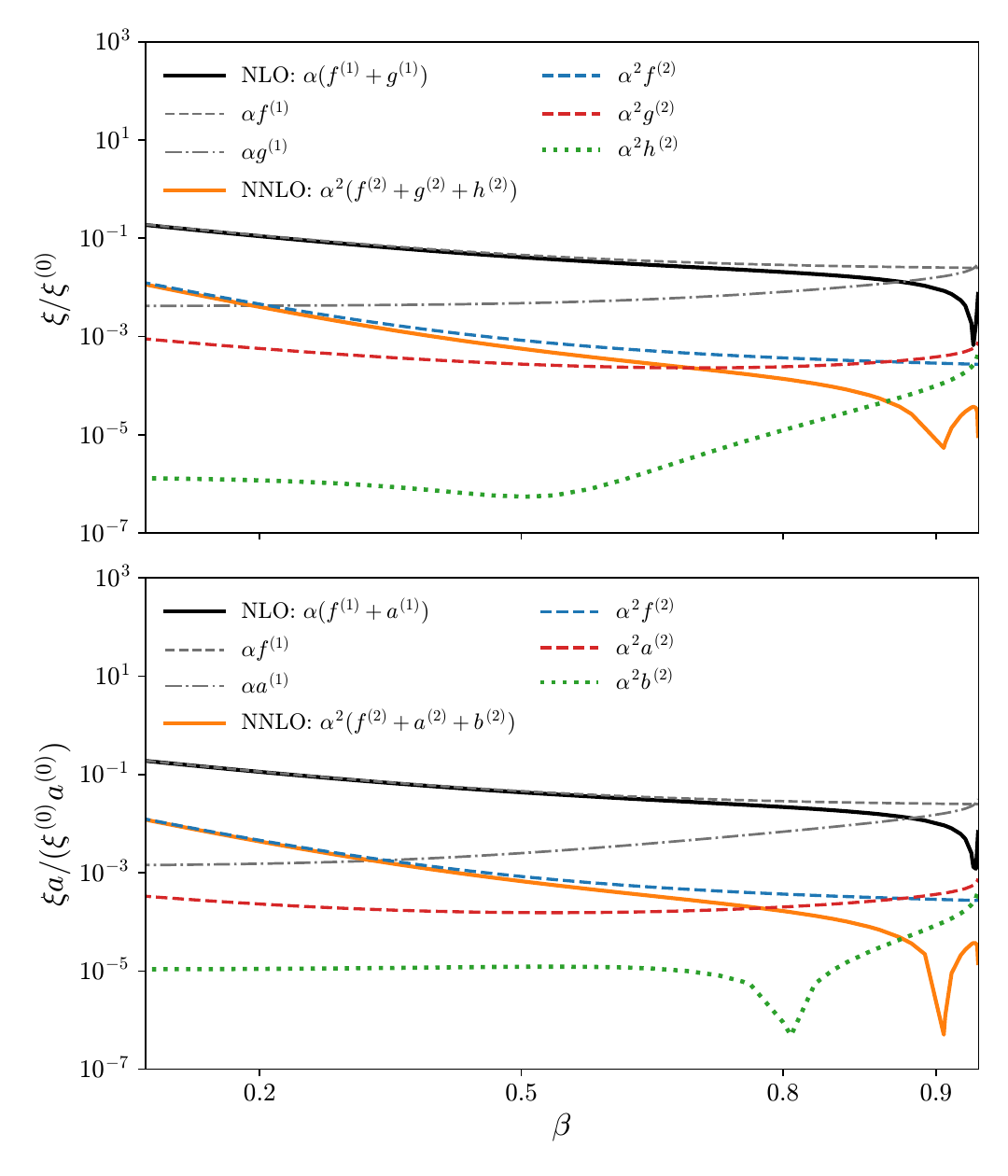}
\caption{Absolute values of the radiative corrections to $\xi(\beta,\bar E)/\xi^{(0)}$ (top panel),
which determines the neutron decay rate, the $\beta$ spectrum and the neutron-neutrino correlation $B$, and to $\xi(\beta,\bar E)\hat{a}(\beta,\bar E)/(\xi^{(0)}a^{(0)})$ (bottom panel), which affects the $a$ and $A$ decay correlations, as a function of the electron velocity $\beta$. The Fermi function is expanded at fixed order in $\alpha$, and $\bar\mu = m_e$. Dips in the curves correspond to sign changes.
}
\label{fig:neutron}
\end{figure}

\begin{figure}[t]
\centering
\includegraphics[width=0.9\textwidth]{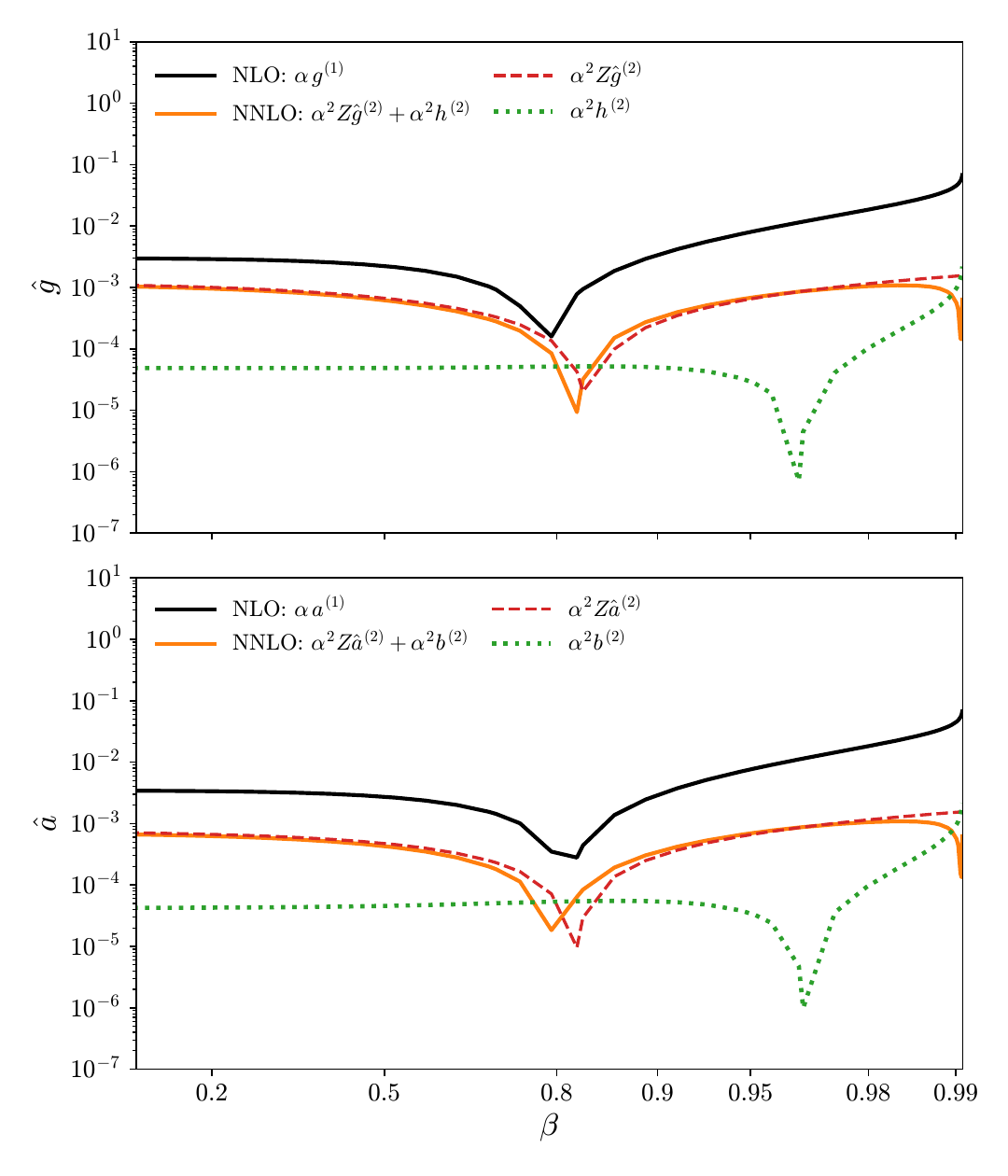}
\caption{Absolute values of the radiative corrections to $\hat{g}(\beta,\bar E)$ (top panel),
which contributes to the decay rate and the $\beta$ spectrum, and to $\hat{a}(\beta,\bar E)$ (bottom panel), which affects the electron-neutrino correlation $a$, for the decay of $^{26m}$Al, as a function of the electron velocity $\beta$. The Fermi function is factored out and kept to all orders in $\alpha Z$, and $\bar\mu = m_e$. Dips in the curves correspond to sign changes.
}
\label{fig:26Al}
\end{figure}

The size of the $\alpha^2 Z^2$,
$\alpha^2 Z$ and $\alpha^2$ corrections is shown in Fig.~\ref{fig:neutron} in the case of neutron decay, and Fig.~\ref{fig:26Al}
for the decay of $^{26m}$Al, one of the most precise $0^+ \rightarrow 0^+$ decays. In these plots we show 
 various components of the $F$, $g$ and $a$ functions, which are scale dependent. For illustration, we set $\bar{\mu} = m_e$. 

Fig.~\ref{fig:neutron} shows the NLO (black) and NNLO (orange) radiative corrections to 
$\xi(\beta,  \bar E)$ (top panel),
which determine the neutron decay rate, $\beta$ spectrum and the neutron-neutrino correlation $B$, and to $\xi(\beta, \bar E) \hat{a}(\beta,\bar E)$ (bottom panel), which affects the neutron-electron $A$ and electron-neutrino correlation $a$, as a function of the electron velocity $\beta$. 
The dashed and dot-dashed gray lines show 
the one-loop Fermi and Sirlin functions, respectively.
The $\mathcal O(\alpha)$ corrections are dominated by the Fermi function, with the Sirlin function contributing at the $10^{-2}$ level for most values of $\beta$. 
At $\mathcal O(\alpha^2)$, we show separately the $\mathcal O(\alpha^2)$ correction to the Fermi function, $f^{(2)}$ (blue dashed line), and the corrections from $g^{(2)}$ (red dashed line), which for $Z> 1$ would be enhanced by $Z$, and $h^{(2)}$ (green dotted line).
The Fermi function is still the dominant effect, especially at small $\beta$. $g^{(2)}$ contributes at the $10^{-3}$ level, and it becomes comparable to the Fermi function for $\beta \gtrsim 0.5$. 
The correction from 
$h^{(2)}$ is very small,  $\lesssim 10^{-4}$, 
for most values of $\beta$. The relative size of the corrections to the rate and to the function needed for the calculation of the decay asymmetries is similar.
The pattern of these corrections can be understood by looking at the analytical expressions for $F$, $g^{(2)}$ and the VV+S part of $h^{(2)}$. Even in the case of $Z=1$ and for $\beta \neq 0$, these corrections scale as  $\pi^2 \alpha^2$, $\alpha^2$ and $\alpha^2/\pi^2$, with natural coefficients in these units. 

In the case of $^{26m}$Al, we include the Fermi function at all orders. Fig.~\ref{fig:26Al} shows that the contributions of $\hat{g}^{(1)}$  and $\hat{g}^{(2)}$ are of similar size, due to the $Z$ enhancement of the latter. Also in this case, the correction from $h^{(2)}$ is significantly smaller. As previously mentioned, and further discussed in Section~\ref{sec:computational}, our results agree with Ref.~\cite{Cao:2026iuy}.

\section{Phenomenological implications}
\label{sec:pheno}

\begin{table}[t]
\centering
\small
\setlength{\tabcolsep}{4pt}
\begin{tabular}{|c|c|c||c|c|c|}
\hline
& $\mathcal{Q}_{EC}$ & $\mu_\pi$ & $\overline{P}(\alpha)$ & $\overline{P}(\alpha,\alpha^2 Z)$ & $\overline{P}(\alpha,\alpha^2Z,\alpha^2)$ \\
& (keV) & (MeV) & & & \\
\hline
$n$ & $1292.581^{\,*}$ & $139$ & $1.75263(41)_{g_V}(8)_{\mu}$ & $1.75323(41)_{g_V}(1)_{\mu}$ & $1.75327(41)_{g_V}(0)_{\mu}$ \\ \hline
$^{10}$C & $1907.99(7)$ & 55.9 & $2.39146(56)_{g_V}(85)_{\mu}$ & $2.39308(57)_{g_V}(0)_{\mu}$ & $2.39313(57)_{g_V}(1)_{\mu}$ \\
$^{14}$O & $2831.54(8)$ & 53.9 & $44.394(10)_{g_V}(20)_{\mu}$ & $44.436(10)_{g_V}(0)_{\mu}$ & $44.438(10)_{g_V}(0)_{\mu}$ \\
$^{26m}$Al & $4232.7(2)$ & 46.7 & $494.56(12)_{g_V}(36)_{\mu}$ & $495.37(12)_{g_V}(2)_{\mu}$ & $495.39(12)_{g_V}(2)_{\mu}$ \\
$^{26}$Si & $4840.9(1)$ & 45.8 & $1061.96(25)_{g_V}(83)_{\mu}$ & $1063.84(25)_{g_V}(4)_{\mu}$ & $1063.87(25)_{g_V}(5)_{\mu}$ \\
$^{34}$Cl & $5491.66(5)$ & 43.1 & $2058.01(49)_{g_V}(195)_{\mu}$ & $2062.48(49)_{g_V}(13)_{\mu}$ & $2062.55(49)_{g_V}(13)_{\mu}$ \\
$^{34}$Ar & $6061.83(8)$ & 42.5 & $3513.86(83)_{g_V}(351)_{\mu}$ & $3521.96(83)_{g_V}(25)_{\mu}$ & $3522.09(83)_{g_V}(26)_{\mu}$ \\
$^{38m}$K & $6044.24(5)$ & 41.6 & $3394.75(80)_{g_V}(358)_{\mu}$ & $3403.04(80)_{g_V}(27)_{\mu}$ & $3403.16(80)_{g_V}(28)_{\mu}$ \\
$^{38}$Ca & $6612.12(7)$ & 41.1 & $5480.4(13)_{g_V}(61)_{\mu}$ & $5494.5(13)_{g_V}(5)_{\mu}$ & $5494.7(13)_{g_V}(5)_{\mu}$ \\
$^{42}$Sc & $6426.3(1)$ & 40.3 & $4601.9(11)_{g_V}(53)_{\mu}$ & $4614.4(11)_{g_V}(4)_{\mu}$ & $4614.6(11)_{g_V}(5)_{\mu}$ \\
$^{46}$V & $7052.4(1)$ & 39.2 & $7403.8(17)_{g_V}(93)_{\mu}$ & $7425.9(18)_{g_V}(9)_{\mu}$ & $7426.1(18)_{g_V}(9)_{\mu}$ \\
$^{50}$Mn & $7634.45(7)$ & 38.6 & $11012.3(26)_{g_V}(150)_{\mu}$ & $11048.1(26)_{g_V}(15)_{\mu}$ & $11048.5(26)_{g_V}(16)_{\mu}$ \\
$^{54}$Co & $8244.4(3)$ & 38.4 & $16119.9(38)_{g_V}(236)_{\mu}$ & $16176.7(38)_{g_V}(27)_{\mu}$ & $16177.3(38)_{g_V}(27)_{\mu}$ \\
\hline
\end{tabular}
\caption{Combination $\overline{P}$ of the phase space factor, inner and outer radiative corrections (rate), in units of $m_e^5$, for the neutron and for the superallowed $0^+\rightarrow 0^+$ transitions (parent nucleus shown). The columns show $\overline{P}$ at $\mathcal O(\alpha)$, including the $\mathcal O(\alpha^2 Z)$ corrections, and including the $\mathcal O(\alpha^2)$ corrections obtained in this work. In each entry, the uncertainties refer to the last digits of the central value (the same in each row); the first is induced by $g_V$, the second is half of the spread for $\mu_{\rm ext}\in\{E_0,2E_0,4E_0\}$, with central value $\mu_{\rm ext}=2E_0$. For the neutron, the second column gives the endpoint energy $E_0$ (keV, marked $^*$), $g_V$ is evolved from $M_{\pi^\pm}$, and the Fermi function is expanded to $\mathcal O(\alpha^2)$; for the nuclei $C_{\rm eff}^{(g_V)}$ is matched at $\mu_\pi$ and the Fermi function is kept to all orders.}
\label{tab:Pbar}
\end{table}

In the EFT formalism of 
 Ref.~\cite{Cirigliano:2024msg}, 
the $\mathcal O(\alpha^2 Z)$ 
and $\mathcal O(\alpha^2)$ corrections computed in this work contribute to the ``outer corrections''  $\tilde\delta_R' (E_e,\bar\mu)$, which are  given by
\begin{align}\label{eq:drp}
 \tilde      \delta_R' (E_e,\bar\mu) = \alpha \, \hat{g}^{(1)}(\beta,\bar E,\bar\mu) + \alpha^2 Z \, \hat{g}^{(2)}(\beta,\bar\mu) + \alpha^2 h^{(2)}(\beta,\bar E,\bar\mu). 
\end{align}
These can be combined with the Fermi function and with the coefficient $C_{\text{eff}}^{(g_V)}$ to provide a quantity independent of the renormalization scale. As in Ref.~\cite{Crosas:2025xyv}, we define 
\begin{equation}\label{combscale}
\overline{P} =   \left[C_\text{eff}^{(g_V)}\right]^2\bar f (1 + \bar\delta_R^\prime),
\end{equation}
where the phase space factor $\bar f$ is given by 
\begin{equation}\label{eq:PS}
 \bar f(\bar\mu) =  \frac{1}{m_e^5} \int_{m_e}^{E_0} d E_e p_e E_e (E_0 - E_e)^2   \, 
 \bar F (\beta, \bar\mu).
\end{equation}
In the phase space factor, we turn off all nuclear finite size corrections. These corrections are phenomenologically important, but they go beyond the leading-order heavy particle Lagrangian described in Eq.~\eqref{eq:Lpm}. For an updated discussion of finite size corrections in the EFT formalism, see Ref.~\cite{Novario:2026wfm}. 
The bar  on $\delta_R^\prime$ in Eq.~\eqref{combscale} denotes the phase-space average, defined as 
\begin{align}
\bar \delta^\prime_R(\bar\mu) = \frac{\int_{m_e}^{E_0} d E_e p_e E_e (E_0 - E_e)^2  
    \, 
 \bar F (\beta, \bar\mu) \,  
    \tilde \delta_R^\prime(E_e,\bar\mu)  }{\int_{m_e}^{E_0} d E_e  p_e E_e (E_0 - E_e)^2\, 
 \bar F (\beta, \bar\mu)  }.
\label{eq:PSaverage}
 \end{align}
In the case of the neutron, we can define a similar quantity
\begin{equation}
    \overline{P}_n  = |g_V(\bar\mu)|^2     \frac{1}{m_e^5} \int_{m_e}^{E_0 }  d  E_e p_e E_e (E_0 - E_e)^2 \left( F(\beta,\bar\mu) + g(\beta,\bar E,\bar \mu)  \right),
\end{equation}
where we treat the Fermi function at fixed order in $\alpha$.
To further estimate the impact on the decay correlations, 
for the neutron we define 
\begin{equation}
    \overline{A}_n = |g_V(\bar \mu)|^2     \frac{1}{m_e^5} \int_{m_e}^{E_0 }  d  E_e p_e E_e (E_0 - E_e)^2 \left( F(\beta,\bar\mu) + a(\beta,\bar E,\bar \mu)  \right),
\end{equation}
with the analogous definition, but all order Fermi function, for superallowed decays.

As $g_V$ and $C_{\text{eff}}^{(g_V)}$ are determined in the $\overline{\text{MS}}_\chi$ scheme, in this section we switch to the same scheme, by using Eq.~\eqref{eq:muchi} in  the evaluation of the ultrasoft corrections.
Table \ref{tab:Pbar}
 shows the value of $\overline{P}_n$, for neutron decay, and $\overline{P}$, for superallowed decays, at different orders in $\alpha$. We calculate $\overline P$ for 12 superallowed transitions for which \textit{ab initio} evaluations of $\delta_{\text{NS}}$ are available \cite{Novario:2026wrt}.
To assess the residual scale dependence, we
 evaluate 
 $\overline{P}$ for three values of $\bar \mu_\chi = \mu_{\text{ext}}$, using $\bar{\mu}_{\text{ext}} = 2 E_0$ as central value, and $\bar{\mu}_\text{ext} = \{E_0, 4 E_0\}$ to determine the error.
The value of $E_0$ for the neutron is given in the first row of Table~\ref{tab:Pbar}. In the case of superallowed decays, $E_0 = \mathcal Q_{\text{EC}} - m_e$, with $\mathcal Q_{\text{EC}}$ also given in Table~\ref{tab:Pbar}.
$g_V$ and $C_{\text{eff}}^{(g_V)}$ 
are evaluated at the initial scale $\mu_\pi$,
given by Eq.~\eqref{eq:matchscale} in the case of superallowed decays and by $\mu_\pi = M_{\pi^\pm}$ in the case of the neutron.
The coefficients are then evolved down to $\mu_{\text{ext}}$. In the $\mathcal O(\alpha)$ calculation, we use the two-loop running of $\alpha$, $g_V$ and $C_{\text{eff}}^{(g_V)}$, with anomalous dimensions that include $\beta_1$ in Eq.~\eqref{eq:beta_alpha}, 
$\gamma_1$ in Eq.~\eqref{eq:gVRGE} and the second term in Eq.~\eqref{eq:CeffRG}, which starts at $\mathcal O(\alpha^2)$. 
For the $\mathcal O(\alpha^2)$ results we include $\beta_2$, $\gamma_2$ and the $\mathcal O(\alpha^3 Z^2)$ term in Eq.~\eqref{eq:CeffRG}.
For each system, we show two errors. The first error, denoted by the subscript $g_V$, is the error induced by  nonperturbative contributions to the $\gamma W$ box, given in Eq.~
\eqref{eq:gVerror}. The second error, denoted by the subscript $\mu$, comes from the residual scale variation. 

\begin{figure}[t]
\centering
\includegraphics[width=0.75\textwidth]{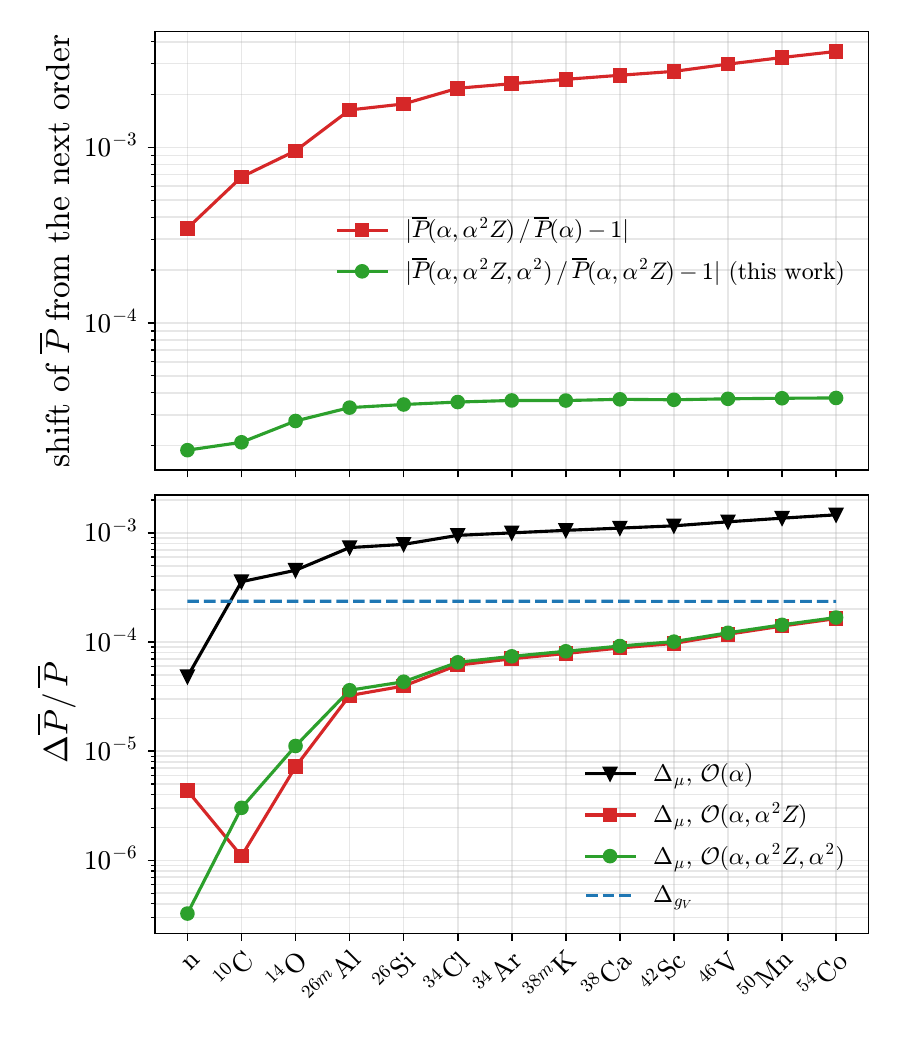}
\caption{Perturbative corrections to $\overline{P}$ (rate) for the neutron and the superallowed $0^+\rightarrow 0^+$ emitters, ordered by the
charge $Z$ of the daughter nucleus. Top: shift from adding the next order, $|\overline{P}(\alpha,\alpha^2Z)/\overline{P}(\alpha)-1|$ (squares) and
$|\overline{P}(\alpha,\alpha^2Z,\alpha^2)/\overline{P}(\alpha,\alpha^2Z)-1|$ (circles), evaluated at $\mu_{\rm ext}=2E_0$. Bottom: relative uncertainties. $\Delta_\mu \overline{P}/\overline{P}$ is half of the spread of $\overline{P}$ for $\mu_{\rm ext}\in\{E_0,2E_0,4E_0\}$,
divided by its value at $\mu_{\rm ext}=2E_0$, at $\mathcal O(\alpha)$ (triangles), $\mathcal O(\alpha,\alpha^2 Z)$ (squares) and
$\mathcal O(\alpha,\alpha^2Z,\alpha^2)$ (circles); the dashed line shows the uncertainty induced by $g_V$. For the
neutron the Fermi function is expanded to $\mathcal O(\alpha^2)$ and $g_V$ is evolved from $M_{\pi^\pm}$; for the nuclei the Fermi
function is kept to all orders in $\alpha Z$ and $C^{(g_V)}_{\rm eff}$ is matched at $\mu_\pi$.}
\label{fig:pbar}
\end{figure}

For neutron decay, the $\mathcal O(\alpha^2 Z^2)$ and 
$\mathcal O(\alpha^2 Z)$ corrections shift $\bar P_n$ by about $3.5\cdot 10^{-4}$ with respect to the $\mathcal O(\alpha)$ evaluation.  
The two corrections partially cancel. Including only the two-loop component of $F(\beta)$, $f^{(2)}$,  would result in a relative increase of
$\overline{P}_n$ by $6\cdot 10^{-4}$, while $g^{(2)}$ reduces the correction to what is shown in Table~\ref{tab:Pbar}.
$h^{(2)}$ shifts $\overline P_n$ by $2\cdot 10^{-5}$, and it is thus negligible at the current level of accuracy.
In the case of superallowed decays, we use the all-order Fermi function so that $\overline{P}(\alpha)$ 
only includes the one-loop Sirlin function, $\hat{g}^{(1)}$,
and $\overline{P}(\alpha, \alpha^2 Z)$ the correction $\hat{g}^{(2)}$.
As already remarked in Ref.~\cite{Crosas:2025xyv}, and well known in the $\beta$ decay literature \cite{Sirlin:1986cc,Jaus:1970tah,Jaus:1986te}, $\mathcal O(\alpha^2 Z)$ corrections are important, reaching few $\times 10^{-3}$ for the heavier systems.
$h^{(2)}$ contributes to $\overline{P}$ at the level of few $\times 10^{-5}$. As shown in Fig.~\ref{fig:pbar}, the $h^{(2)}$ correction is very similar across different isotopes.
Fig.~\ref{fig:pbar} also shows the theoretical uncertainties on $\overline P$. After the inclusion of the $\mathcal O(\alpha^2 Z)$ terms, the scale variation becomes, for most isotopes, subdominant with respect to the error on $g_V$, but approaching it for the heaviest. Including $h^{(2)}$ does not further reduce the scale uncertainty, which is dominated by missing $\mathcal O(\alpha^3 Z^2)$ terms.

\begin{figure}[t]
\centering
\includegraphics[width=0.75\textwidth]{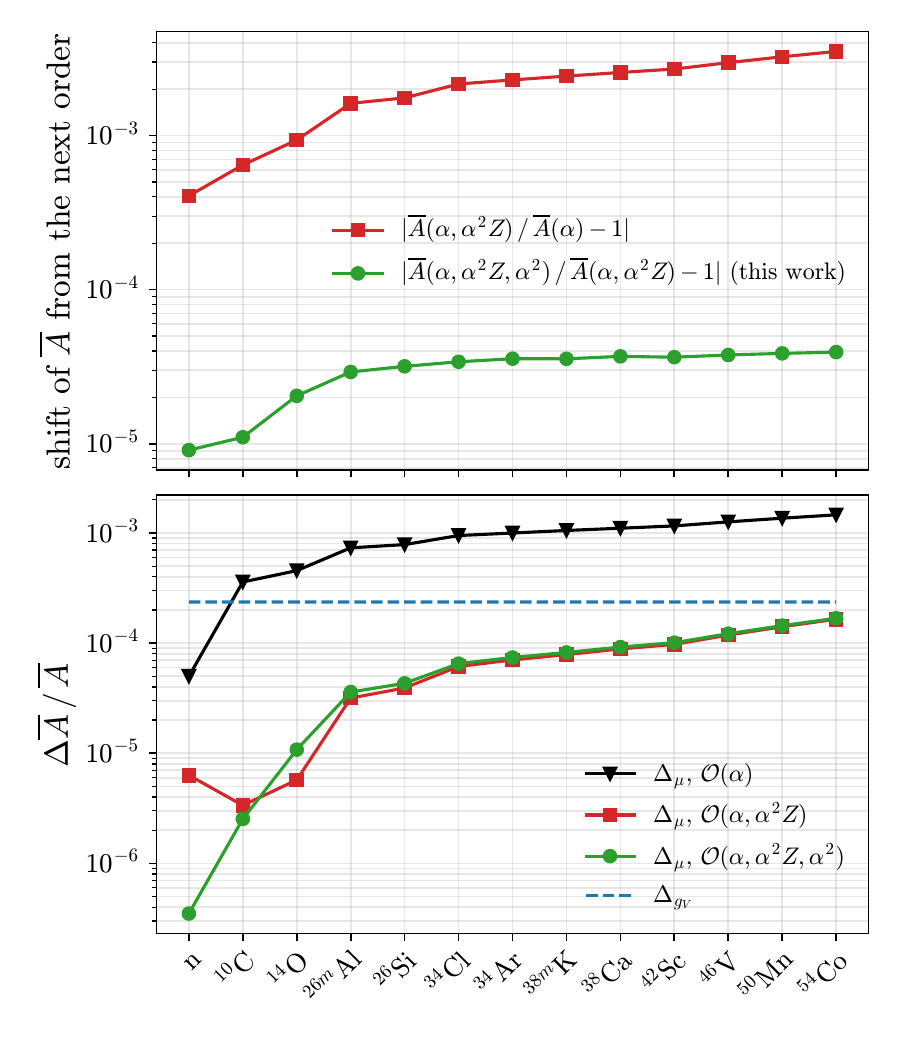}
\caption{Perturbative corrections to $\overline{A}$ ($\beta$-$\nu$ correlation) for the neutron and the superallowed $0^+\rightarrow 0^+$ emitters, ordered by the
charge $Z$ of the daughter nucleus. Top: shift from adding the next order, $|\overline{A}(\alpha,\alpha^2Z)/\overline{A}(\alpha)-1|$ (squares) and
$|\overline{A}(\alpha,\alpha^2Z,\alpha^2)/\overline{A}(\alpha,\alpha^2Z)-1|$ (circles), evaluated at $\mu_{\rm ext}=2E_0$. Bottom: relative uncertainties. $\Delta_\mu \overline{A}/\overline{A}$ is half of the spread of $\overline{A}$ for $\mu_{\rm ext}\in\{E_0,2E_0,4E_0\}$,
divided by its value at $\mu_{\rm ext}=2E_0$, at $\mathcal O(\alpha)$ (triangles), $\mathcal O(\alpha,\alpha^2 Z)$ (squares) and
$\mathcal O(\alpha,\alpha^2Z,\alpha^2)$ (circles); the dashed line shows the uncertainty induced by $g_V$. For the
neutron the Fermi function is expanded to $\mathcal O(\alpha^2)$ and $g_V$ is evolved from $M_{\pi^\pm}$; for the nuclei the Fermi
function is kept to all orders in $\alpha Z$ and $C^{(g_V)}_{\rm eff}$ is matched at $\mu_\pi$.}
\label{fig:abar}
\end{figure}

Table~\ref{tab:Abar} shows the corrections to $\overline A$, which 
show a similar pattern as $\overline P$. $\mathcal O(\alpha^2)$ terms give a $4\cdot 10^{-4}$ correction to $\overline A$ in the case of neutron decay, and reach the $10^{-3}$ level for heavier systems. In the case of neutron decay, the ratio $\overline{A}/\overline{P}-1$, which enters in the experimental determination of $g_A/g_V$, is  $1.44 \cdot 10^{-3}$ at $\mathcal O(\alpha)$ and $1.49 \cdot 10^{-3}$ at $\mathcal O(\alpha^2)$. 
The isotopic dependence of $\bar A$ and its theoretical error is shown in Fig.~\ref{fig:abar}.
For the $A$ asymmetry, we stress that, while we focused our discussion on the neutron, the same formalism can be applied to any  1/2 $\rightarrow 1/2$ transition. The corrections we computed can thus be directly applied to the extraction of the ratio of Gamow-Teller and Fermi matrix elements from mirror decays such as $^{13}$N $\rightarrow$ $^{13}$C or  $^{19}$Ne $\rightarrow$ $^{19}$F, for which new experimental efforts are underway
\cite{King:2026vjs,Brodeur:2023eul}.

\begin{table}[t]
\centering
\small
\setlength{\tabcolsep}{4pt}
\begin{tabular}{|c|c|c||c|c|c|}
\hline
& $\mathcal{Q}_{EC}$ & $\mu_\pi$ & $\overline{A}(\alpha)$ & $\overline{A}(\alpha,\alpha^2 Z)$ & $\overline{A}(\alpha,\alpha^2Z,\alpha^2)$ \\
& (keV) & (MeV) & & & \\
\hline
$n$ & $1292.581^{\,*}$ & $139$ & $1.75516(42)_{g_V}(9)_{\mu}$ & $1.75587(42)_{g_V}(1)_{\mu}$ & $1.75589(42)_{g_V}(0)_{\mu}$ \\ \hline
$^{10}$C & $1907.99(7)$ & 55.9 & $2.39477(57)_{g_V}(86)_{\mu}$ & $2.39632(57)_{g_V}(1)_{\mu}$ & $2.39634(57)_{g_V}(1)_{\mu}$ \\
$^{14}$O & $2831.54(8)$ & 53.9 & $44.430(10)_{g_V}(20)_{\mu}$ & $44.472(11)_{g_V}(0)_{\mu}$ & $44.473(11)_{g_V}(0)_{\mu}$ \\
$^{26m}$Al & $4232.7(2)$ & 46.7 & $494.72(12)_{g_V}(36)_{\mu}$ & $495.52(12)_{g_V}(2)_{\mu}$ & $495.53(12)_{g_V}(2)_{\mu}$ \\
$^{26}$Si & $4840.9(1)$ & 45.8 & $1062.14(25)_{g_V}(83)_{\mu}$ & $1064.00(25)_{g_V}(4)_{\mu}$ & $1064.04(25)_{g_V}(5)_{\mu}$ \\
$^{34}$Cl & $5491.66(5)$ & 43.1 & $2058.10(49)_{g_V}(195)_{\mu}$ & $2062.54(49)_{g_V}(13)_{\mu}$ & $2062.61(49)_{g_V}(13)_{\mu}$ \\
$^{34}$Ar & $6061.83(8)$ & 42.5 & $3513.68(83)_{g_V}(351)_{\mu}$ & $3521.75(83)_{g_V}(25)_{\mu}$ & $3521.87(83)_{g_V}(26)_{\mu}$ \\
$^{38m}$K & $6044.24(5)$ & 41.6 & $3394.60(80)_{g_V}(358)_{\mu}$ & $3402.85(80)_{g_V}(27)_{\mu}$ & $3402.97(80)_{g_V}(28)_{\mu}$ \\
$^{38}$Ca & $6612.12(7)$ & 41.1 & $5479.7(13)_{g_V}(61)_{\mu}$ & $5493.7(13)_{g_V}(5)_{\mu}$ & $5493.9(13)_{g_V}(5)_{\mu}$ \\
$^{42}$Sc & $6426.3(1)$ & 40.3 & $4601.5(11)_{g_V}(53)_{\mu}$ & $4613.9(11)_{g_V}(4)_{\mu}$ & $4614.1(11)_{g_V}(5)_{\mu}$ \\
$^{46}$V & $7052.4(1)$ & 39.2 & $7402.5(17)_{g_V}(93)_{\mu}$ & $7424.5(18)_{g_V}(9)_{\mu}$ & $7424.7(18)_{g_V}(9)_{\mu}$ \\
$^{50}$Mn & $7634.45(7)$ & 38.6 & $11009.6(26)_{g_V}(150)_{\mu}$ & $11045.3(26)_{g_V}(16)_{\mu}$ & $11045.7(26)_{g_V}(16)_{\mu}$ \\
$^{54}$Co & $8244.4(3)$ & 38.4 & $16115.1(38)_{g_V}(236)_{\mu}$ & $16171.7(38)_{g_V}(27)_{\mu}$ & $16172.3(38)_{g_V}(27)_{\mu}$ \\
\hline
\end{tabular}
\caption{Combination $\overline{A}$ of the phase space factor, inner and outer radiative corrections ($\beta$-$\nu$ correlation), in units of $m_e^5$, for the neutron and for the superallowed $0^+\rightarrow 0^+$ transitions (parent nucleus shown). The columns show $\overline{A}$ at $\mathcal O(\alpha)$, including the $\mathcal O(\alpha^2 Z)$ corrections, and including the $\mathcal O(\alpha^2)$ corrections obtained in this work. In each entry, the uncertainties refer to the last digits of the central value (the same in each row); the first is induced by $g_V$, the second is half of the spread for $\mu_{\rm ext}\in\{E_0,2E_0,4E_0\}$, with central value $\mu_{\rm ext}=2E_0$. For the neutron, the second column gives the endpoint energy $E_0$ (keV, marked $^*$), $g_V$ is evolved from $M_{\pi^\pm}$, and the Fermi function is expanded to $\mathcal O(\alpha^2)$; for the nuclei $C_{\rm eff}^{(g_V)}$ is matched at $\mu_\pi$ and the Fermi function is kept to all orders.}
\label{tab:Abar}
\end{table}

\subsection{The measured $\beta$-$\nu$ correlation: proton-recoil observables}
\label{sec:recoil}

The functions $a$ and $b^{(2)}$ describe the correlation between the electron and the true antineutrino
momentum, with all photons integrated over. This idealized correlation is not directly accessible. Experiments such as
aSPECT~\cite{Beck:2019xye,Beck:2023hnt}, aCORN~\cite{Hassan:2020hrj} and Nab~\cite{Nab:2018toa} infer the antineutrino
direction from the momentum of the recoiling proton. When a real photon is emitted, it takes part of the momentum
balance, and the reconstructed angle differs from the true one. Radiative corrections therefore also move events
between angular bins. The $\mathcal O(\alpha)$ part of this effect is known~\cite{Gluck:2022ogz}; here we compute it
at $\mathcal O(\alpha^2)$ for the neutron.

In the static limit the proton momentum is $\vec p_p=-(\vec p_e+\vec p_\nu+\sum_i\vec k_i)$, where $\vec k_i$ are the
momenta of the real photons. 
We use the recoil variable
\begin{equation}\label{eq:cstar}
    c^* \equiv \frac{|\vec p_p|^2-|\vec p_e|^2-\bar E^2}{2\,|\vec p_e|\,\bar E}\,,
\end{equation}
which is linear in the proton kinetic energy, $T_p=|\vec p_p|^2/(2m_p)$, and equals $\cos\theta_{e\nu}$ when no photon
is emitted. With the definitions of Sec.~\ref{sec:tree}, the neutron distribution in $E_e$ and $c^*$ is
\begin{equation}\label{eq:recoildist}
    \frac{d\Gamma}{dE_e\,dc^*} \propto p_eE_e\bar E^2\Big\{\xi^{(0)}\Big[F+g+a^{(0)}\beta c^*\big(F+a\big)\Big]+\Delta_n(\beta,\bar E,c^*)\Big\}.
\end{equation}
The term $\Delta_n$ is the migration: the contributions with real photons binned in $c^*$, minus the same
contributions binned in $\cos\theta_{e\nu}$. It is normalized such that the tree level is $\xi^{(0)}(1+a^{(0)}\beta c^*)$,
and $\Delta_n=\Delta_F+\lambda^2\Delta_{GT}$. The Gamow--Teller integrand is the Fermi one at $p_\nu\to(3E_\nu,-\vec p_\nu)$,
because the photon couples to the static nucleon independently of its spin. We expand
$\Delta_n=\alpha\Delta^{(1)}+\alpha^2Z\Delta^{(2)}+\alpha^2\tilde\Delta^{(2)}$, with $Z=1$, following the convention for $g$ and $h$.
Virtual corrections and soft photons do not change $\vec p_p$, so they drop out of $\Delta_n$, together with all soft
subtraction terms. At $\mathcal O(\alpha^2)$ the migration receives contributions only from the hard part of the RV
diagrams and from the single-soft and hard RR terms. Their infrared poles are proportional to the one-photon emission
and cancel bin by bin. Integrated over all $c^*$ the migration vanishes, so the rate is unchanged. However, real
emission can populate $c^*<-1$, which is outside the tree-level range. We therefore define the shift of the effective
correlation at fixed $E_e$ by a fit of $N(1+a\beta c^*)$, with free normalization $N$ and Poisson weights, to the
distribution on $c^*\in[-1,1]$. To leading order in $a^{(0)}\beta$ it is the first moment
\begin{equation}\label{eq:daeff}
    \frac{\delta a_{\rm eff}}{a^{(0)}} \simeq \frac{3}{2\xi^{(0)}a^{(0)}\beta}\int_{-1}^{1}dc^*\,c^*\,\Delta_n\,.
\end{equation}

We compute $\Delta_n$ from the same squared amplitudes as $g$ and $a$, before their projection onto the two
structures. At fixed photon momenta they are linear in the antineutrino momentum. The integral over the antineutrino
direction is therefore done analytically in each bin, while the photon phase space is integrated numerically on the
grids of Sec.~\ref{sec:computational}. We use 20 bins in $c^*\in[-1,1]$ plus the region $c^*<-1$, at 16 electron
energies across the neutron spectrum, with $E_0=1.292581$~MeV. For the full-spectrum fits the bin contents are
interpolated between these energies. The $1/\varepsilon$ poles cancel bin by bin, and the sum over
all bins vanishes to $10^{-13}$. At $\mathcal O(\alpha)$ we reproduce the recoil-type correction of
Ref.~\cite{Gluck:2022ogz} (Fig.~6a there).

\begin{figure}[t]
\centering
\includegraphics[width=0.75\textwidth]{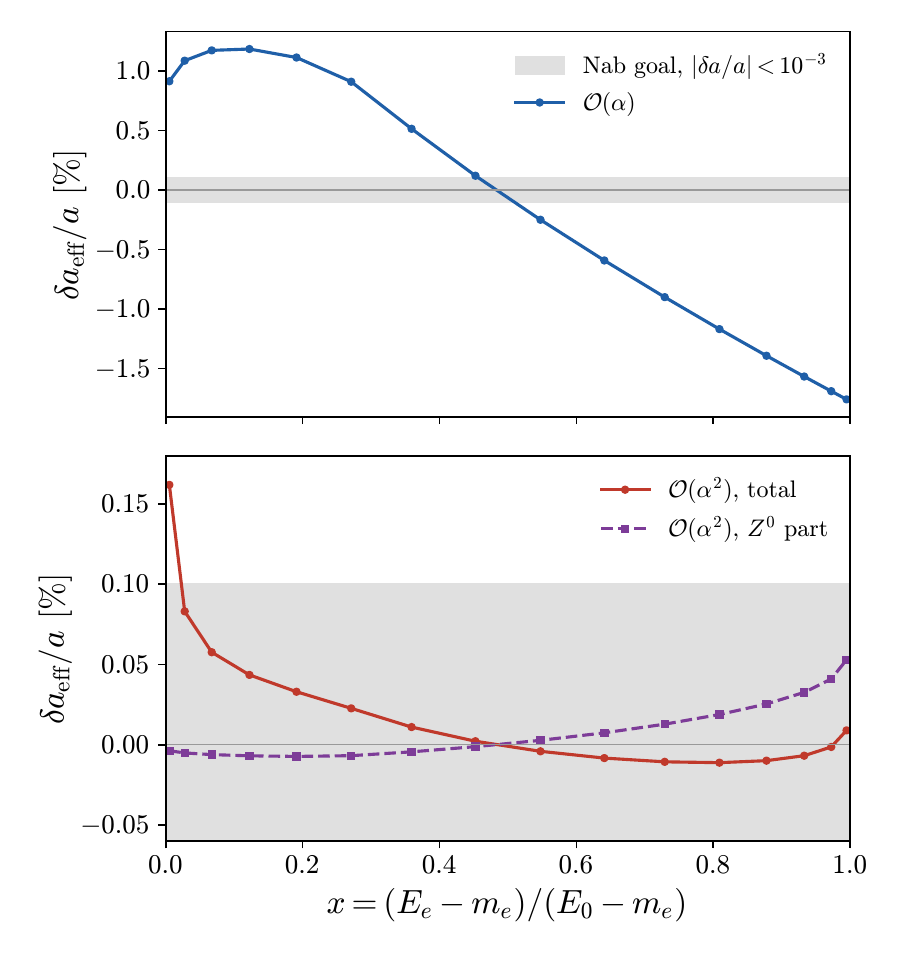}
\caption{Shift of the effective $\beta$-$\nu$ correlation of the neutron induced by the recoil migration, from a fit on
$c^*\in[-1,1]$ at each of our 16 electron energies. Top: $\mathcal O(\alpha)$. Bottom: $\mathcal O(\alpha^2)$, total and
$Z$-independent part. The band shows the precision goal of Nab.}
\label{fig:recoilspec}
\end{figure}

Figure~\ref{fig:recoilspec} shows the shift of the effective correlation over the spectrum, as a function of
$x=(E_e-m_e)/(E_0-m_e)$, and Table~\ref{tab:recoil} collects the numbers at $x=0.2$ and $0.8$ and for the full spectrum. At $\mathcal O(\alpha)$ the shift is about $\pm1\%$ and changes sign at $x\simeq0.48$; it is
included in current analyses through Ref.~\cite{Gluck:2022ogz}. At $\mathcal O(\alpha^2)$ we find a simple structure.
At all electron energies, the $Z$-dependent term equals the $\mathcal O(\alpha)$ migration multiplied by the first-order
Fermi function, $\Delta^{(2)}=(\pi/\beta)\,\Delta^{(1)}$, within our numerical precision of $10^{-3}$. This is the
analogue of the factorization of the $\bar E$ dependence of $\hat g^{(2)}$ discussed in Sec.~\ref{sec:results}: at
$\mathcal O(\alpha^2Z)$ the real emission only enters through the product of the one-loop Fermi function and the
one-photon contribution. It is therefore reproduced by multiplying the $\mathcal O(\alpha)$ migration by the Fermi
function, as in the factorized form of Eq.~\eqref{eq:factorized}. The genuinely new $\mathcal O(\alpha^2)$ term is the
$Z$-independent $\tilde\Delta^{(2)}$, which shifts the effective correlation by $-0.007\%$ at $x=0.2$ and $+0.018\%$ at
$x=0.8$.

Over the full spectrum the shifts partially cancel. We consider two idealized analyses, in which the tree-level
distribution, with free normalization and free $a$, is fitted to the distribution including the migration. In the
first, as in Nab, the fit uses the two-dimensional distribution in $(E_e,T_p)$ for $c^*\in[-1,1]$. In the second, as in
aSPECT, it uses the proton spectrum alone. The full $\mathcal O(\alpha^2)$ migration shifts $a$ by $0.8\times10^{-4}$ and
$1.5\times10^{-4}$, respectively, almost entirely from the Fermi-function term. The $Z$-independent part gives
$+0.8\times10^{-5}$ and $-1.4\times10^{-5}$. These numbers should be compared with the corresponding terms for the idealized
correlation, which from Tables~\ref{tab:Pbar} and~\ref{tab:Abar} shift $\overline A/\overline P$ by $+6\times10^{-5}$
at $\mathcal O(\alpha^2Z)$ and by $-1\times10^{-5}$ at $\mathcal O(\alpha^2)$. Order by order, the migration is thus of
the same size as the correction to the idealized correlation. Both are well below the Nab goal, $\delta a/a\sim10^{-3}$.
Our analysis uses static kinematics. Recoil-order effects are included at $\mathcal O(\alpha)$ in
Ref.~\cite{Gluck:2022ogz}, and in the $\mathcal O(\alpha^2)$ migration they are suppressed by a further $E_e/m_N$.
In this analysis, we used $c^*$ as a recoil variable. Similar techniques could be obtained to derive distributions in the pseudoneutrino formalism \cite{Seng:2023ynd}.

The $\beta$-$\nu$ correlation is also measured in superallowed decays, with trapped atoms or with $\beta$-delayed
protons, for example in $^{38m}$K~\cite{Gorelov:2004hv} and $^{32}$Ar~\cite{Araujo-Escalona:2019ijw}. These are
$\beta^+$ emitters with daughter charge $Z\simeq17$--$18$. For them, the $Z$-dependent part of the migration is governed
by the Fermi function, with $\pi\alpha Z/\beta\sim0.4/\beta$, and must be treated with the resummed Coulomb factor
rather than at fixed order. The factorization found above suggests that this amounts to multiplying the one-photon
migration by the resummed Fermi function. In addition, the emission of $e^+e^-$ pairs and the experiment-specific
recoil observables have to be included. We leave this analysis for future work.

\begin{table}[t]
\centering
\small
\begin{tabular}{|l||c|c|c|}
\hline
neutron, $\delta a/a$ & $\mathcal O(\alpha)$ & $\mathcal O(\alpha^2)$ & $\mathcal O(\alpha^2)$, $Z^0$ part \\
\hline
$x=0.2$, fit at fixed $E_e$                       & $+1.10\%$ & $+0.032\%$  & $-0.0073\%$ \\
$x=0.8$, fit at fixed $E_e$                       & $-1.14\%$ & $-0.011\%$  & $+0.018\%$ \\
full spectrum, $(E_e,T_p)$ fit (Nab-type)         & $+0.13\%$ & $+0.0076\%$ & $+0.0008\%$ \\
full spectrum, proton-spectrum fit (aSPECT-type)  & $+0.38\%$ & $+0.015\%$  & $-0.0014\%$ \\
\hline
\end{tabular}
\caption{Shift of the neutron $\beta$-$\nu$ correlation induced by the recoil migration, with $\lambda=1.2754$ and
$E_0=1.292581$~MeV. In all cases the tree-level distribution, with free normalization and free $a$, is fitted with Poisson
weights to the distribution including $\Delta_n$ on $c^*\in[-1,1]$. Static kinematics, no detector effects. The $Z$-dependent
part of the $\mathcal O(\alpha^2)$ column equals $\pi\alpha/\beta$ times the $\mathcal O(\alpha)$ migration.}
\label{tab:recoil}
\end{table}

\section{Computational framework}
\label{sec:computational}

We follow a similar pipeline as Ref.~\cite{Crosas:2025xyv}. We generate all contributing Feynman diagrams with \texttt{qgraf}~\cite{Nogueira:1991ex}, perform the Dirac algebra and the tensor reduction with in-house Mathematica routines, and reduce the loop integrals to master integrals using
\texttt{Kira}~\cite{Maierhofer:2017gsa, Klappert:2020nbg, firefly2}. 
We use dimensional regularization, $D=4-2\varepsilon$, for UV and IR divergences, and the counterterms of Appendix~\ref{app:renorm}.
The real-emission phase space is integrated with the subtraction method of Refs.~\cite{Frixione:1995ms,Alioli:2010xd},
generalized to NNLO in the case of massive QED in Ref.~\cite{Engel:2019nfw}: the soft limits are integrated analytically in $D$ dimensions and the remainders numerically in four dimensions. We will compute contributions coming from virtual-virtual (VV) emissions, real-virtual (RV) emissions, real-real (RR) emissions, and the emission of an $e^+e^-$ pair.

For each emission, we give the contribution to $g$ and $a$ in the form
\begin{equation}
X^{g,a}=\Big(\frac{\alpha}{4\pi}\Big)^2\Big[\frac{P^{g,a}_{X,2}}{\varepsilon^2}+\frac{P^{g,a}_{X,1}}{\varepsilon}+F^{g,a}_X\Big],\qquad X={\rm VV},\,{\rm RV},\,{\rm RR},\,e^+e^-
\label{eq:pieces}
\end{equation}
with analytic poles $P$ and finite numeric functions $F$, for which we give the results in ancillary files, as discussed in Appendix \ref{app:ancillary}.

\subsection{Building blocks}
\label{sec:blocks}
\begin{figure}[t]
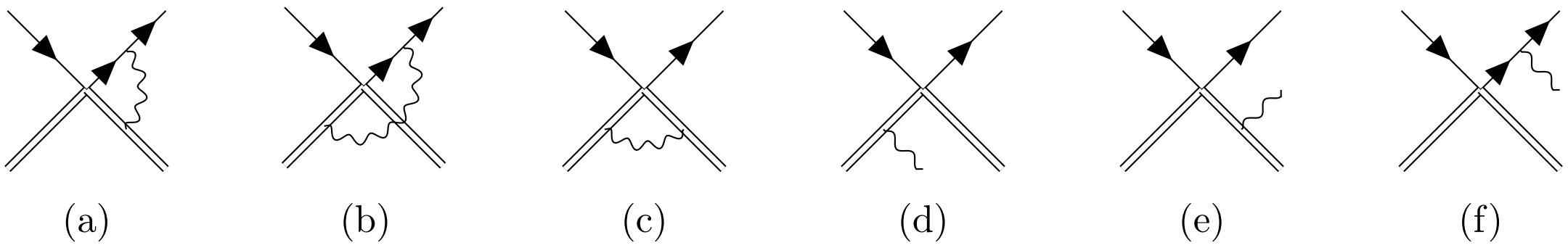

\centering
\fd{0.16}{V1}{}\hfill\fd{0.16}{V2}{}\hfill\fd{0.16}{V3}{}\hfill\fd{0.16}{R1}{}\hfill\fd{0.16}{R2}{}\hfill\fd{0.16}{R3}{}
\caption{(a)-(c): one-loop non-radiative diagrams, with a photon exchanged between the electron and the final nucleus (a), the electron and the initial nucleus (b), and the two nuclei (c). (d)-(f): tree-level emission of one photon from the initial nucleus (d), the final nucleus (e) and the electron (f). Double, plain and wavy lines denote nuclei, leptons and photons, respectively.}
\label{fig:oneloop}
\end{figure}

The poles of all sectors are expressed through three functions, which follow from the one-loop and one-photon amplitudes of Fig.~\ref{fig:oneloop}.
The superscripts $g$ and $a$ denote the projections onto the two structures in the decay rate, Eq.~\eqref{eq:ganda}.

\paragraph{One-photon phase space.} A real photon has momentum $\ell=|\vec\ell|(1,\hat n)$. It shares the energy $\bar E$ with the antineutrino, so $|\vec\ell|=\xi\bar E$ with $0\le\xi\le1$,
and we call $y=\hat n\cdot\hat p_e=\cos\theta_{\gamma e}$ its angle with the electron. In $D$ dimensions the integral over the photon directions at fixed $y$ gives the measure $dy\,(1-y^2)^{-\varepsilon}$,
and the photon phase space, together with the $\overline{\rm MS}$ factor that accompanies $e^2$, gives the prefactor
\begin{equation}\label{eq:K}
K(\varepsilon) = \frac{e^{\gamma_E\varepsilon}}{8\pi^2\Gamma(1-\varepsilon)}\Big(\frac{\bar\mu}{\bar E}\Big)^{2\varepsilon}
= \frac{e^{\gamma_E\varepsilon}}{8\pi^2\Gamma(1-\varepsilon)}\,e^{-2\varepsilon\lE},
\qquad \lE \equiv \log\frac{\bar E}{\bar\mu}.
\end{equation}
The remaining factors of $\xi$ and $1-\xi$ come from the photon energy and from the antineutrino phase space at fixed electron energy, where the antineutrino carries $(1-\xi)\bar E$.

\paragraph{Eikonal factor $S$.} When the photon is soft, $\xi\to0$, the emission amplitudes of Fig.~\ref{fig:oneloop}(d)-(f) factorize into the tree amplitude times the eikonal current
\begin{equation}
J^\mu = e\Big[Q_e\frac{p_e^\mu}{p_e\cdot\ell}+(Q_f-Q_i)\frac{v^\mu}{v\cdot\ell}\Big] = e\Big[-\frac{p_e^\mu}{p_e\cdot\ell}+\frac{v^\mu}{v\cdot\ell}\Big],
\end{equation}
where the first term comes from emission off the electron, diagram (f), and the second from emission off the two static nuclei, diagrams (d) and (e).
For static nuclei the two nuclear terms have the same propagator $1/(v\cdot\ell)$, so they combine into the total charge change $Q_f-Q_i=1$ and the soft emission does not depend on $Z$. For $\beta^+$ decays $Q_f-Q_i=-1$ and the lepton charge is $+1$, so $J^\mu\to-J^\mu$ and the $Z^0$ terms are the same as for $\beta^-$.
Summing over the photon polarizations, $-J^2$ multiplied by $|\vec\ell|^2$ is the bracket in
\begin{equation}\label{eq:S}
    S(\varepsilon) = \int_{-1}^1 dy\,(1-y^2)^{-\varepsilon}\left[\frac{2}{1-\beta y}-1-\frac{1-\beta^2}{(1-\beta y)^2}\right] = S_0 + \varepsilon S_1 + \varepsilon^2 S_2 + \ldots.
\end{equation}
The three terms in the bracket are the interference of electron and nuclear emission, the square of the nuclear emission, and the square of the electron emission.
$S$ is the soft-photon emission probability integrated over the photon direction; it multiplies every IR pole. Its expansion coefficients are
\begin{equation}
    S_0 = \frac{2\Lam}{\beta}-4,\qquad
    S_1 = 4(2\log 2-1) - \frac{2\Lam(1+2\log2)}{\beta} - \frac{2T_\beta}{\beta},
\end{equation}
where we defined 
\begin{equation}
    \Lam \equiv \log\frac{1+\beta}{1-\beta},\qquad
    T_\beta \equiv \Li\Big(\!-\frac{2\beta}{1-\beta}\Big) - \Li\Big(\frac{2\beta}{1+\beta}\Big).
\end{equation}

\paragraph{One-loop virtual correction $v$.} The bare one-loop non-radiative amplitude $\mathcal A^{(1)}$ is given by diagrams (a)-(c) of Fig.~\ref{fig:oneloop}. Its interference with the tree amplitude $\mathcal A^{(0)}$ is
\begin{equation}\label{eq:v}
    \frac{2\,\Re\big(\mathcal A^{(0)}\mathcal A^{(1)*}\big)}{|\mathcal A^{(0)}|^2} = \frac{\alpha}{4\pi}\Big(\frac{\bar\mu^2}{m_e^2}\Big)^{\varepsilon}\Big[v(\varepsilon) \pm Z\,v_Z(\varepsilon)\Big],
    \qquad v(\varepsilon)=\frac{\vm}{\varepsilon}+v_0+\mathcal O(\varepsilon).
\end{equation}
Diagram (c), a photon exchanged between two static sources, is scaleless and vanishes. Diagrams (a) and (b) are proportional to $Q_f$ and $Q_i$, respectively, and their static propagators differ only
in the sign of the $i0$ prescription. Their real parts are therefore equal, except for the Coulomb term of diagram (a), where the electron and the final nucleus are both in the final state.
With $Q_f-Q_i=1$ the $Z$-independent part, $v$, is the real part of a single photon exchange between the electron and a static source of unit charge, and $v_Z=4\pi^2/\beta+\mathcal O(\varepsilon)$ is the Coulomb term.
We find
\begin{equation}\label{eq:v0}
    \vm = 2+\frac{2\Lam}{\beta}=6+S_0,\qquad
    v_0^{g} = 4+2\beta\Lam-\frac{\Lam^2}{\beta}-\frac{4}{\beta}\Li\Big(\frac{2\beta}{1+\beta}\Big),
\end{equation}
\begin{equation}
    v_0^{a} = v_0^g+2\Lam\Big(\frac1\beta-\beta\Big).
\end{equation}
The pole $\vm$ is the sum of an IR part, $S_0$, and an ultraviolet (UV) part, $6$, which is removed by the counterterms of Appendix~\ref{app:renorm}.
The function $v$ enters VV through the square of the one-loop amplitude and the one-loop counterterms, and RV through the soft limit of the RV diagrams.

\paragraph{Hard one-photon emission $J_0$.} Away from the soft limit we need the full tree-level emission of one photon, diagrams (d)-(f) of Fig.~\ref{fig:oneloop}.
Let $|\mathcal R|^2$ be the squared radiative amplitude, summed over polarizations and integrated over the antineutrino direction at fixed $\cos\theta_{e\nu}$, and normalized to the tree level. We define
$P(\xi,y)=\xi^2\bar E^2(1-\xi)\,|\mathcal R|^2/(2E_e\bar E)$, so that $P(0,y)$ is the eikonal limit, the bracket of Eq.~\eqref{eq:S}. The emission beyond the soft limit enters through
\begin{equation}\label{eq:J0}
    J_0 = \int_0^1\frac{d\xi}{\xi}\int_{-1}^1dy\,\big[P(\xi,y)-P(0,y)\big],
\end{equation}
\begin{equation}
    J_0^g = \frac{\Lam(r^2+8r-36)-8\beta(2r-9)}{12\beta},\qquad
    J_0^a = \frac{72\beta^3-36\beta^2\Lam+r(r+8)(\Lam-2\beta)}{12\beta^3},
\end{equation}
with $r=\bar E/E_e$.
$J_0$ is the four-dimensional, one-photon real correction of the $\mathcal O(\alpha)$ calculation with the soft part removed.
It is the only place where $\bar E$ enters the poles, apart from $\lE$, because the photon energy is bounded by $\bar E$.
\subsection{Virtual-virtual}

The two-loop diagrams are generated with \texttt{qgraf}, excluding self-energy insertions on external legs, which enter through the on-shell residues. Of the 34 diagrams, those with photons exchanged only between the static lines, or with a closed static-source loop, are scaleless and vanish. Four pairs with one static-static photon and one electron-nucleus photon cancel exactly. The electron loop on the photon exchanged between the two nuclei combines, through the Ward identity, with the electron loop on the photons attached to a single nuclear leg. Their sum is proportional to $(Q_f-Q_i)^2=1$ and gives a $Z$-independent and $\beta$-independent contribution, which we compute analytically. The remaining twelve diagrams, shown in Fig.~\ref{fig:VV}, are reduced with \texttt{Kira} to the fifteen master integrals $\varphi_1,\ldots,\varphi_{15}$ of Appendix~\ref{sec:masterintegrals}, which we obtain from their differential equations in $\beta$, and to the cut integrals that generate the Coulomb terms. 

The renormalized VV contribution is the sum of the two-loop diagrams, the square of the one-loop amplitude, the one-loop amplitude multiplied by the one-loop counterterms (including the electron mass counterterm), the two-loop counterterms, and the vacuum polarization contribution described above (Appendix~\ref{app:renorm}).
The UV poles cancel, and the remaining IR poles are
\begin{align}
P^{g,a}_{{\rm VV},2}&=\frac{S_0^2}{2},\nonumber\\
P^{g,a}_{{\rm VV},1}&=S_0(v^{g,a}_0-4)+\frac{L_\mu S_0(3S_0+5)}{3}\pm Z\,\frac{4\pi^2S_0}{\beta}.
\end{align}
The $Z^2$ poles cancel within VV, and the double pole is $S_0^2/2$, as required by the exponentiation of the one-loop IR divergence.
The VV contribution does not depend on $\bar E$. Its $Z^2$ term reproduces the $\mathcal O(\alpha^2Z^2)$ expansion of the Fermi function, Eq.~\eqref{eq:Fbar2}, and its $Z$ term the result of Ref.~\cite{Crosas:2025xyv}.

As a check of the $Z^0$ term, we have compared it with the two-loop heavy-light form factors of Ref.~\cite{Cao:2026iuy}, multiplied by the $\overline{\rm MS}$ soft function. Once the decoupling of the electron loop in the coupling is taken into account, the two agree to about twenty digits, for both poles and finite parts, at $\beta=0.3$, $0.6$ and $0.9$.

\subsection{Real-virtual}

The RV contribution is the interference of the one-loop amplitude for the emission of one real photon with the tree-level emission amplitudes of Fig.~\ref{fig:oneloop}(d)-(f). Of the 39 diagrams generated by \texttt{qgraf}, the twelve in Fig.~\ref{fig:RV} are computed explicitly. Self-energies on the external electron and vacuum polarization on the real photon are included through the on-shell residues. Diagrams with photons attached only to the static lines sum to zero, because the static lines are eikonal and their sum is a scaleless vacuum factor. Because the nuclear terms only depend on the total charge change, $Q_f-Q_i=1$, the RV amplitude is exactly linear in $Z$: RV has no $Z^2$ term.

The one-loop integrals belong to two families, with the static propagator of the final or of the initial nucleus. They are reduced by integration by parts to the eight master integrals $g_1,\ldots,g_8$ of Appendix~\ref{sec:RVmasters}. $g_1$ and $g_2$ are known exactly in $\varepsilon$; the others are only needed at $\mathcal O(\varepsilon^0)$, and are given in closed form or as one-dimensional integrals. To the bare diagrams we add the one-loop counterterms multiplied by the tree-level emission amplitude, and the insertion of the electron mass counterterm.

We integrate over the photon energy $\xi$ and the angle $y$ with the measure of Eq.~\eqref{eq:K}, and subtract the soft limit,
\begin{equation}
\int_0^1 d\xi\,\xi^{-1-2\varepsilon}G(\xi)=-\frac{G(0)}{2\varepsilon}+\int_0^1\frac{d\xi}{\xi}\big[G(\xi)-G(0)\big]-2\varepsilon\int_0^1\frac{d\xi}{\xi}\log\xi\,\big[G(\xi)-G(0)\big]+\mathcal O(\varepsilon^2),
\end{equation}
The soft term $G(0)$ factorizes into the eikonal factor $S(\varepsilon)$ times the one-loop non-radiative correction $v(\varepsilon)$ and is computed analytically in $D$ dimensions. The hard remainder is finite, and we compute it numerically to better than $10^{-6}$. We find
\begin{align}
P^{g,a}_{{\rm RV},2}&=-S_0^2,\nonumber\\
P^{g,a}_{{\rm RV},1}&=-S_0(v^{g,a}_0-4)-S_0S_1+2\lE S_0^2+2S_0J^{g,a}_0-\frac{L_\mu S_0(3S_0+5)}{3}\mp Z\,\frac{4\pi^2S_0}{\beta}.
\end{align}
The $Z$ poles cancel against VV, and the $Z$ finite part, after adding VV, reproduces the $\mathcal O(\alpha^2 Z)$ result of Ref.~\cite{Crosas:2025xyv}. We have also checked that the full RV integrand reproduces the soft limit $S\times v$ point by point in $y$.

\subsection{Real-real}

\begin{figure}[t]
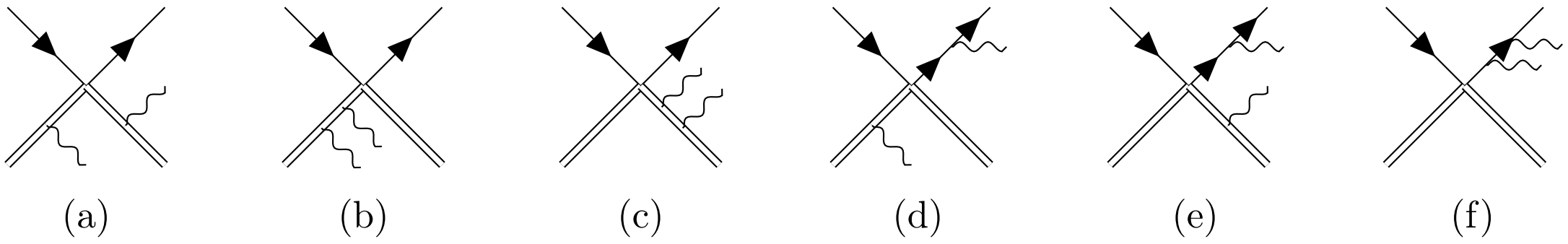

\centering
\fd{0.16}{RR_NiNf_a}{}\hfill\fd{0.16}{RR_NiNi_a}{}\hfill\fd{0.16}{RR_NfNf_a}{}\hfill\fd{0.16}{RR_NiEl_a}{}\hfill\fd{0.16}{RR_ElNf_a}{}\hfill\fd{0.16}{RR_ElEl_a}{}
\caption{Tree-level diagrams for the emission of two real photons. Diagrams obtained by exchanging the two photons are not shown. The notation is as in Fig.~\ref{fig:VV}.}
\label{fig:RR}
\end{figure}

The RR contribution comes from the emission of two real photons, from twelve tree diagrams, half of which are shown in Fig.~\ref{fig:RR}; the others are obtained by exchanging the two photons. For static nuclei each photon couples to the nuclear lines through the combination $(Q_f-Q_i)\,v^\mu/v\cdot\ell=v^\mu/v\cdot\ell$, so that RR does not depend on $Z$. We compute the squared amplitude in $D$ dimensions, and check it against an independent four-dimensional implementation with explicit Dirac matrices, which agrees to $10^{-10}$ and reproduces the single and double soft limits.

We write the photon energies as $\xi_{1,2}\bar E$ and use the variables $s=\xi_1+\xi_2$ and $t=\xi_1/s$. Since the electron is massive, there are no collinear singularities, and the only divergences come from one or both photons becoming soft. A nested subtraction then splits RR into three terms \cite{Engel:2019nfw}:
\begin{itemize}
\item a double-soft term, proportional to $S(\varepsilon)^2$, which we compute analytically and exactly in $\varepsilon$;
\item a single-soft term, the eikonal factor $S(\varepsilon)$ times the one-photon emission of Sec.~\ref{sec:blocks}, which we obtain in closed form;
\item a hard term, finite in four dimensions, which we integrate numerically over the five-dimensional two-photon phase space.
\end{itemize}
The numerical integrations are stable to better than $10^{-8}$. We find
\begin{align}
P^{g,a}_{{\rm RR},2}&=\frac{S_0^2}{2},\qquad
P^{g,a}_{{\rm RR},1}=S_0S_1-2\lE S_0^2-2S_0J^{g,a}_0.
\end{align}
Adding VV, RV and RR, all poles cancel, including their dependence on $\bar E$ and $L_\mu$. The cancellation is analytic, and we have verified it numerically from the integrands.

\subsection{Emission of an $e^+e^-$ pair}

At $\mathcal O(\alpha^2)$ the photon emitted in the decay can also be virtual and convert into an electron-positron pair. This requires $\bar E>2m_e$, so it does not contribute to neutron decay, while it does contribute to superallowed decays with $E_0>3 m_e$. The photon attaches to the electron or to one of the nuclei. Because the two final-state electrons are identical, each diagram also appears with the two electrons exchanged, so that the squared amplitude contains a direct term, an exchange term and their interference. As for RR, the nuclear coupling only depends on $Q_f-Q_i=1$, and the pair contribution does not depend on $Z$. It is UV and IR finite, and we integrate it numerically in four dimensions.

We define the observable as the inclusive electron spectrum, including the factor $1/2$ for identical particles, so that its integral over $E_e$ gives the total rate. Ref.~\cite{Cao:2026iuy} instead assigns the electron energy to the electron created at the weak vertex. The two definitions give the same total rate, but different spectra.

The pair contribution is small. We have checked our amplitude against an independent implementation with explicit Dirac matrices. The direct term also reproduces the factorization into the emission of a massive photon of mass $M$ times its decay into the pair, $\int dM^2\,(\alpha/3\pi)(1+2m_e^2/M^2)\sqrt{1-4m_e^2/M^2}/M^2$, to $10^{-5}$. The direct term agrees with Ref.~\cite{Cao:2026iuy} to $10^{-5}$, while our exchange term is about $1\%$ larger than theirs. Our integration is stable to $0.1\%$.

\begin{figure}[t]
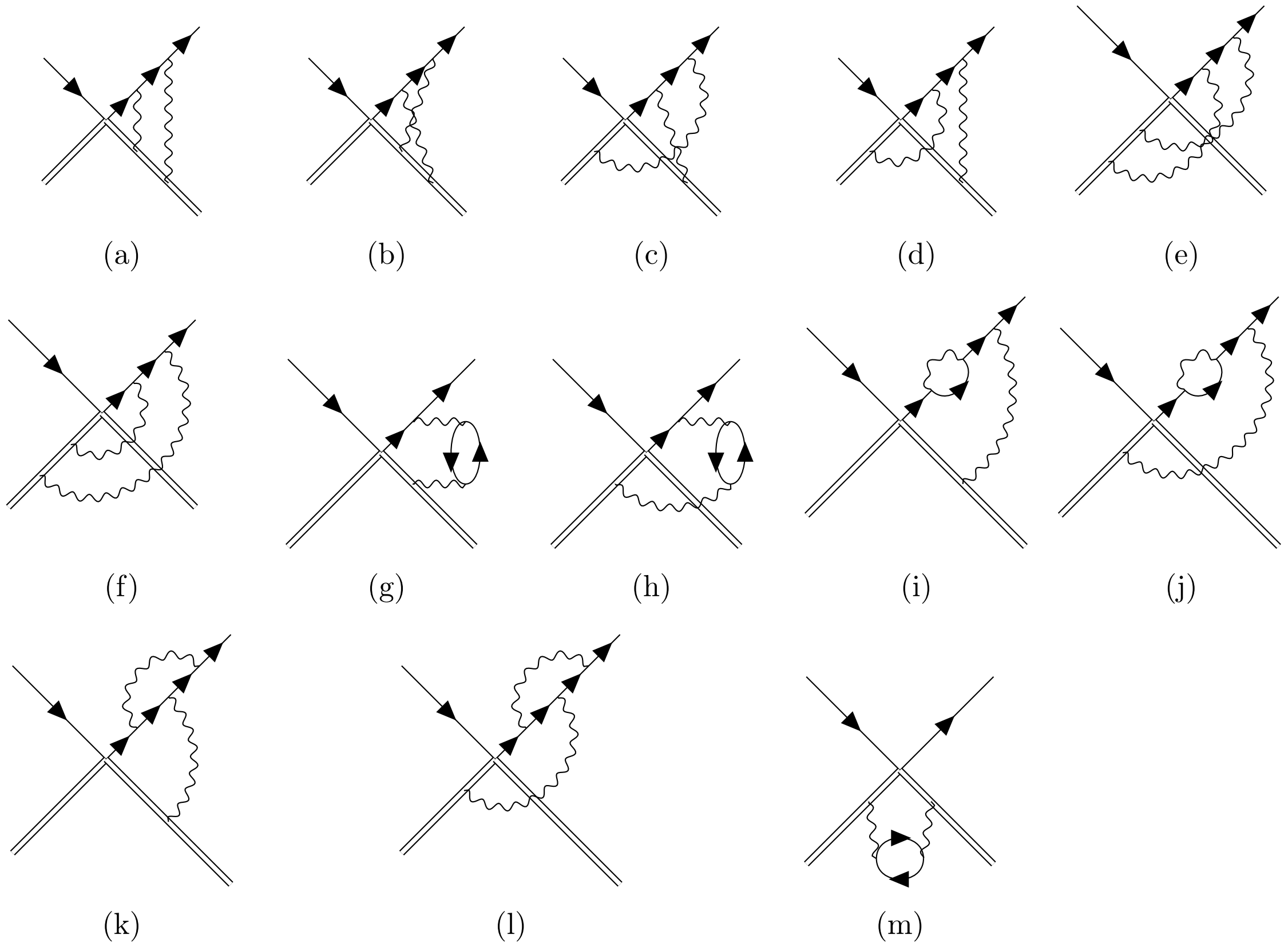

\centering
\fd{0.19}{VV16}{}\hfill\fd{0.19}{VV12}{}\hfill\fd{0.19}{VV10}{}\hfill\fd{0.19}{VV11}{}\hfill\fd{0.19}{VV13}{}\\[2mm]
\fd{0.19}{VV17}{}\hfill\fd{0.19}{VV28}{}\hfill\fd{0.19}{VV31}{}\hfill\fd{0.19}{VV24}{}\hfill\fd{0.19}{VV27}{}\\[2mm]
\fd{0.19}{VV18}{}\hfill\fd{0.19}{VV23}{}\hfill\fd{0.19}{VV4}{}\hfill\begin{subfigure}[b]{0.19\textwidth}\end{subfigure}\hfill\begin{subfigure}[b]{0.19\textwidth}\end{subfigure}
\caption{Two-loop virtual diagrams contributing at $\mathcal O(\alpha^2)$. Double, plain and wavy lines denote nuclei, leptons and photons, respectively.}
\label{fig:VV}
\end{figure}

\begin{figure}[t]
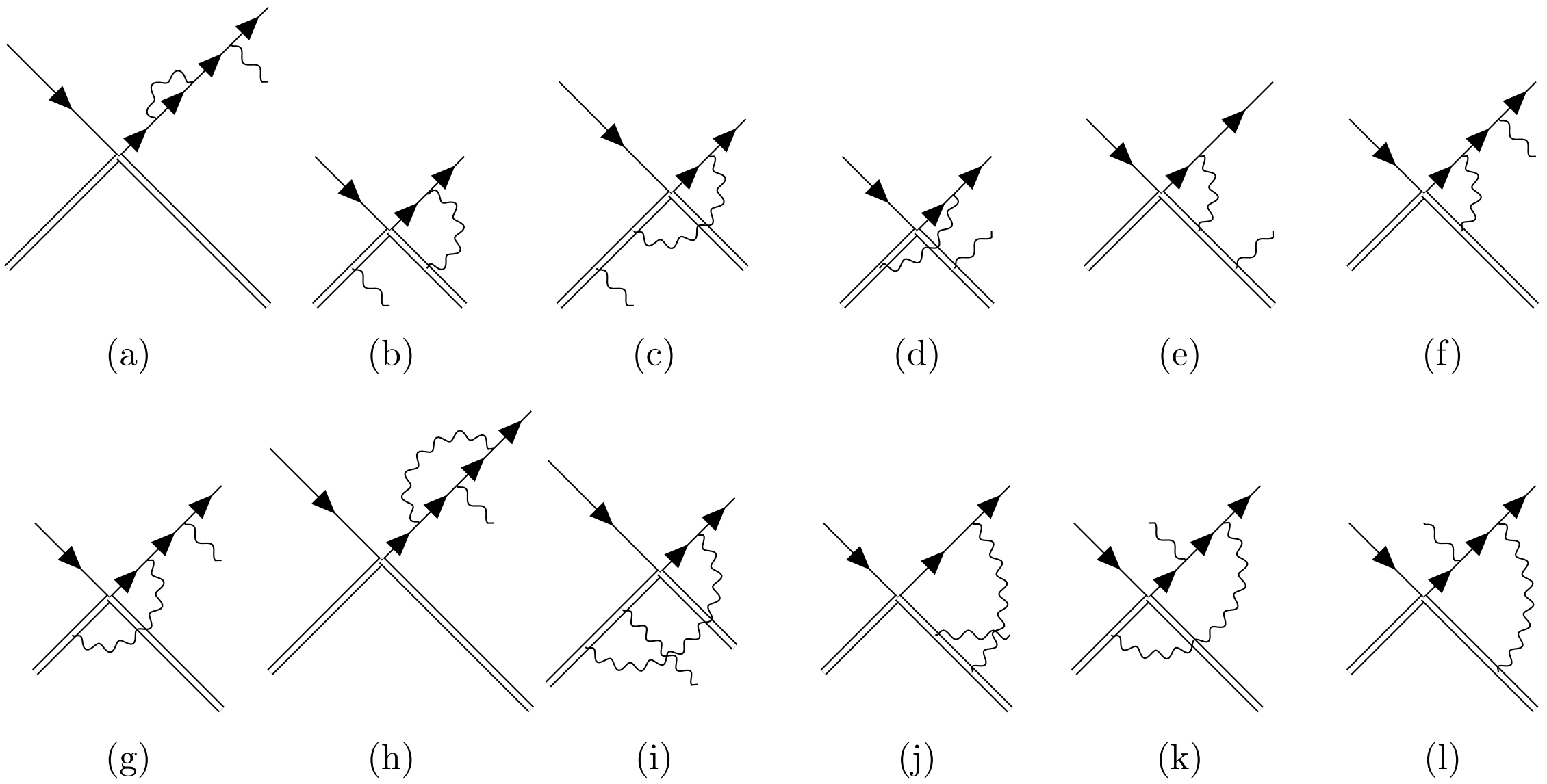

\centering
\fd{0.16}{RV5}{}\hfill\fd{0.16}{RV8}{}\hfill\fd{0.16}{RV9}{}\hfill\fd{0.16}{RV10}{}\hfill\fd{0.16}{RV11}{}\hfill\fd{0.16}{RV12}{}\\[2mm]
\fd{0.16}{RV13}{}\hfill\fd{0.16}{RV16}{}\hfill\fd{0.16}{RV36}{}\hfill\fd{0.16}{RV37}{}\hfill\fd{0.16}{RV38}{}\hfill\fd{0.16}{RV39}{}
\caption{One-loop real-virtual diagrams. The notation is as in Fig.~\ref{fig:VV}.}
\label{fig:RV}
\end{figure}

\section{Conclusion}
\label{sec:conclusion}

In this paper we have completed the calculation of the $\mathcal O(\alpha^2)$ corrections from ultrasoft photons to neutron and superallowed $0^+\rightarrow 0^+$ nuclear $\beta$ decays, extending our earlier $\mathcal O(\alpha^2 Z)$ analysis~\cite{Crosas:2025xyv} to the $Z$-independent terms $h^{(2)}$ and $b^{(2)}$. Working in a heavy-particle EFT with nucleons and nuclei as static sources, we computed the double-virtual, real-virtual and double-real corrections, and the emission of an $e^+e^-$ pair, which contributes to superallowed decays with $E_0>3 m_e$. The corrections are given for the electron energy spectrum,  for the $\beta$-$\nu$ correlation, and, for neutron decay, to the neutron spin-$\beta$ correlation, $A$, over the full spectrum and for both $\beta^-$ and $\beta^+$ emitters. For the neutron, we have also computed the migration of events induced by real radiation in the proton-recoil observables used to measure $a$.

The contributions of virtual and soft photons, $h^{(2)}_{\rm VV+S}$ and $b^{(2)}_{\rm VV+S}$, are expressed in closed form in terms of harmonic polylogarithms of weight up to four, valid for all electron velocities. The remaining hard contributions are UV and IR finite and are evaluated numerically, while their dependence on the renormalization scale is known analytically. The full $\bar\mu$ dependence of $h^{(2)}$ and $b^{(2)}$, Eq.~\eqref{eq:h2mu}, is precisely the one required by the running of $\alpha$ and by the two-loop anomalous dimension of the vector coupling, which provides a strong check of the calculation. In addition, the $Z^2$ and $Z$ terms reproduce the expansion of the Fermi function and our previous $\mathcal O(\alpha^2 Z)$ results, and the double-virtual $Z^0$ term agrees with the two-loop heavy-light form factors of Ref.~\cite{Cao:2026iuy}. To our knowledge, $b^{(2)}$ is the first $\mathcal O(\alpha^2)$ result for the $\beta$-$\nu$ correlation, while for the neutron the corrections to $a$ and $A$ coincide for inclusive observables.

The $\mathcal O(\alpha^2)$ corrections are small. When the Fermi function is resummed, as is essential for heavier nuclei and in particular for $\beta^+$ emitters at low electron velocities, the perturbative series converges with a ratio of next-to-next-to-leading to next-to-leading corrections of order $Z\alpha$, and the $Z$-independent terms amount to a few per mille of the $\mathcal O(\alpha)$ correction. They shift the combination $\overline P$ of phase space and radiative corrections by $2\times 10^{-5}$ for the neutron and the lightest emitters, up to about $4\times 10^{-5}$ for $^{54}$Co, well below the present uncertainty induced by the nucleon vector coupling $g_V$, of about $2\times 10^{-4}$. For the neutron, including the $\mathcal O(\alpha^2)$ corrections reduces the residual scale dependence of $\overline P$ by more than an order of magnitude, to below $10^{-6}$. For the superallowed decays, the scale dependence that remains after including the $\mathcal O(\alpha^2)$ terms is essentially unchanged from the $\mathcal O(\alpha,\alpha^2 Z)$ result. It is therefore dominated by $\mathcal O(\alpha^3 Z^2)$ effects and provides an estimate of their size. It grows with $Z$, from a few $10^{-6}$ for $^{10}$C to about $1$–$2\times 10^{-4}$ for $^{46}$V, $^{50}$Mn and $^{54}$Co, where it becomes comparable to the uncertainty induced by $g_V$.

Real radiation also affects how the $\beta$-$\nu$ correlation is measured. In experiments that reconstruct the antineutrino from the proton recoil, emitted photons move events between bins of the reconstructed angle. At $\mathcal O(\alpha)$ this shifts the effective correlation by about $\pm 1\%$ at fixed electron energy. At $\mathcal O(\alpha^2)$ we find numerically that the $Z$-dependent part of the migration equals the $\mathcal O(\alpha)$ migration multiplied by the one-loop Fermi function, the analogue of the factorization of the $\bar E$ dependence of $\hat g^{(2)}$. The genuinely new $Z$-independent part shifts $a$ by about $10^{-5}$ in idealized Nab- and aSPECT-type analyses. This is of the same size as the $\mathcal O(\alpha^2)$ correction to the idealized correlation and well below the Nab goal of $\delta a/a \sim 10^{-3}$. For $\beta^+$ emitters with large $Z$, such as $^{38m}$K, the same factorization suggests that the migration is governed by the resummed Fermi function. A dedicated analysis, including $e^+e^-$ emission and the experiment-specific observables, is left for future work.

With these results, the perturbative ultrasoft corrections to neutron and superallowed $\beta$ decays are under control at the level required by current and planned determinations of $V_{ud}$. The remaining theoretical uncertainties in the extraction of $V_{ud}$ are dominated by the hadronic and nuclear inputs: the nonperturbative $\gamma W$ box contribution to $g_V$, and the nuclear-structure and isospin-breaking corrections $\delta_{\rm NS}$ and $\delta_C$. A complete $\mathcal O(\alpha^2)$ description would also require the matching of the Standard Model onto the low-energy EFT at the same order. The framework presented here can be extended to recoil, weak magnetism and finite-size corrections, to Gamow-Teller and mirror transitions, and to the $\mathcal O(\alpha^3 Z^2)$ terms which, after this work, constitute the leading missing perturbative corrections for heavier superallowed emitters.

All our results are provided in the ancillary files as a Python package, which evaluates the spectral functions, the individual sectors of the calculation, and the phase-space averages used in this paper, so that they can be readily included in future analyses.

\paragraph{Added note.} Near the completion of this work, Ref.~\cite{Cao:2026iuy} appeared, which reported the calculation of $\mathcal O(\alpha^2)$ corrections to neutron and nuclear $\beta$ decay, in the same heavy particle formalism used in this work.
Our results agree with Ref.~\cite{Cao:2026iuy}
for the corrections to the rate and $\beta$ spectra, while we in addition present corrections to the decay correlations $a$ and $A$.
As the calculations were completely independent and carried out with different techniques, the agreement
provides an important check of the results. 

\paragraph{Declaration of AI usage.} ÒLC used the AI model Claude Opus 5.5 to perform the full calculation presented in this paper. The results were then cross-checked by EM without the use of AI. Claude Opus 5.5 only made one small mistake: in one of the contributions to the RV calculation it dropped an $\mathcal{O}(\varepsilon)$ piece that was being multiplied by a $1/\varepsilon$ pole. The authors want to highlight the importance of checking the output carefully.

\acknowledgments
ÒLC acknowledges financial support from the Swiss National Science Foundation
(Project No. PCEFP2 194272).
E.M.\ is supported by the U.S.\ Department of Energy through
the Los Alamos National Laboratory (LANL)
and the LANL LDRD program, under projects
20260246ER and 20270410ER. Los Alamos National Laboratory is
operated by Triad National Security, LLC, for the National Nuclear
Security Administration of U.S.\ Department of Energy (Contract No.\
89233218CNA000001).

\appendix

\section{Renormalization}
\label{app:renorm}

To renormalize the theory, we split the Lagrangian into interaction and counterterm pieces \cite{Collins:1984xc}. The interaction Lagrangian is given by
\begin{align}\label{eq:appLag1}
    \mathcal L &=  
    - \frac{1}{4}   F^{\mu \nu} F_{\mu \nu} + \bar \nu i \slashed{\partial} \nu +
    \bar e  \left( i \slashed{\partial} - m_e\right)  e    +  {\mathcal A}^\dagger_f\, \left( i v\cdot \partial + \Delta \right) {\mathcal A}_f +  {\mathcal A}^\dagger_i\, i v\cdot \partial {\mathcal A}_i- e Q_e \mu^{\varepsilon} \bar e \slashed{A} e
\nonumber \\ &  
  - e \mu^\varepsilon v \cdot A \left(  Z {\mathcal A}^\dagger_f \mathcal A_f + (Z-1) {\mathcal A}^\dagger_i \mathcal A_i \right)  
- \frac{2 G_F}{\sqrt{2}} V_{ud} \,  \mu^{2\varepsilon} \left(  C_V {\mathcal A}^\dagger_f v_\mu {\mathcal A}_i \, \bar e \gamma^\mu P_L \nu + {\rm h.c.}\right), 
\end{align}
where we focus here on electron emission, the positron case being analogous. 
The counterterm Lagrangian is 
\begin{align}\label{eq:ct}
    \mathcal L_{ct} &=   {\mathcal A}^\dagger_f \delta Z_{A_f}  \left[
    i v \cdot D + \Delta
    \right] \mathcal A_f
    + {\mathcal A}^\dagger_i \delta Z_{A_i}      i v \cdot D  \mathcal A_i
    - \frac{2 G_F}{\sqrt{2}} V_{ud} \delta C_V 
    \mathcal A^\dagger_f v_\mu \mathcal A_i
    \bar e \gamma^\mu P_L\nu \nonumber \\
   & + \delta Z_2 \bar e i \slashed{D}  e -  \delta Z_m m_e \bar e e - \frac{1}{4}\delta Z_3 F^{\mu \nu} F_{\mu \nu}, 
\end{align}
where we used the QED relation between bare and renormalized charges  and
\begin{equation}
    \delta C_V =  C_{V0} \left(Z_{A_i} Z_{A_f} Z_e \right)^{\frac{1}{2}} - C_V \mu^{2\varepsilon}, \qquad \delta Z_m =  Z_2 Z_m - 1.
\end{equation}
We then define the $\overline{\text{MS}}$ coupling $C_V$ by subtracting $1/\varepsilon$ poles in the two-point functions and   $\mu^{2\varepsilon} \times [1/\varepsilon]$ poles in the calculation of the four-point function $\mathcal A_i \rightarrow \mathcal A_f e \nu$ \cite{Collins:1984xc}.    
Here we define the couplings in $\overline{\text{MS}}$, while we use the pole mass definition of the electron mass.
We express a generic counterterm  $C$ and the residues at the particle propagators as 
\begin{equation}
    \delta C = \sum^{\infty}_{n=1} \left(\frac{\alpha}{4\pi}\right)^n C^{(n)}, \quad R = 1 +\sum^{\infty}_{n=1} \left(\frac{\alpha}{4\pi}\right)^n R^{(n)} 
\end{equation}
The nuclei, electron and photon wavefunction renormalization are given by  \cite{Broadhurst:1991fz,Grozin:2005yg} 
\begin{align}
    \delta Z^{(1)}_{A_f} &= \frac{2}{\varepsilon} Z^2, &\qquad   \delta Z^{(2)}_{A_f}  &=  \frac{2 Z^4}{\varepsilon^2} + Z^2 n_\ell\left(\frac{2}{\varepsilon^2} - \frac{8}{3\varepsilon}\right)   \\
\delta Z^{(1)}_{A_i} &= \frac{2}{\varepsilon} (Z-1)^2, &\qquad   \delta Z^{(2)}_{A_i}  &=  \frac{2 (Z-1)^4}{\varepsilon^2} + (Z-1)^2 n_\ell\left(\frac{2}{\varepsilon^2} - \frac{8}{3\varepsilon}\right) \\
\delta Z_3^{(1)} & = - \frac{4}{3 \varepsilon} n_\ell,
\end{align}
where $n_\ell$ is the number of charged leptons. As scales $\mu_{\text{ext}} \ll k_F$, only the electron is active, and we can take $n_\ell = 1$.
The residues at the nuclear, electron and    photon propagators are given by 
\begin{align}
R^{(1)}_{A_f} &= -\frac{2}{\varepsilon} Z^2, \quad
R^{(2)}_{A_f}  = \frac{2 Z^4}{\varepsilon^2} + \frac{4 Z^2 n_\ell}{\varepsilon} L_\mu + Z^2 n_\ell \left(\frac{52}{9} + \frac{\pi^2}{3} -\frac{16}{3} L_\mu +4 L_\mu^2\right) \\
R_e^{(1)} &= - \frac{2}{\varepsilon} - 4 -3 L_\mu  - \varepsilon \left( 8 + \frac{\pi^2}{4} + 4 L_\mu + \frac{3}{2} L_\mu^2\right) \\
R_e^{(2)} & = \frac{2}{\varepsilon^2} + \frac{2}{\varepsilon} \left(4 + (3 + 2 n_\ell) L_\mu\right) + \frac{369}{8}  + \pi^2 \left(-\frac{25}{2}+ 16 \log(2)\right) -24 \zeta_3 \nonumber \\ &+ n_\ell \left(\frac{947}{18} -5 \pi^2\right) + \frac{3}{2}  (5 +4 n_\ell) L^2_\mu + \left(\frac{43}{2} + \frac{22}{3}n_\ell \right) L_\mu \\
R_3 & = -\frac{4}{3} n_\ell L_\mu - \varepsilon \left(\frac{\pi^2}{9} + \frac{2}{3} L_\mu^2\right)n_\ell,
\end{align}
while $R_{A_i}$ can be obtained from $R_{A_f}$ by replacing $Z\rightarrow Z-1$. Here $L_\mu = \log \bar \mu^2/m_e^2$, where $m_e$ is the on-shell electron mass.
The heavy particle and electron residues can be obtained from $\delta Z_{A_{i,f}}$ and $\delta Z_2$ and from the 
on-shell renormalization factors presented in Refs.~\cite{Broadhurst:1994se} and \cite{Chen:2026jid}, using $R = Z_{\text{OS}}/Z_{\overline{\text{MS}}}$. Notice that we need to keep $\mathcal O(\varepsilon)$ terms in the one-loop residues.
For on-shell mass renormalization, the mass counterterm is given by
\begin{equation}
    \delta Z^{(1)}_m = - \frac{3}{\varepsilon}  -4 -3 L_\mu - \varepsilon \left(8 + \frac{\pi^2}{4} + 4 L_\mu + \frac{3}{2} L_\mu^2 \right).
\end{equation}
At one loop, the vector coupling counterterm is
\begin{align}
    \delta C^{(1)}_{V} &= \mu^{2\varepsilon} C_V \left(  - \frac{1}{\varepsilon_{}} + (Z - 1) Z \frac{2}{\varepsilon_{}}  \right).
\end{align}
After summing virtual and real $\mathcal O(\alpha^2)$ diagrams, we are left with a divergence that can be absorbed by a local counterterm, yielding, for $n_\ell = 1$, 
\begin{equation}
    \delta C_V^{(2)} = \mu^{2\varepsilon} C_V \left( \frac{1}{\varepsilon^2} \frac{1 + 4 Z^2 (Z- 1)^2}{2}  - Z (Z-1)\frac{8 + 6 \pi^2}{3\varepsilon} +  \frac{3-2\pi^2}{3\varepsilon}\right).
\end{equation}
This counterterm is compatible with the anomalous dimension given in Eq.~\eqref{eq:CeffRG}.

Throughout the paper, we use the $\overline{\text{MS}}$
electromagnetic coupling, which we denote by $\alpha =\alpha_{\overline{\text{MS}}}$. 
$\alpha$ follows the renormalization group equation
\begin{equation}
    \frac{d}{d\log \mu} \frac{\alpha}{4\pi} =  -2  \left( \beta_0 \left(\frac{\alpha}{4\pi}\right)^2 + \beta_1 \left(\frac{\alpha}{4\pi}\right)^3  + \beta_2 \left(\frac{\alpha}{4\pi}\right)^4  \right).
\end{equation}
As we mostly work below the pion threshold, the $\beta$ function only includes leptonic contributions, with coefficients $\beta_i$  given by
\begin{equation}\label{eq:beta_alpha}
    \beta_0 = -\frac{4}{3} n_\ell, \qquad \beta_1 = -4 n_\ell, \qquad
    \beta_2 = 2 n_\ell + \frac{44}{9} n_\ell^2. 
\end{equation}
The $\overline{\text{MS}}$ 
and on-shell (OS) couplings are related by \cite{Baikov:2012rr}
\begin{equation}
   \alpha_{\text{OS}}  = \alpha_{\overline{\text{MS}}} \left[ 1 - \frac{\alpha_{\overline{\text{MS}}}}{3\pi} n_\ell  L_\mu + \frac{\alpha^2_{\overline{\text{MS}}}}{\pi^2} \left( n_\ell \left(-\frac{15}{16} - \frac{1}{4} L_\mu\right)  + \frac{n_\ell^2}{9} L_\mu^2\right)  \right].
\end{equation}

\section{Equality of the radiative corrections to $a$ and $A$ }\label{app:equality}

In this section, we discuss the equality of the radiative corrections to the $\beta$-$\nu$ coefficient, $a$, and to the neutron-$\beta$ asymmetry $A$.
This equality holds at leading order in the heavy-particle expansion, in which the photon only couples to the proton and to nuclei via the minimal coupling $v \cdot A$, and for fully inclusive observables,  integrated over photon radiation and $e^+ e^-$ emissions.
In this limit, the spinor algebra on the nucleon lines is trivial, and the weak decay vertex has the same structure as the tree level. Summing over the proton polarization one would get the hadronic tensor 
\begin{equation}
    H^{\mu \nu} = \xi^\dagger_n \left[ v^{\mu} v^\nu + g_A^2 (v^{\mu} v^{\nu} -g^{\mu \nu}) - 2 g_A S_\beta \left( g^{\mu \beta} v^{\nu} + g^{\nu \beta} v^{\mu} -  i g_A \varepsilon^{\mu \nu \alpha \beta} v_\alpha \right)   \right] \xi_n,
\end{equation}
where $\xi_{n}$ is the Pauli spinor of the neutron.
On the lepton legs, the structure of the Dirac algebra is as follows
\begin{equation}\label{eq:Lmunu}
    L^{\mu \nu} = \textrm{Tr} \left[\bar{\mathcal O} (\slashed{p_e} + m_e) \mathcal O \gamma^\mu P_L \slashed{p}_\nu  \gamma^\nu  \right], 
\end{equation}
where $\mathcal O$ are the Dirac structures induced by photon exchanges. $\mathcal O$ depends on the electron, photon and loop momenta. At leading order in the heavy particle theory, $\mathcal O$ does not depend on the momentum of the recoiling nucleus
or on the neutrino momentum.
The only way in which the neutrino momentum enters $L^{\mu \nu}$ is via the neutrino spinors, which induce the factor of $\slashed{p}_\nu$  in Eq.~\eqref{eq:Lmunu}.  
Using the properties of the Dirac matrices, we can then write
\begin{align}\label{eq:Lmunu2}
    L^{\mu \nu} &= \textrm{Tr} \left[\bar{\mathcal O} (\slashed{p_e} + m_e) \mathcal O  \gamma_\rho P_L \right] T^{\mu \nu \rho} = T^{\mu \nu \rho} L_\rho, 
    \\
T^{\mu \nu \rho} &= g^{\mu \rho} p_\nu^\nu + g^{\nu \rho} p_\nu^{\mu} - g^{\mu \nu} p_\nu^{\rho} + i \varepsilon^{\mu \rho \nu \sigma } (p_{\nu})_{\sigma}. 
 \end{align}
Upon integration over all real photon pair production and $e^+e^-$ pair, $L_\rho$ can only be a function of the nucleon velocity and the electron momentum. The only vectors one can form are thus $v^\rho$ and $p_e^\rho$, and denoting by $\langle \ldots \rangle$ the operation of integrating over all real and virtual radiation, one gets that the most general structure for $L^\rho$ is
\begin{equation}\label{eq:Lrho}
    \langle L^\rho \rangle = f_1(\beta, \bar E) E_e v^\rho + f_2(\beta, \bar E) (p_e^\rho - E_e v^\rho),  
\end{equation}
where the neutrino energy enters via $\bar E$. 
We stress that Eq.~\eqref{eq:Lrho} is only valid for fully inclusive observables.
At tree level, $f_1 = f_2$.
Contracting the hadronic and leptonic tensors, one then gets
\begin{align}
    d\Gamma &\propto E_e E_\nu \Bigg(  (1 + 3 g_A^2) f_1(
    \beta, \bar E ) + 2 g_A (1+g_A)  f_1(\beta,\bar E) \langle \vec \sigma \rangle \cdot \hat{p}_\nu  \nonumber \\ & +
     (1-g_A^2) \beta \cos\theta_{e\nu} 
     f_2(\beta,\bar E) +  2 g_A (1-g_A)  f_2(\beta,\bar E) \langle \vec \sigma \rangle \cdot \vec\beta
    \Bigg),
\end{align}
thus showing that $B$ and $\xi$ and $A$ and $a$ receive the same radiative corrections.

\section{Differential equations}\label{sec:appdiff}

We define the class of two-loop integrals needed for the virtual-virtual calculation as
\begin{align}
I\left(\alpha,\beta,\gamma_1,\gamma_2,\sigma_1,\sigma_2,\sigma_3\right)&=-\left(4\pi\right)^4\mu^{4\varepsilon}\int_{l,k}\frac{1}{\left(v\cdot l\right)^{\alpha}}\frac{1}{\left(v\cdot k\right)^{\beta}}\frac{1}{\left(k^2\right)^{\gamma_1}}\frac{1}{\left(l^2\right)^{\gamma_2}}  \nonumber\\
 &  \times  \frac{1}{\left((k+l)^2+2p_e\cdot (k+l)\right)^{\sigma_1}}\frac{1}{\left(l^2+2p_e\cdot l\right)^{\sigma_2}}\frac{1}{\left(k^2+2p_e\cdot k\right)^{\sigma_3}}\,,
    \label{eq:twoloopint}
\end{align}
where $v$ is the nuclear velocity, $p_e$ denotes the electron four-momentum, $p_e^2 = m_e^2$, and the integration measure is defined as 
\begin{equation}
    \int_k \equiv \int \frac{d^d k}{(2\pi)^d}.
\end{equation}
\begin{align}
\varphi_1(\beta) &=\frac{1}{E_e^3} \left(\frac{\bar \mu^2}{E^2_e}\right)^{-2\varepsilon} I(1,0,1,0,1,0,0) & \;    
\varphi_2(\beta) &= \frac{1}{E_e^4}\left(\frac{\bar \mu^2}{E^2_e}\right)^{-2\varepsilon} I(1,-1,1,0,1,0,0) \nonumber \\
\varphi_3(\beta) & = \frac{1}{E^2_e} \left(\frac{\bar \mu^2}{E^2_e}\right)^{-2\varepsilon} I(0,0,1,1,1,0,0) & \; \varphi_4(\beta) & = \frac{1}{E_e}  \left(\frac{\bar \mu^2}{E^2_e}\right)^{-2\varepsilon} I(1,0,1,1,1,0,0) \nonumber \\   
\varphi_5(\beta) &= \left(\frac{\bar \mu^2}{E^2_e}\right)^{-2\varepsilon} I(1,1,1,1,1,0,0) & \; \varphi_6(\beta) & = \frac{1}{E^4_e} \left(\frac{\bar \mu^2}{E^2_e}\right)^{-2\varepsilon}  I(0,0,0,0,1,1,0) \nonumber  \\
\varphi_7(\beta) & = \frac{1}{E_e^3} \left(\frac{\bar \mu^2}{E^2_e}\right)^{-2\varepsilon}  I(1,0,0,0,1,1,0) 
&\; \varphi_8(\beta) & = \frac{1}{E_e^3}  \left(\frac{\bar \mu^2}{E^2_e}\right)^{-2\varepsilon}
I(0,1,0,0,1,1,0) \nonumber \\
\varphi_9(\beta) &= \frac{1}{E_e^2}  \left(\frac{\bar \mu^2}{E^2_e}\right)^{-2\varepsilon}  I(1,1,0,0,1,1,0) & \; \varphi_{10}(\beta) & = \frac{1}{E_e} \left(\frac{\bar \mu^2}{E^2_e}\right)^{-2\varepsilon}   I(0,1,0,1,1,1,0) \nonumber \\
\varphi_{11}(\beta) & = \frac{1}{E_e^2} \left(\frac{\bar \mu^2}{E^2_e}\right)^{-2\varepsilon}  
I(-1,1,0,1,1,1,0) & \; \varphi_{12}(\beta) &=
   \frac{1}{E_e^3} \left(\frac{\bar \mu^2}{E^2_e}\right)^{-2\varepsilon}    I(0,1,0,0,1,0,1)   \nonumber \\  
  \varphi_{13}(\beta) & = \frac{1}{E_e^2} \left(\frac{\bar \mu^2}{E^2_e}\right)^{-2\varepsilon}   I(0,0,0,0,1,1,1) & \; \varphi_{14}(\beta) &=   \frac{1}{E_e} \left(\frac{\bar \mu^2}{E^2_e}\right)^{-2\varepsilon}  I(0,1,0,0,1,1,1) \nonumber  \\
\varphi_{15}(\beta) & = \frac{1}{E_e^3} \left(\frac{\bar \mu^2}{E^2_e}\right)^{-2\varepsilon}
    I(0,1,-1,0,1,1,1). 
\end{align}
Compared to Ref.~\cite{Crosas:2025xyv}, we find it more convenient to normalize the integrals to the electron energy, rather than the electron mass, as this leads to simpler differential equations.
The functions $\varphi$ satisfy the differential equations (cf. Ref.~\cite{Crosas:2025xyv}, with the new normalization)

\begin{align}
    \partial_\beta  \varphi_1 &=\frac{5-6\varepsilon + \beta^2 (-3+4\varepsilon) }{\beta( 1-\beta^2)}\,  \varphi_1 +\frac{4(1-\varepsilon)}{\beta(1-\beta^2)}\,  \varphi_2, \nonumber \\
    \partial_\beta  \varphi_2 &= 
    - \frac{2\beta}{1-\beta^2}  (1-\varepsilon) \left(2   \varphi_2 +  \varphi_1 \right)
    , \nonumber \\
\partial_\beta \varphi_3 &= - \frac{2 \beta}{1-\beta^2} (1-2\varepsilon)\varphi_3 \nonumber \\
        \partial_\beta  \varphi_4 &=\ 
        \frac{1}{\beta(1-\beta^2)} \Bigg[ \left(-1+ 2\varepsilon + \beta^2 (-1 + 4 \varepsilon)\right) \,  \varphi_4  + \frac{-5+6\varepsilon}{\beta^2} \,  \varphi_1 - \frac{4 (1-\varepsilon)}{\beta^2} \,  \varphi_2  \nonumber \\ &
        - (2-3\varepsilon) \varphi_3
        \Bigg]
        \nonumber \\
    \partial_\beta  \varphi_5 &=
    \frac{1}{\beta(1-\beta^2)} \left[-4\varepsilon (1-\beta^2) \,  \varphi_5
    +  \frac{1-2\varepsilon}{1-4\varepsilon} \left( \frac{15 -18 \varepsilon + \beta^2 (-3+4 \varepsilon)}{\beta^4} \,  \varphi_1 \right. \right. \nonumber \\ & \left. \left.  + \frac{12 (1-\varepsilon)}{\beta^4} \,  \varphi_2  + 4 (1-3\varepsilon) \,  \varphi_4\right)
     \right]
    \nonumber \\
\partial_\beta \varphi_6 &= - \frac{4 \beta (1-\varepsilon)}{1-\beta^2} \varphi_6  \nonumber\\
    \partial_\beta  \varphi_7 &= \frac{1 - 2 \varepsilon + \beta^2 (-3+4\varepsilon)}{\beta(1-\beta^2)} \,\varphi_7 +  \frac{2(1-\varepsilon)}{\beta (1-\beta^2)} \varphi_6 \nonumber \\
    \partial_\beta  \varphi_8 &= - \frac{\beta (3-4\varepsilon)}{1-\beta^2}\,  \varphi_8 \nonumber \\
    \partial_\beta  \varphi_9 &= \frac{2}{\beta(1-\beta^2)} \left[ (1-\beta^2)(1-2\varepsilon) \, \varphi_9 +(1-\varepsilon)\varphi_7
    + \frac{3-4\varepsilon}{2} \,  \varphi_8 \right] \nonumber \\
    \partial_\beta  \varphi_{10} &= \frac{2}{\beta(1-\beta^2)} \left[ \left( (1-2\varepsilon) + \frac{\beta^2}{2}( -1+4\varepsilon) \right)  \varphi_{10} + \left(\frac{3}{2} - 2 \varepsilon\right)  \varphi_{11} - \frac{5-6\varepsilon}{4\beta^2} \varphi_1 \right.  \nonumber \\ & \left. - \frac{1-\varepsilon}{\beta^2} \varphi_2 + \frac{(1-\varepsilon)^2}{1-2\varepsilon} \frac{1}{1-\beta^2} \varphi_6 \right] \nonumber \\
    \partial_\beta  \varphi_{11}  &= \frac{2}{\beta(1-\beta^2)} \left[\frac{1}{2} (1+2\beta^2) (-1+2\varepsilon) \,  \varphi_{11} + \frac{\beta^2}{2} (-1+2\varepsilon) \,  \varphi_{10}
    + \frac{1}{4} (1-2\varepsilon) \, \varphi_1 \right. \nonumber \\   &\left. + \left(-\frac{1}{4} +\frac{ \varepsilon}{2}\right)\,  \varphi_8
    \right] \nonumber \\
    \partial_\beta \varphi_{13} &=- \frac{2\beta}{1-\beta^2} (1-2\varepsilon) \varphi_{13}
\nonumber \\
    \partial_\beta  \varphi_{14} &=
    \frac{2}{\beta(1-\beta^2)} \Bigg[ \left(-\varepsilon + \beta^2 (-1+3\varepsilon)
    \right) \varphi_{14} 
     - \frac{1}{4} (2-3\varepsilon)  \varphi_{15} + \frac{1-\varepsilon}{2} \varphi_7 \nonumber \\ &    + \frac{1}{8} (1-2\varepsilon) \varphi_8 - \frac{(1-\varepsilon)^2}{2(1-2\varepsilon)} \frac{1}{1-\beta^2} \varphi_6
     \Bigg]\nonumber \\
    \partial_\beta  \varphi_{15}&=
    \frac{2}{\beta(1-\beta^2)}  \left[
    -\frac{1}{2}\left(1-\beta^2\right)(1-2\varepsilon)
    \varphi_{15} - 2 \beta^2 (1-\beta^2) (1-2\varepsilon)\varphi_{14} \nonumber \right. \\ & \left. - 2\beta^2 (1-\varepsilon)  \varphi_7 + (1-\beta^2)(1-2\varepsilon)\, \left(\frac{1}{2} \varphi_8 - \varphi_{13}\right)
    \right].  \label{eq:differentialEe}
\end{align}
$\varphi_{12}$ has the same differential equation as $\varphi_7$.
We can partially decouple the equations for $\varphi_{10}$, $\varphi_{11}$ 
and $\varphi_{14}$ and $\varphi_{15}$ by
defining
\begin{equation}
\chi_{11} = \varphi_{11} + \varphi_{10}, \quad     \varphi_{\pm} = \varphi_{14} \pm \frac{1}{1-\beta^2}\varphi_{15}.
\end{equation}
We will therefore express the master integrals in terms of these auxiliary functions. 
The Coulomb singularities in the $\alpha^2$ corrections are proportional to the nuclear charge $Z$ and arise from the potential region. They are therefore absent from the $Z^0$ term, and the functions $\varphi_i$ are analytic in $\beta^2$ at $\beta = 0$. 
Claude Opus 5.5 leveraged this property to compute the master integrals numerically using the Frobenius method. 
For our checks, we computed $\varphi_{1,2,3,6,7,8,13}(\beta)$ 
and $\varphi_{4,5,9,10}(0)$, $\chi_{11}(0)$
and $\varphi_{\pm}(0)$ with the same techniques as we did for the $\mathcal{O}\left(\alpha^2 Z\right)$ calculation \cite{Crosas:2025xyv,3229800}: differential equations \cite{Kotikov:1990kg,Henn:2013pwa}, direct integration of Feynman-parameter representations \cite{Brown:2008um,Panzer:2014caa}, Mellin–Barnes techniques \cite{Smirnov:1999gc,Tausk:1999vh}, and sector decomposition \cite{Binoth:2000ps,Heinrich:2008si,Smirnov:2012gma}. We then determined the remaining $\varphi_i$ be solving the system of differential equations in an expansion in $\varepsilon$.
$\varphi_{4,5}(\beta)$ are determined by the initial condition at $\beta=0$. 
$\varphi_{9,10}(0)$ and $\chi_{11}(0)$ follow from the differential equations, so that our calculation provided an useful consistency check. $\varphi_9(\beta)$ is finite at $\beta = 1$, which we used to determine the integration constant. The integration constants in $\varphi_{10}$ and $\chi_{11}$
are determined by the condition that the solution is analytic in $\beta^2$ at $\beta \rightarrow 0$. Similarly, to determine $\varphi_{\pm}(\beta)$ it is sufficient to calculate the initial condition $\varphi_{-}(0)$. The value $\varphi_{+}(0)$ follows from the differential equations and analyticity.

The solution of the differential equations at the order in $\varepsilon$ needed to provide the $\alpha^2$ corrections to neutron and nuclear beta decay can be expressed in terms of harmonic polylogarithms (HPLs)  \cite{Remiddi:1999ew}. We use here the notation of Ref.~\cite{Maitre:2005uu,Maitre:2007kp},
and use both HPLs with indices $0,\pm 1$,
corresponding to the weights
\begin{equation}
    f_{\pm 1}(x) = \frac{1}{1 \mp x }, \qquad f_0(x) = \frac{1}{x}, 
\end{equation}
and HPLs with indices $0, \pm$, corresponding to the weights 
\begin{equation}
    f_{+}(x) = \frac{2}{1-x^2}, \qquad f_{-}(x) = \frac{2 x}{1-x^2}, \qquad f_0(x) = \frac{1}{x}.
\end{equation}
The HPLs are defined recursively as
\begin{equation}
    \hpl{a, a_{1,\ldots,k} }{x} = \int_0^x d t f_a(t) \hpl{a_{1,\ldots,k}}{t}.
\end{equation}
Harmonic polylogs with index different than $\pm 1$ or $0$ are given in the ``m''-notation of Ref.~\cite{Maitre:2007kp}. For example $\hpl{\pm2}{x} = \hpl{0,\pm 1}{x}$. The \texttt{HPL} Mathematica package  \cite{Maitre:2005uu,Maitre:2007kp} was extremely useful for the integration of the differential equations and for the simplification of the final expression of the VV diagrams.

We will express the solution of the differential equations in power of $\varepsilon$.
\begin{equation}
    \varphi_j(\beta) = \sum_{n} \varphi_j(\beta,n)\varepsilon^n.
\end{equation}
Most master integrals start at $n=-2$, and we need their expansion up to $n=2$.
Exceptions are $\varphi_4$, $\varphi_5$, $\varphi_{10}$, $\varphi_{14}$  and $\varphi_{15}$, for which the $\mathcal{O}(\varepsilon)$ term is sufficient.

\section{Master Integrals}
\label{sec:masterintegrals}

\subsection{$\varphi_1$,  $\varphi_2$
and $\varphi_3$
}

For $\varphi_{1,2}$ we can find an all order solution as
\begin{align}
    \varphi_1 &= - 2^{6-6\varepsilon}\sqrt{\pi} e^{2\gamma_E \varepsilon} \frac{\Gamma(1-\varepsilon) \Gamma(-1+2\varepsilon) \Gamma(-3+4\varepsilon)}{\Gamma\left(-\frac{3}{2} + 3\varepsilon\right)} \,_2F_1\left(-\frac{3}{2} + 2\varepsilon, -1 +2 \varepsilon, -\frac{3}{2} + 3 \varepsilon, \beta^2\right) \\
    \varphi_2 &= - 2^{8-6\varepsilon}\sqrt{\pi} e^{2\gamma_E \varepsilon} \frac{\Gamma(2-\varepsilon) \Gamma(-2+2\varepsilon) \Gamma(-4+4\varepsilon)}{\Gamma\left(-\frac{5}{2} + 3\varepsilon\right)} \,_2F_1\left( 2(-1+\varepsilon), -\frac{3}{2} +2 \varepsilon, -\frac{5}{2} + 3 \varepsilon, \beta^2\right).
    \label{eq:phi2}
\end{align}
Expanding in $\varepsilon$
\begin{align}
    \varphi_1(\beta,-2) &= -(1-\beta^2) \nonumber\\
 \varphi_1(\beta,-1) &=  \left[-\frac{4}{3} + 2 \beta^2 - 2 (1-\beta^2) \hpl{-}{\beta} \right] \nonumber \\ 
\varphi_1(\beta,0) &= \Bigg[
     2 (1-\beta^2) \Big(\hpl{+,+}{\beta} 
    - 2 \hpl{-,-}{\beta}\Big) 
 +\left(-\frac{8}{3} + 4 \beta^2\right) \hpl{-}{\beta} \nonumber \\
& + 4 \beta \left(-1 + \frac{2}{3}\beta^2\right) \hpl{+}{\beta}   + \frac{56}{9} - \frac{4}{3}\beta^2 +\frac{\pi^2}{2} (1-\beta^2)\Bigg] \nonumber \\
\varphi_1(\beta,1) & =
 \Bigg\{
2 (1-\beta^2) \Big[ -4 \hpl{-,-,-}{\beta} + 2 \hpl{-,+,+}{\beta}  - 6 \hpl{+,0,+}{\beta} - \hpl{+,-,+}{\beta} \nonumber \\ & + 2 \hpl{+,+,-}{\beta}\Big] 
+\left(\frac{8}{3} -4 \beta^2\right) \hpl{+,+}{\beta}  + \frac{8}{3}\beta (-3+ 2 \beta^2) \hpl{+,-}{\beta} \nonumber \\ & + \beta \left(4 - \frac{8}{3}\beta^2\right) \hpl{-,+}{\beta} + \left(-\frac{16}{3} + 8 \beta^2\right) \hpl{-,-}{\beta}+ 8 \beta (3-2\beta^2) \hpl{0,+}{\beta} \nonumber \\
&
+ \frac{88}{9}\beta (-3+2\beta^2) \hpl{+}{\beta} + \left(\frac{112}{9} -\frac{8}{3}\beta^2 + \pi^2 (1-\beta^2)\right) \hpl{-}{\beta} \nonumber \\ & - \frac{118}{3}(1-\beta^2)\zeta_3 + \left(\frac{2}{3} -\beta^2\right) \pi^2 + \frac{40}{27} (38 - 21\beta^2)
\Bigg\} , \nonumber \\
\varphi_1(\beta,2) &= 
\frac{1-\beta^2}{6} \Bigg\{ 
-4 \hpl{-}{\beta}^4 + 
 12 \hpl{-}{\beta}^2 \hpl{+}{ \beta}^2 - 
 \hpl{+}{\beta}^4 \nonumber \\ & + 
 72 \hpl{-}{\beta} \hpl{+}{ \beta} \hpl{0, 
    +}{\beta} - 216 \hpl{0, +}{ \beta}^2  - 
 18 \hpl{-}{\beta} \hpl{+}{ \beta} \hpl{-, 
    +}{\beta} \nonumber \\ & - 
 216 \hpl{0, +}{\beta} \hpl{-, +}{\beta} - 
 54 \hpl{-, +}{\beta}^2  + 
 432 \hpl{+}{\beta} \hpl{0, 0, +}{\beta} \nonumber \\ & - 
 216 \hpl{+}{\beta} \hpl{0, +, -}{\beta}  + 288 \hpl{-}{\beta} \hpl{0, +, +}{\beta} - 
 54 \hpl{+}{\beta} \hpl{-, +, -}{\beta} \nonumber \\ &
 + 
 144 \hpl{-}{\beta} \hpl{-, +, +}{\beta}
\Bigg\} + 
\left(2-3 \beta^2\right) \Bigg(-\frac{8}{9} \hpl{-}{\beta}^3 +\frac{4}{3} \hpl{-}{\beta} \hpl{+}{\beta}^2 \nonumber \\
&  - 8
\hpl{+}{\beta} \hpl{0, +}{ \beta}    -4 \hpl{+}{\beta} 
  \hpl{-, +}{\beta} + 16\hpl{0,+,+}{\beta} + 8 \hpl{-,+,+}{\beta}
\Bigg)  \nonumber \\ & + \beta (3-2 \beta^2) \Bigg( \frac{4}{9}  \hpl{+}{\beta}^3 - \frac{8}{3} \hpl{+}{\beta} \hpl{-}{\beta}^2 - 8
\hpl{-}{\beta}\hpl{0, +}{\beta}  \nonumber \\ & + 2 \hpl{-}{\beta}
   \hpl{-,+}{\beta} - 48 \hpl{0,0,+}{\beta} + 24  \hpl{0,+,-}{\beta}
+ 6 \hpl{-,+,-}{\beta}\Bigg)   \nonumber \\
& - \frac{88}{9} \beta (3-2\beta^2) \Bigg( 2 \hpl{-}{\beta} \hpl{+}{\beta} - 6 \hpl{0,+}{\beta} -3 \hpl{-,+}{\beta}\Bigg) \nonumber \\
& +\frac{1}{18} \left(  9 \pi^2 (1-\beta^2)+ 8 (14 - 3 \beta^2)\right) \Big(2 \hpl{-}{\beta}^2 - \hpl{+}{\beta}^2\Big) \nonumber \\
& -\frac{2}{27} (-680 + 9 \pi^2) \beta (-3 + 2 \beta^2) \hpl{+}{\beta} \nonumber \\ & + \frac{1}{27} (\pi^2 (36 - 54 \beta^2) + 80 (38 - 21 \beta^2) + 
   2124 (-1 + \beta^2) \zeta_3) \hpl{-}{\beta} \nonumber \\
 &  +\frac{299}{120} \pi^4 (1 - \beta^2) + 
 \frac{2}{9} \pi^2 (-14 + 3 \beta^2) + 
 \frac{4}{81} (6056 - 3756 \beta^2 + 531 (-2 + 3 \beta^2) \zeta_3)
\end{align}
and 
\begin{align}
    \varphi_2(\beta,-2) &= \frac{1}{4} (5-6\beta^2 + \beta^4) \nonumber\\
\varphi_2(\beta,-1) &= \frac{1}{2} (5-6\beta^2 + \beta^4) \hpl{-}{\beta} + \frac{17-30\beta^2+ 9 \beta^4}{12} \nonumber \\
\varphi_2(\beta,0) &= (5-6\beta^2 + \beta^4) \Big[ \hpl{-,-}{\beta} - \frac{1}{2} \hpl{+,+}{\beta} - \frac{\pi^2}{8}\Big] + \frac{17-30 \beta^2 + 9 \beta^4}{6} \hpl{-}{\beta} \nonumber\\
& + \frac{\beta}{3} (15 -13 \beta^2) \hpl{+}{\beta} + \frac{-301 + 150 \beta^2 + 63 \beta^4}{36} \nonumber \\
\varphi_2(\beta,1) &= (5-6\beta^2 + \beta^4) \Big[ 2 \hpl{-,-,-}{\beta} -  \hpl{-,+,+}{\beta}  + 3 \hpl{+,0,+}{\beta}  + \frac{1}{2} \hpl{+,-,+}{\beta} \nonumber \\ & -  \hpl{+,+,-}{\beta} -\frac{\pi^2}{4} \hpl{-}{\beta} + \frac{59}{6} \zeta_3\Big] \nonumber \\ &
+ \frac{17-30\beta^2+ 9 \beta^4}{3} \Big[ -\frac{1}{2} \hpl{+,+}{\beta} + \hpl{-,-}{\beta} - \frac{\pi^2}{8}\Big] \nonumber \\
&+ \frac{\beta}{3} (15-13\beta^2) \Big[2 \hpl{+,-}{\beta} - \hpl{-,+}{\beta} - 6 \hpl{0,+}{\beta}\Big] + \frac{\beta}{9} (321-277 \beta^2) \hpl{+}{\beta} \nonumber \\
& + \frac{-301 + 150\beta^2 + 63 \beta^4}{18} \hpl{-}{\beta}  + \frac{5}{108} \left(-1499 + 1146\beta^2 + 81 \beta^4\right) \nonumber \\
\varphi_2(\beta,2) &= \frac{5-6 \beta^2+ \beta^4}{24} \Bigg\{ 
4 \hpl{-}{\beta}^4 - 
 12 \hpl{-}{\beta}^2 \hpl{+}{ \beta}^2 + 
 \hpl{+}{\beta}^4 \nonumber \\ &- 
 72 \hpl{-}{\beta} \hpl{+}{\beta} \hpl{0, 
    +}{\beta} + 216 \hpl{0, +}{\beta}^2 + 
 18 \hpl{-}{\beta} \hpl{+}{\beta} \hpl{-, 
    +}{\beta} \nonumber \\ & + 
 216 \hpl{0, +}{\beta} \hpl{-, +}{\beta} + 
 54 \hpl{-, +}{\beta}^2 - 
 432 \hpl{+}{\beta} \hpl{0, 0, +}{\beta}  \nonumber \\ & +
 216 \hpl{+}{\beta} \hpl{0, +, -}{\beta} - 
 288 \hpl{-}{\beta} \hpl{0, +, +}{\beta} + 
 54 \hpl{+}{\beta} \hpl{-, +, -}{\beta} \nonumber \\ & - 
 144 \hpl{-}{\beta} \hpl{-, +, +}{\beta}
\Bigg\}
+ (17 - 30 \beta^2 + 9 \beta^4) \Bigg(
\frac{1}{9} \hpl{-}{\beta}^3 \nonumber \\ & - 
 \frac{1}{6} \hpl{-}{\beta} \hpl{+}{\beta}^2 + 
 \hpl{+}{\beta} \hpl{0, +}{\beta} + 
 \frac{1}{2} \hpl{+}{\beta} \hpl{-, +}{\beta} \nonumber \\
 & -2 \hpl{0, +, +}{\beta} - 
   \hpl{-,+, +}{\beta}
 \Bigg) \nonumber \\
& + (15 - 13 \beta^2) \beta \Bigg( \frac{2}{3} \hpl{-}{\beta}^2 \hpl{+}{\beta} + 
 12 \hpl{0, 0, +}{\beta} - \frac{1}{9} \hpl{+}{\beta}^3 \nonumber \\ & 
 + \frac{1}{2}  \hpl{-}{\beta} (4 \hpl{0, +}{\beta} - 
   \hpl{-, +}{\beta}) - 6 \hpl{0,+,-}{\beta} - \frac{3}{2} \hpl{-,+,-}{\beta}
 \Bigg) \nonumber \\
 &  + \frac{1}{3} \beta (-321  + 277 \beta^2) \Big( 2 \hpl{0,+}{\beta} + \hpl{-,+}{\beta} - \frac{2}{3} \hpl{-}{\beta} \hpl{+}{\beta}\Big) \nonumber \\
&-\frac{1}{72} (602 - 6 \beta^2 (50 + 21 \beta^2) + 
   9 \pi^2 (5 - 
      6 \beta^2 + \beta^4)) \Big(2 \hpl{-}{\beta}^2 - 
   \hpl{+}{\beta}^2\Big) \nonumber 
   \\ & + \frac{1}{54} \beta \Big(9750 - 8390 \beta^2 + 9 \pi^2 (-15 + 13 \beta^2)\Big) \hpl{+}{\beta} \nonumber \\
   &+ \Big(-\frac{\pi^2}{12}  (17 - 30 \beta^2 + 9 \beta^4) + 
 \frac{5}{54} (-1499 + 1146 \beta^2 + 81 \beta^4) + 
 \frac{59}{3} (5 - 6 \beta^2 + \beta^4) \zeta_3 \Big) \nonumber \\ & \times \hpl{-}{\beta}   -\frac{116245}{324} + \frac{15889 \beta^2}{54} + \frac{31 \beta^4}{4} - 
 \frac{299}{480} \pi^4 (5 - 6 \beta^2 + \beta^4) \nonumber \\ & - 
 \frac{1}{72} \pi^2 (-301 + 150 \beta^2 + 63 \beta^4) + 
 \frac{59}{18} (17 - 30 \beta^2 + 9 \beta^4) \zeta_3.
\end{align}
$\varphi_3$ is given by
\begin{align}
 \varphi_3 &= (1-\beta^2) \Big\{ 1 + 2 \varepsilon \hpl{-}{\beta} 
    + 4 \varepsilon^2 \hpl{-,-}{\beta}
    + 8 \varepsilon^3 \hpl{-,-,-}{\beta}
    + 16 \varepsilon^4 \hpl{-,-,-,-}{\beta}
    \Big\} \nonumber \\
    & \times \left\{   \frac{1}{2\varepsilon^2} + \frac{5}{4\varepsilon} + \frac{33  + 10 \pi^2}{24} 
    +  \frac{\varepsilon}{48} (-165 + 50 \pi^2 + 176 \zeta_3 )  \nonumber \right. \\ & \left. 
    + \varepsilon^2  \frac{1}{480} \left( -14235 + 550 \pi^2 + 202 \pi^4 + 4400 \zeta_3\right)
    \right\}
\end{align}

\subsection{$\varphi_{4}$ and $\varphi_{5}$}

The $\varepsilon$ expansion of $\varphi_{4}$ is given by
\begin{align}
    \varphi_4(\beta,-1) &= -1 \nonumber \\
    \varphi_4(\beta,0) &= -2 \hpl{-}{\beta} +\frac{2}{3 \beta} \Big(3\beta^2 - (1-\beta^2) \pi^2\Big) \hpl{+}{\beta} - \frac{1-\beta^2}{6\beta} \hpl{+}{\beta}^3 -9  \nonumber \\
    \varphi_4(\beta,1) &= \frac{1-\beta^2}{6\beta} \Bigg\{ 
    -2 \hpl{-}{\beta} \hpl{+}{\beta}^3 + 
 18 \hpl{+}{\beta}^2 \hpl{0, +}{\beta} \nonumber \\ & +
 9 \hpl{+}{\beta}^2 \hpl{-, +}{\beta} - 
 72 \hpl{+}{\beta} \hpl{0, +, +}{\beta} - 
 36 \hpl{+}{\beta} \hpl{-, +, +}{\beta} \nonumber \\ & + 
 96 \hpl{0, +, +, +}{\beta} + 
 48 \hpl{-, +, +, +}{\beta} - \hpl{+}{\beta}^3
     \Bigg\} \nonumber \\ &
     - \frac{4 \pi^2}{3} \frac{1-\beta^2}{\beta} \left( \hpl{0,+}{\beta} + \frac{1}{2} \hpl{-,+}{\beta}+\hpl{-}{\beta}\hpl{+}{\beta}\right) \nonumber \\
 &     -2 \hpl{-}{\beta}^2 + 
 4 \beta \hpl{-}{\beta} \hpl{+}{\beta} + 
 \hpl{+}{\beta}^2 - 12 \beta \hpl{0, +}{\beta} \nonumber \\
  & - 
 6 \beta \hpl{-, +}{\beta} -18 \hpl{-}{\beta} + \frac{1-\beta^2}{\beta} \left(
  -\frac{2 \pi^2}{3}   + 16 \zeta_3
  \right) \hpl{+}{\beta} + 18 \beta \hpl{+}{\beta} \nonumber \\ & -55 + \frac{\pi^2}{2},
\end{align}
while $\varphi_5$ is
\begin{align}
    \varphi_5(\beta,-1) &= -\frac{4}{3} \pi^2 \nonumber  \\
    \varphi_5(\beta,0) &=
    -8 \pi^2 + 32 \zeta_3 - \frac{8}{3} \pi^2 \hpl{-}{\beta} + \frac{8 \pi^2}{3\beta} \hpl{+}{\beta} + \frac{2}{3\beta} \hpl{+}{\beta}^3 - 
 8 \hpl{0, +, +}{\beta} \nonumber \\ &- 
 4 \hpl{-, +, +}{\beta}  \nonumber \\
\varphi_5(\beta,1) & = 
 \frac{4}{3\beta}\hpl{-}{\beta} \hpl{+}{\beta}^3 - 
 \frac{1}{2} \hpl{+}{\beta}^4 - \frac{12}{\beta}
 \hpl{+}{\beta}^2 \hpl{0, +}{\beta} + 
 8 \hpl{0, +}{\beta}^2 \nonumber \\ & - \frac{6}{\beta}
  \hpl{+}{\beta}^2 \hpl{-, +}{\beta} + 
 24 \hpl{0, +}{\beta} \hpl{-, +}{\beta} + 
 2 \hpl{-, +}{\beta}^2 \nonumber \\ & - 
 48 \hpl{-}{\beta} \hpl{0, +, +}{\beta} + \frac{48}{\beta}
  \hpl{+}{\beta} \hpl{0, +, +}{\beta} - 
 8 \hpl{-}{\beta} \hpl{-, +, +}{\beta} \nonumber \\ & + \frac{24}{\beta}
  \hpl{+}{\beta} \hpl{-, +, +}{\beta} + 
 32 \hpl{0, +, 0, +}{\beta} + 
 32 \hpl{0, +, -, +}{\beta}  \nonumber \\ & + 
 32 \hpl{0, +, +, -}{\beta} - \frac{64}{\beta}
  \hpl{0, +, +, +}{\beta} + 
 8 \hpl{-, +, -, +}{\beta} - 
 \frac{32}{\beta} \hpl{-, +, +, +}{\beta} \nonumber \\ & + \frac{4}{\beta} \hpl{+}{\beta}^3 - 
 48 \hpl{0, +, +}{\beta} - 
 24 \hpl{-, +, +}{\beta} \nonumber  -\frac{8}{3} \pi^2 \hpl{-}{\beta}^2 \\
& + \frac{16 \pi^2}{3\beta}
  \hpl{-}{\beta} \hpl{+}{\beta} - 
 4 \pi^2 \hpl{+}{\beta}^2 + \frac{16 \pi^2}{3\beta}
  \hpl{0, +}{\beta}  + \frac{
 8 \pi^2}{3\beta} \hpl{-, +}{\beta} \nonumber \\ & - \frac{16 \pi^2 - 64 \zeta_3}{\beta}  \left(\beta \hpl{-}{\beta} - \hpl{+}{\beta}\right)  - 48 \pi^2 + 192 \zeta_3   - \frac{10}{3} \pi^4 . 
\end{align}
Neither $\varphi_{4}$ nor $\varphi_{5}$ has a $1/\varepsilon^2$ term.

\subsection{$\varphi_6$, $\varphi_7$, $\varphi_8$ and $\varphi_{12}$}

$\varphi_6$ and $\varphi_8$ are given by
\begin{align}
    \varphi_6&=(1-\beta^2)^{2}\Big\{ 1 + 2 \varepsilon \hpl{-}{\beta} 
    + 4 \varepsilon^2 \hpl{-,-}{\beta}
    + 8 \varepsilon^3 \hpl{-,-,-}{\beta}
    + 16 \varepsilon^4 \hpl{-,-,-,-}{\beta}
    \Big\} \nonumber \\ & \left(\frac{1}{\varepsilon^2}+\frac{2}{\varepsilon}+3+\frac{\pi^2}{6}
    +  \frac{\varepsilon}{3} (12 + \pi^2 - 2 \zeta_3) + \varepsilon^2 \left(5 + \frac{\pi^2}{2} + \frac{7}{360} \pi^4 - \frac{4}{3} \zeta_3 \right)
    \right), \\
    \varphi_8&=(1-\beta^2)^{3/2}\left(1+2\varepsilon H_{-}(\beta)+4\varepsilon^2 H_{-,-}(\beta)\right)\left(\frac{32\pi^2}{3}\varepsilon+\frac{64\pi^2}{9}\left(11-12\log(2)\right)\varepsilon^2\right).\end{align}
$\varphi_7$ can be solved for all $\varepsilon$
\begin{equation}
\varphi_7(\beta) = 2 e^{2 \varepsilon \gamma_E} (1-\beta^2)^{1-\varepsilon}\frac{1}{1-2 \varepsilon} \Gamma(\varepsilon) \Gamma(-1+\varepsilon) _2 F_1\left(-\frac{1}{2} + \varepsilon, \varepsilon, \frac{1}{2}+ \varepsilon,\beta^2\right),
\end{equation}
giving rise to the expansion
\begin{align}
\varphi_7(\beta,-2) &=  - 2 (1-\beta^2) \nonumber \\
\varphi_7(\beta,-1) &=   (1-\beta^2) \left(-6 + 2 \beta H_+(\beta) - 4 H_-(\beta)\right) \nonumber \\
\varphi_7(\beta,0) &= (1-\beta^2) \Bigg\{ -14 - \frac{\pi^2}{3} - 4 \hpl{-}{\beta}^2 + 
 6 \beta \hpl{+}{\beta}\nonumber \\ & + 
 4 \hpl{-}{\beta} \Big(-3 + \beta \hpl{+}{\beta}\Big) - 
 2 \beta \Big(2 \hpl{0, +}{\beta} + \hpl{-, +}{\beta} \Big) \Bigg\}  \nonumber \\
\varphi_7(\beta,1) &= (1-\beta^2) \Bigg\{ 
-30 - \pi^2 + \frac{4}{3} \zeta_3 - 12 \hpl{-}{\beta}^2 - 
 \frac{8}{3} \hpl{-}{\beta}^3   + 
 12 \beta \hpl{-}{\beta} \hpl{+}{\beta} \nonumber \\ & + 
 4 \beta \hpl{-}{\beta}^2 \hpl{+}{\beta} - 
 12 \beta \hpl{0, +}{\beta} - 
 4 \beta \hpl{-}{\beta} \hpl{0, +}{\beta} - 
 6 \beta \hpl{-, +}{\beta} \nonumber \\ & - 
 3 \beta \hpl{-}{\beta} \hpl{-, +}{\beta} + 
 8 \beta \hpl{0, 0, +}{\beta} - 
 4 \beta \hpl{0, +, -}{\beta} - \beta \hpl{-, +, 
    -}{\beta} \nonumber \\ &  +
    \frac{1}{3} (42+\pi^2) \left( \beta \hpl{+}{\beta} -2 \hpl{-}{\beta}\right)
\Bigg\}  \nonumber \\
\varphi_7(\beta,2) &= (1-\beta^2) \Bigg\{ 
-\frac{4}{3} \hpl{-}{\beta}^4 + 
\frac{8}{3} \beta \hpl{-}{\beta}^3 \hpl{+}{\beta} - 
 2 \beta \hpl{-}{\beta}^2 \hpl{0, +}{\beta} \nonumber \\ &- 
 \frac{7}{3} \beta \hpl{-}{\beta}^2 \hpl{-, +}{\beta} + 
 8 \beta \hpl{-}{\beta} \hpl{0, 0, +}{\beta} - 
 4 \beta \hpl{-}{\beta} \hpl{0, +, -}{\beta} \nonumber \\ &  - 
 \frac{4}{3} \beta \hpl{-}{\beta} \hpl{-, +, 
    -}{\beta} - 16 \beta \hpl{0, 0, 0, +}{\beta} + 
 8 \beta \hpl{0, 0, +, -}{\beta} \nonumber \\ & - 
 4 \beta \hpl{0, +, -, -}{\beta} - 
 \frac{2}{3} \beta \hpl{-, +, -, -}{\beta} \nonumber \\ &
 -8 \hpl{-}{\beta}^3 + 
 12 \beta \hpl{-}{\beta}^2 \hpl{+}{\beta} - 
 3 \beta \hpl{-}{\beta} \Big(4 \hpl{0, +}{\beta} + 
    3 \hpl{-, +}{\beta}\Big) \nonumber \\ & + 
 3 \beta (8 \hpl{0, 0, +}{\beta} - 
    4 \hpl{0, +, -}{\beta} - 
    \hpl{-, +, -}{\beta}) \nonumber \\
& -\frac{1}{3} (42 + \pi^2) \Big(2 \hpl{-}{\beta}^2 - 
   2 \beta \hpl{-}{\beta} \hpl{+}{\beta} + \beta (2 
\hpl{0, +}{\beta} + \hpl{-, +}{\beta})\Big) \nonumber \\
& -\frac{1}{3} \Big(2 \hpl{-}{\beta} - \beta \hpl{+}{\beta}\Big) \Big(90 + 
   3 \pi^2 - 4 \zeta_3\Big) \nonumber \\
 &  -62 - \frac{7}{3}\pi^2  - \frac{7}{180} \pi^4 + 4 \zeta_3 \Bigg\}.
  \end{align}
$\varphi_{12}$ is equal to $\varphi_7$

\subsection{$\varphi_9$}

$\varphi_9$ is given by
\begin{align}
    \varphi_9(\beta,-2) &= 2 \nonumber \\
    \varphi_9(\beta,-1) &= 8  + 4 \hpl{-}{\beta} - 4 \beta \hpl{+}{\beta} \nonumber \\
    \varphi_9(\beta,0) & = 24 + \frac{\pi^2}{3} - 4\pi^2 \beta^2 + 4 \hpl{-}{\beta}^2 - 8 \hpl{-}{\beta} \Big(-2 + \beta \hpl{+}{\beta}\Big) \nonumber \\
    & + 2 \beta \Bigg( -8 \hpl{+}{\beta} + \beta \hpl{+}{\beta}^2 + 4 \hpl{0,+}{\beta} + 2 \hpl{-,+}{\beta} \Bigg) \nonumber  \\
\varphi_9(\beta,1) & = -16 \beta \hpl{0, 0, +}{\beta} + 
 8 \beta \hpl{0, -, +}{\beta} + 
 16 \beta \hpl{0, +, -}{\beta} - 
 16 \beta^2 \hpl{0, +, +}{\beta} \nonumber \\ & + 
 8 \beta \hpl{-, 0, +}{\beta} + 
 16 \hpl{-, -, -}{\beta} - 
 4 \beta \hpl{-, -, +}{\beta} - 
 8 \beta \hpl{-, +, -}{\beta} \nonumber \\ & - 
 8 \beta^2 \hpl{+, 0, +}{\beta} - 
 16 \beta \hpl{+, -, -}{\beta} + 
 4 \beta^2 \hpl{+, -, +}{\beta} + 
 8 \beta^2 \hpl{+, +, -}{\beta} \nonumber \\
 &  +  32 \beta \hpl{0, +}{\beta} + 
 32 \hpl{-, -}{\beta} - 
 16 \beta \hpl{-, +}{\beta} - 
 32 \beta \hpl{+, -}{\beta} \nonumber \\
 & + 
 16 \beta^2 \hpl{+, +}{\beta}  + 16 \pi^2 \beta^2 \hpl{0}{\beta} + 48 \hpl{-}{\beta} + 
 \frac{2}{3} \pi^2 \hpl{-}{\beta} - 
 48 \beta \hpl{+}{\beta} \nonumber \\ & - 
 \frac{2}{3} \pi^2 \beta \hpl{+}{\beta}  + 
 8 \pi^2 \beta^2 \hpl{+}{\sqrt{1 - \beta^2}}  + 64 + \frac{4 \pi^2}{3} - 16 \pi^2 \beta^2 - 
 16 \pi^2 \sqrt{1 - \beta^2} \nonumber \\ & + 16 \pi^2 \beta^2  \log(2) - \frac{4}{3}
 \zeta_3 \nonumber \\
 \varphi_9(\beta,2) &= 
32 \beta \hpl{0, 0, 0, +}{\beta} - 
 16 \beta \hpl{0, 0, -, +}{\beta} - 
 32 \beta \hpl{0, 0, +, -}{\beta}  + 
 64 \beta^2 \hpl{0, 0, +, +}{\beta} \nonumber \\ & - 
 16 \beta \hpl{0, -, 0, +}{\beta} + 
 8 \beta \hpl{0, -, -, +}{\beta}  + 
 16 \beta \hpl{0, -, +, -}{\beta} + 
 32 \beta^2 \hpl{0, +, 0, +}{\beta} \nonumber \\ &  + 
 32 \beta \hpl{0, +, -, -}{\beta}  - 
 16 \beta^2 \hpl{0, +, -, +}{\beta} - 
 32 \beta^2 \hpl{0, +, +, -}{\beta} - 
 16 \beta \hpl{-, 0, 0, +}{\beta} \nonumber \\ & + 
 8 \beta \hpl{-, 0, -, +}{\beta} + 
 16 \beta \hpl{-, 0, +, -}{\beta} + 
 8 \beta \hpl{-, -, 0, +}{\beta}  + 
 32 \hpl{-, -, -, -}{\beta}  \nonumber \\ &- 
 4 \beta \hpl{-, -, -, +}{\beta} - 
 8 \beta \hpl{-, -, +, -}{\beta}  - 
 16 \beta \hpl{-, +, -, -}{\beta} + 
 16 \beta^2 \hpl{+, 0, 0, +}{\beta}  \nonumber \\ &- 
 8 \beta^2 \hpl{+, 0, -, +}{\beta}  - 
 16 \beta^2 \hpl{+, 0, +, -}{\beta} - 
 8 \beta^2 \hpl{+, -, 0, +}{\beta} - 
 32 \beta \hpl{+, -, -, -}{\beta} \nonumber \\ & + 
 4 \beta^2 \hpl{+, -, -, +}{\beta} + 
 8 \beta^2 \hpl{+, -, +, -}{\beta} + 
 16 \beta^2 \hpl{+, +, -, -}{\beta} 
-64 \beta \hpl{0, 0, +}{\beta} \nonumber \\
 &  + 
 32 \beta \hpl{0, -, +}{\beta} + 
 64 \beta \hpl{0, +, -}{\beta} - 
 64 \beta^2 \hpl{0, +, +}{\beta}   + 
 32 \beta \hpl{-, 0, +}{\beta}  \nonumber \\ & +
 64 \hpl{-, -, -}{\beta} - 
 16 \beta \hpl{-, -, +}{\beta} - 
 32 \beta \hpl{-, +, -}{\beta}  - 
 32 \beta^2 \hpl{+, 0, +}{\beta} \nonumber \\ &- 
 64 \beta \hpl{+, -, -}{\beta}  + 
 16 \beta^2 \hpl{+, -, +}{\beta} + 
 32 \beta^2 \hpl{+, +, -}{\beta} + 32 \pi^2 \beta^2 \hpl{0}{\beta}^2 \nonumber \\
& + 
 32 \pi^2 \beta^2 \hpl{0}{\beta} \hpl{-}{\sqrt{
   1 - \beta^2}} + 
 4 \pi^2 \beta^2 \hpl{-}{\sqrt{1 - \beta^2}}^2 \nonumber \\ & - 
 64 \pi^2 \beta^2 \hpl{0}{\beta} \hpl{+}{\sqrt{
   1 - \beta^2}} + 
 16 \pi^2 \beta^2 \hpl{-}{\beta} \hpl{+}{\sqrt
  {1 - \beta^2}} \nonumber \\ & - 
 24 \pi^2 \beta^2 \hpl{-}{\sqrt{1 - \beta^2}} \hpl{+}{\sqrt{1 - \beta^2}} + 
 4 \pi^2 \beta^2 \hpl{+}{\sqrt{1 - \beta^2}}^2 \nonumber \\ & - 
 64 \pi^2 \beta^2 \hpl{0, 0}{\beta}  - 
 16 \pi^2 \beta^2 \hpl{0, -}{ 
   \frac{1 + \sqrt{1 - \beta^2}}{2}} + 
 96 \beta \hpl{0, +}{\beta} \nonumber \\ & + 
 \frac{4}{3} \pi^2 \beta \hpl{0, +}{\beta}  + 
 32 \pi^2 \beta^2 \hpl{0, +}{\sqrt{1 - \beta^2}}  - 
 16 \pi^2 \beta^2 \hpl{0, +}{\frac{1 + \sqrt{1 - \beta^2}}{2}} \nonumber \\ & + 
 96 \hpl{-, -}{\beta}  + 
 \frac{4}{3} \pi^2 \hpl{-, -}{\beta} - 
 48 \beta \hpl{-, +}{\beta} - 
 \frac{2}{3} \pi^2 \beta \hpl{-, +}{\beta}  - 
 96 \beta \hpl{+, -}{\beta}  \nonumber \\ & - 
 \frac{4}{3} \pi^2 \beta \hpl{+, -}{\beta} + 
 48 \beta^2 \hpl{+, +}{\beta}  + 
\frac{2}{3} \pi^2 \beta^2 \hpl{+, +}{\beta}  -64 \pi^2 \beta^2 \hpl{0}{\beta} \nonumber \\ & + 128 \hpl{-}{\beta} - 
 128 \beta \hpl{+}{\beta}   + 
 \frac{8}{3} \pi^2 \hpl{-}{\beta} - 
 32 \pi^2 \sqrt{1 - \beta^2} \hpl{-}{\beta} \nonumber \\
 & - 
 64 \pi^2 \beta^2 \hpl{-}{\sqrt{1 - \beta^2}}  - 
 \frac{8}{3} \pi^2 \beta \hpl{+}{\beta} + 
 32 \pi^2 \beta^2 \hpl{+}{\sqrt{1 - \beta^2}} \nonumber \\ &  + 
 16 \pi^2 \beta^2 \hpl{-}{\sqrt{1 - \beta^2}} \log(2) - 
 48 \pi^2 \beta^2 \hpl{+}{\sqrt{1 - \beta^2}} \log(2) - 
\frac{8}{3} \hpl{-}{\beta} \zeta_3 \nonumber \\ &  + 
 \frac{8}{3} \beta \hpl{+}{\beta} \zeta_3  +160 + \pi^4 \left(\frac{7}{180} - \frac{22 \beta^2}{3}\right) + 
 4 \pi^2 \Bigg(1 - 32 \sqrt{1 - \beta^2} \nonumber\\
& + 
    32 \sqrt{1 - \beta^2} \log(2) - 
    4 \beta^2 \Big(3 -4 \log(2) + 3\log^2(2)\Big)\Bigg) - \frac{16}{3} \zeta_3.
\end{align}
$\varphi_9$ is the first function that contains HPL of the variable $\sqrt{1-\beta^2}$.

\subsection{$\varphi_{10}$ and $\varphi_{11}$}

The differential equations for $\varphi_{10}$ and $\varphi_{11}$ partially decouple by introducing $\chi_{11} = \varphi_{11} + \varphi_{10}$. We thus present results in terms of $\varphi_{10}$
and $\chi_{11}$. We need $\varphi_{10}$ at $\mathcal O(\varepsilon)$
\begin{align}
    \varphi_{10}(\beta,-2) &= -\frac{1}{2}  \nonumber \\
    \varphi_{10}(\beta,-1) &= - 3 - \hpl{-}{\beta} \nonumber \\
    \varphi_{10}(\beta,0) &=  - \frac{1-\beta^2}{\beta} \left( \hpl{+,+,+}{\beta} + \frac{2}{3} \pi^2 \hpl{+}{\beta}\right)  + \hpl{+,+}{\beta} - 2 \hpl{-,-}{\beta} \nonumber \\ &  - 6 \hpl{-}{\beta} -14  + \frac{11\pi^2}{12} \nonumber \\ 
        \varphi_{10}(\beta,1) &=  \frac{1-\beta^2}{6\beta} \Bigg\{
    30 \hpl{-,+,+,+}{\beta} + 60 \hpl{0,+,+,+}{\beta} - 30 \hpl{-,+,+}{\beta} \hpl{+}{\beta} \nonumber \\
&    - 60 \hpl{0,+,+}{\beta} \hpl{+}{\beta} + 9\hpl{-,+}{\beta} \hpl{+}{\beta}^2 + 18 \hpl{0,+}{\beta} \hpl{+}{\beta}^2 \nonumber \\ & - 2\hpl{+}{\beta}^3 \hpl{-}{\beta} \Bigg\}
-\frac{2}{3} \hpl{-}{\beta}^3 + 
 \hpl{-}{\beta} \hpl{+}{\beta}^2  + \frac{1}{3}  \beta \hpl{+}{ \beta}^3 \nonumber \\ & - 
 6 \hpl{+}{\beta} \hpl{0, +}{ \beta} - 
 3 \hpl{+}{\beta} \hpl{-,+}{\beta} + 
 8 \hpl{0, +, +}{\beta} + 4 \hpl{-, +, +}{\beta} +
\nonumber \\
&+ \frac{1-\beta^2}{\beta} \pi^2 \Bigg\{ 
-\frac{8}{3}  \hpl{-,+}{\beta} + \frac{2}{3}  \hpl{-}{\beta}\hpl{+}{\beta} + 4  \hpl{0}{\beta} \hpl{+}{\beta} - \frac{16}{3}  \hpl{0,+}{\beta}
\nonumber \\
& - \frac{1}{2} \hpl{+}{\beta}^2
\Bigg\} 
- 6 \hpl{-}{\beta}^2 + 3 \hpl{+}{\beta}^2 - \frac{2}{3}(42 + \pi^2) \hpl{-}{\beta} \nonumber \\
& + \frac{2 (1-\beta^2)}{3 \beta}  \Big( \pi^2 (-2 + 6 \log(2)) + 15 \zeta_3 \Big) \hpl{+}{\beta}  + \frac{\pi^2 (8+3\beta)}{6\beta} \hpl{+}{\beta} -5 \pi^2 \hpl{0}{\beta}  \nonumber \\
& + \frac{\pi^2}{\beta} \left(-3 \beta \hpl{-1}{\sqrt{\frac{1-\beta}{1+\beta}}} - 5\beta  \hpl{1}{\sqrt{\frac{1-\beta}{1+\beta}}} - 8 (1-\beta^2) \hpl{2}{\sqrt{\frac{1-\beta}{1+\beta}}}\right)
 \nonumber \\
 &+4 \pi^2 \sqrt{1-\beta^2}
 + \frac{4 \pi^4} {3} \frac{1-\beta^2}{\beta} - 60 + \pi^2 \left(\frac{11}{2} -5 \log(2)\right) + \frac{1}{3}\zeta_3.
 \end{align}
$\chi_{11}$ is needed at $\mathcal O(\varepsilon^2)$.
 \begin{align}
    \chi_{11}(\beta,-2) &= -1  + \frac{2}{3}\beta^2 \nonumber \\
    \chi_{11}(\beta,-1) &= -\frac{11}{3} + \frac{14}{9}\beta^2 - 2 \left(1-\frac{2}{3}\beta^2\right) \hpl{-}{\beta} \nonumber \\
    \chi_{11}(\beta,0) &=
\left(\frac{20}{27}+\frac{7}{9} \pi^2\right) \beta^2 - \frac{98}{9} - \frac{\pi^2}{6} - 4 \left(1 - \frac{2}{3} \beta^2\right) \hpl{-,-}{\beta}  \nonumber \\ & +\left(-\frac{22}{3}+ \frac{28}{9} \beta^2\right)\hpl{-}{\beta}   + \frac{2}{3} \beta^2 \hpl{+,+}{\beta} \nonumber \\
    \chi_{11}(\beta,1) &= \frac{8}{3}\beta^2 \Bigg( \hpl{-,+,+}{\beta} + 2 \hpl{0,+,+}{\beta} - \frac{3}{4} \hpl{-,+}{\beta} \hpl{+}{\beta} \nonumber \\ &+ \frac{1}{4} \hpl{+}{\beta}^2 \hpl{-}{\beta}- \frac{3}{2}\hpl{0,+}{\beta} \hpl{+}{\beta}\Bigg)   - \frac{1-3 \beta^2}{9\beta} \hpl{+}{\beta}^3 - \frac{4}{9} (3 - 2\beta^2) \hpl{-}{\beta}^3  \nonumber \\ & + \left(\frac{2}{3} - 6 \beta^2\right) \zeta_3    + \frac{3+16\beta^2}{9} \hpl{+}{\beta}^2 - \frac{2}{9} (33 - 14\beta^2) \hpl{-}{\beta}^2 \nonumber \\
& + \frac{\pi^2}{9\beta} (-4 + 12 \beta^2 + 3\beta^3) \hpl{+}{\beta} + \frac{-588+40\beta^2- 3\pi^2 (3+\beta^2)}{27} \hpl{-}{\beta}\nonumber \\ &  -\pi^2 \beta^2 \left( \frac{10}{3} \hpl{0}{\beta} +\frac{10}{3} \hpl{1}{\sqrt{\frac{1-\beta}{1+\beta}}}+  2 \hpl{-1}{\sqrt{\frac{1-\beta}{1+\beta}}}\right)  + \frac{8}{3}\pi^2 \sqrt{1-\beta^2} \nonumber \\
& + \frac{\pi^2}{54} \Big(3 +206 \beta^2 -180 \beta^2 \log(2)\Big) - \frac{20}{81} (129 + 50 \beta^2) + \frac{50}{9} \beta^2 \zeta_3 \nonumber \\
\chi_{11}(\beta,2) &= \frac{1-3\beta^2}{3\beta} \Bigg\{ 10 \hpl{-,+,+,+}{\beta} + 20 \hpl{0,+,+,+}{\beta} - 10 \hpl{-,+,+}{\beta}\hpl{+}{\beta} \nonumber \\
&-20 \hpl{0,+,+}{\beta} \hpl{+}{\beta}
+ 6 \hpl{+}{\beta}^2 \hpl{0,+}{\beta} + 3 \hpl{+}{\beta}^2 \hpl{-,+}{\beta}
\nonumber \\ &  - \frac{2}{3} \hpl{-}{\beta} \hpl{+}{\beta}^3\Bigg\}   \nonumber \\ &+
\frac{8\beta^2}{3} \Bigg\{  \hpl{-,+,-,+}{\beta} + 4 \hpl{0,+,+,-}{\beta} + 4 \hpl{0,+,-,+}{\beta} + 4\hpl{0,+,0,+}{\beta} \nonumber \\
&+2 \hpl{-,+,+}{\beta}\hpl{-}{\beta} + 9 \hpl{0,0,+}{\beta} \hpl{+}{\beta} - \frac{9}{2} \hpl{0,+,-}{\beta} \hpl{+}{\beta} \nonumber \\ & - \frac{9}{8} \hpl{-,+,-}{\beta} \hpl{+}{\beta}\Bigg\} +  \beta^2 \hpl{+}{\beta} \hpl{-}{\beta} \Big( 4\hpl{0,+}{\beta} -  \hpl{-,+}{\beta}\Big) \nonumber \\
& -4 \beta^2 \hpl{-,+}{\beta} \hpl{0,+}{\beta} - \frac{7}{3} \beta^2 \hpl{-,+}{\beta}^2 - \frac{28}{3} \beta^2 \hpl{0,+}{\beta}^2 \nonumber \\
& - \frac{2}{9} (3-2\beta^2) \hpl{-}{\beta}^4 - \frac{1}{6} \beta^2 \hpl{+}{\beta}^4 + \frac{2}{3}\beta^2 \hpl{-}{\beta}^2 \hpl{+}{\beta}^2 \nonumber \\
 & + (3 + 16\beta^2) \Bigg\{\frac{16}{9} \hpl{0,+,+}{\beta}  + \frac{8}{9} \hpl{-,+,+}{\beta} - \frac{4}{3} \hpl{+}{\beta} \hpl{0,+}{\beta} \nonumber \\ & - \frac{2}{3} \hpl{+}{\beta} \hpl{-,+}{\beta}\Bigg\} -\frac{44}{9} \hpl{-}{\beta}^3 + 
 \frac{56}{27} \beta^2 \hpl{-}{\beta}^3 + 
 \frac{2}{3} \hpl{-}{\beta} \hpl{+}{\beta}^2 \nonumber \\ & + 
 \frac{32}{9} \beta^2 \hpl{-}{\beta} \hpl{+}{\beta}^2 - 
 \frac{4}{27\beta} \hpl{+}{\beta}^3 + 
 \frac{14}{9} \beta \hpl{+}{\beta}^3 \nonumber \\
&  -\frac{\pi^2 (16 - 48 \beta^2 + 9 \beta^3)}{9 \beta} \hpl{-, 
    +}{\beta}
-\frac{2 \pi^2 (16 - 48 \beta^2 + 9 \beta^3)}{9\beta} \hpl{0, 
    +}{\beta}  \nonumber \\ & + \frac{26}{3} \pi^2 \beta^2 \hpl{0}{\beta}^2
+ \Big(\pi^2\frac{-6 + 18 \beta^2 -13\beta^3}{18\beta} + 
   \frac{2}{27} (33 + 104 \beta^2) \Big) \hpl{+}{\beta}^2 \nonumber \\ 
& +
\frac{-1176 + 80 \beta^2 + 
   3 \pi^2 (-6 + 19 \beta^2)}{54}\hpl{-}{\beta}^2   -\frac{4 \pi^2 (-2 + 6\beta^2  + \beta^3)}{3\beta}\hpl{0}{\beta} 
\hpl{+}{\beta}
\nonumber \\ & +
\frac{10}{3} \pi^2 \beta^2 \hpl{0}{\beta} \hpl{-}{\beta}
-\frac{2 \pi^2 (-2 + 
    6 \beta^2  + 3\beta^3)}{9\beta} \hpl{-}{\beta} \hpl{+}{\beta} \nonumber \\
   & + \frac{\pi^2}{9} \Big(-21 + \beta^2 (-131 + 156 \log(2)) \Big) \hpl{0}{\beta}
 + \hpl{+}{\beta} \nonumber \\ & \times  \left[\frac{\pi^2}{54 \beta} (-32 - 9 \beta + 336 \beta^2 + 9 \beta^3) + \frac{20}{3 \beta} (1-3 \beta^2)\zeta_3 +\frac{4 \pi^2}{ 3\beta} \log(2)  (2- 6\beta^2 - \beta^3)\right]  \nonumber \\
&+ \left[ -\frac{57 - 19 \beta^2}{54} \pi^2 + \frac{10}{3} \beta^2 \pi^2 \log(2) + \frac{4}{9} (3-2\beta^2) \zeta_3  - \frac{40}{81} (129+50\beta^2)\right] \hpl{-}{\beta} \nonumber \\
& + \frac{16}{3} \pi^2 \sqrt{1-\beta^2} \hpl{-}{\beta} 
 + \frac{8}{9} \pi^2 \sqrt{1-\beta^2} (25-24 \log(2)) \nonumber \\
&- \frac{20}{3} \pi^2 \beta^2 \hpl{-2}{\sqrt{\frac{1-\beta}{1+\beta}}} + \frac{4\pi^2}{3\beta} (-4 + 12\beta^2 - 11 \beta^3) \hpl{2}{\sqrt{\frac{1-\beta}{1+\beta}}} \nonumber \\
&+ \frac{64}{3} \pi^2 \beta^2 \hpl{-1,1}{\sqrt{\frac{1-\beta}{1+\beta}}} -4 \pi^2 \beta^2 \hpl{-1}{\sqrt{\frac{1-\beta}{1+\beta}}}\hpl{1}{\sqrt{\frac{1-\beta}{1+\beta}}} \nonumber \\
&+ 2\pi^2 \beta^2 \hpl{-1}{\sqrt{\frac{1-\beta}{1+\beta}}}^2 - \frac{26}{3} \pi^2 \beta^2 \hpl{1}{\sqrt{\frac{1-\beta}{1+\beta}}}^2  \nonumber \\
&+ \frac{\pi^2}{9} \hpl{1}{\sqrt{\frac{1-\beta}{1+\beta}}} \left( -21 -131 \beta^2 - 48 \beta^2 \hpl{-}{\beta} + 48 \beta^2 \log(16) \right) \nonumber \\
&+ \frac{\pi^2}{9} \hpl{-1}{\sqrt{\frac{1-\beta}{1+\beta}}} \left( -27 -125 \beta^2 - 48 \beta^2 \hpl{-}{\beta} + 48 \beta^2 \log(16) \right) \nonumber \\
&+ \frac{960 -21 \beta - 2880 \beta^2 + 2174 \beta^3}{1080 \beta} \pi^4 + \frac{2}{27}\left(33-14\beta^2\right) \zeta_3 - \frac{8}{243} (2991 + 2606 \beta^2)  \nonumber \\ &+ \pi^2 \Bigg[\frac{26}{3} \log^2(2) \beta^2 -\frac{189 + 1179 \beta^2}{81} \log(2) + \frac{249 + 1258 \beta^2}{81}\Bigg]. 
 \end{align}

\subsection{$\varphi_{13}$}

$\varphi_{13}$ is a standard relativistic integral. We find
\begin{align}
    \varphi_{13} &= (1-\beta^2)^{1-2\varepsilon} \Bigg(\frac{3}{2} \frac{1}{\varepsilon^2}
    + \frac{17}{4} \frac{1}{\varepsilon} + \frac{59}{8} + \frac{\pi^2}{4} + \varepsilon \left(\frac{65}{16} + \frac{49}{24} \pi^2 - \zeta_{3} \right) \nonumber \\
    &+ \varepsilon^2 \left(-\frac{1117}{32} + \frac{7}{240} \pi^4 + \left(\frac{475}{48} - 8 \log(2)\right) \pi^2  + \frac{151}{6} \zeta_3 \right)
    \Bigg).
\end{align}

\subsection{$\varphi_{14}$ and $\varphi_{15}$ }

We partially decouple the differential equations by using
\begin{equation}
    \varphi_{\pm} = \varphi_{14} \pm \frac{1}{1-\beta^2}\varphi_{15}.
\end{equation}
We therefore provide the master integrals in terms of $\varphi_{\pm}$. We need $\varphi_{\pm}$ at $\mathcal O(\varepsilon)$. We obtain
\begin{align}
    \varphi_-(\beta,-2) &= \frac{2 (1-2 \beta^2)}{(1-\beta^2)} \nonumber \\
    \varphi_-(\beta,-1) &= \frac{2 \beta (1 + \beta^2)}{(1-\beta^2)} \hpl{+}{\beta} + 4\frac{1-2\beta^2}{1-\beta^2} \hpl{-}{\beta} + \frac{7-25\beta^2}{2(1-\beta^2)}, \nonumber \\
\varphi_{-}(\beta,0) &= \frac{1}{1-\beta^2} \Bigg\{ -4 \hpl{+,+}{\beta} +4 \beta(1+\beta^2) \left( \hpl{+,-}{\beta}+  \frac{1}{2} \hpl{-,+}{\beta} - \hpl{0,+}{\beta}\right) \nonumber \\ & + 8 (1-2\beta^2) \hpl{-,-}{\beta} + 6 \beta (2+\beta^2) \hpl{+}{\beta} + (7 -25\beta^2) \hpl{-}{\beta}
\nonumber \\ &
- \frac{\pi^2}{3} (7 + 2 \beta^2) - \frac{17}{4} - \frac{109}{4}\beta^2\Bigg\} \nonumber  \\
\varphi_-(\beta,1) &= \frac{1}{1-\beta^2} \Bigg\{ 
 \beta (1+\beta^2) \Bigg[
8 \hpl{0,0,+}{\beta} -4 \hpl{0,-,+}{\beta}  - 8\hpl{0,+,-}{\beta} \nonumber \\ 
& -4 \hpl{-,0,+}{\beta}  + 2\hpl{-,-,+}{\beta} + 4 \hpl{-,+,-}{\beta} + 8 \hpl{+,-,-}{\beta}
\Bigg] \nonumber \\ & + 16 (1-2\beta^2) \hpl{-,-,-}{\beta} + 8 \hpl{0,+,+}{\beta} + 4 \hpl{-,+,+}{\beta} + 8 \hpl{+,0,+}{\beta} \nonumber \\ & -4 \hpl{+,-,+}{\beta} - 8 \hpl{+,+,-}{\beta} - \frac{5+2 \beta^2 + \beta^4}{2\beta} \hpl{+,+,+}{\beta} \nonumber \\
& + 6 \beta (2 + \beta^2) \Bigg[ \hpl{-,+}{\beta} + 2 \hpl{+,-}{\beta} -2 \hpl{0,+}{\beta}\Bigg]  + (14-50\beta^2) \hpl{-,-}{\beta}\nonumber \\ & - (19-\beta^2) \hpl{+,+}{\beta} +8 \pi^2 \hpl{0}{\beta} - 
 \frac{1}{6} \Big(51 + 327 \beta^2 + 
    4 \pi^2 (-5 + 
       2 \beta^2)\Big) \hpl{-}{\beta} \nonumber \\ & - \frac{\pi^2 (5 +  \beta^2) - 9 \beta^2 (17 + 4 \beta^2)}{3\beta} \hpl{+}{\beta} + 4\pi^2 \hpl{+}{\sqrt{1-\beta^2}} \nonumber \\
& - \frac{8 \pi^2}{3} (4-\beta^2) \sqrt{1-\beta^2}  +    
C_- + 14 \pi^2 - \frac{355 \beta^2}{8} - \frac{11 \pi^2 \beta^2}{4} -  8 \pi^2 \log(2) + \frac{8}{3} \beta^2 \zeta_3
\Bigg\}  
    \end{align}
and 
\begin{align}
    \varphi_+(\beta,-2) &= -\frac{2 (2-3 \beta^2)}{(1-\beta^2)} \nonumber  \\
        \varphi_+(\beta,-1) &= \frac{2 \beta (1 - 3\beta^2)}{(1-\beta^2)} \hpl{+}{\beta} - 4\frac{2-3\beta^2}{1-\beta^2} \hpl{-}{\beta} - \frac{9}{2} \frac{3-5\beta^2}{1-\beta^2}, \nonumber \\
        \varphi_+(\beta,0) &= -2 \frac{1-\beta^2}{\beta} \hpl{+,+,+}{\beta} + \frac{4\beta^2}{1-\beta^2} \hpl{+,+}{\beta} - 8 \frac{2-3\beta^2}{1-\beta^2} \hpl{-,-}{\beta}\nonumber \\ &+ \frac{4\beta (1-3\beta^2)}{1-\beta^2} \left( \hpl{+,-}{\beta}+ \frac{1}{2} \hpl{-,+}{\beta} - \hpl{0,+}{\beta} \right) \nonumber \\ &
        + \left(- \frac{4 \pi^2}{3}\frac{1-\beta^2}{\beta}  + \frac{2\beta (4 - 13 \beta^2)}{1-\beta^2}\right) \hpl{+}{\beta} - \frac{9 (3-5\beta^2)}{1-\beta^2} \hpl{-}{\beta} \nonumber \\
        &- \frac{2-11\beta^2}{3(1-\beta^2)}\pi^2 - \frac{9}{4} \frac{15 - 29 \beta^2}{1-\beta^2}, \nonumber \\
\varphi_+(\beta,1) & =  \frac{2 (1-\beta^2)}{\beta}  \Bigg\{ -2 \hpl{0, +, +, +}{\beta} - 
 3 \hpl{-, +, +, +}{\beta} + 
 2 \hpl{+, 0, +, +}{\beta} \nonumber \\ & + 
 \hpl{+, -, +, +}{\beta} + 
 2 \hpl{+, +, 0, +}{\beta} - 
 \hpl{+, +, -, +}{\beta} - 
 2 \hpl{+, +, +, -}{\beta} \Bigg\} \nonumber \\
 & + \frac{1}{1-\beta^2} \Bigg\{
  \beta (1 - 3 \beta^2) \Bigg[8 \hpl{0, 0, +}{\beta} - 4 \hpl{0, -, +}{\beta} - 8 \hpl{0, +, -}{\beta}   \nonumber \\
&  - 
 4 \hpl{-, 0, +}{\beta} + 
 2 \hpl{-, -, +}{\beta} + 
 4 \hpl{-, +, -}{\beta} + 
 8 \hpl{+, -, -}{\beta}
  \Bigg] \nonumber \\
& - 16( 2 - 3 \beta^2) \hpl{-,-,-}{\beta}
 - \frac{7-18 \beta^2+ 3 \beta^4}{2\beta} \hpl{+,+,+}{\beta} \nonumber \\ & 
 -4 \beta^2 \Big(2 \hpl{0, +, +}{\beta} + 
   \hpl{-, +, +}{\beta} + 
   2 \hpl{+, 0, +}{\beta} - 
   \hpl{+, -, +}{\beta}\nonumber \\ &  - 
   2 \hpl{+, +, -}{\beta}\Big)
+  2 \beta (4-13\beta^2) \Bigg[ \hpl{-,+}{\beta} + 2 \hpl{+,-}{\beta} -2 \hpl{0,+}{\beta}\Bigg] \nonumber \\ & -18 (3-5\beta^2) \hpl{-,-}{\beta} - (1-19\beta^2) \hpl{+,+}{\beta}  \Bigg\} \nonumber \\ & - 4 \pi^2\frac{1-\beta^2}{3 \beta} \Bigg(2 \hpl{0,+}{\beta} + 3 \hpl{-,+}{\beta} -3 \hpl{+,0}{\beta} - \hpl{+,-}{\beta}\Bigg) \nonumber \\
& - 8 \pi^2 \frac{\beta^2}{1-\beta^2} \hpl{0}{\beta} - 
\frac{405 - 783 \beta^2 + 4 \pi^2 (2 + \beta^2)}{6 (1-\beta^2)} \hpl{-}{\beta} \nonumber \\
& - \frac{\pi^2 (-226 + 372 \beta^2 - 242 \beta^4) + 
 3 (-455 + 510 \beta^2 + 953 \beta^4) }{48 \beta (1 - \beta^2)} \hpl{+}{\beta} \nonumber \\
& - \frac{1-\beta^2}{6\beta} \Big(-3 C_- + 8 \pi^2 (-4 +3 \log(2)) -4 \zeta_3\Big)  \hpl{+}{\beta} - \frac{\beta^2}{1-\beta^2} C_- \nonumber \\
& + \frac{1}{1-\beta^2} \left[ \frac{8}{3} (1-2\beta^2) \zeta_3 + \pi^2 \left(-\frac{17}{4} + \beta^2 (8 \log(2) - 7)\right) - \frac{585}{8} + \frac{235}{2}\beta^2\right] \nonumber \\
& + \frac{2 \pi^2 (1-\beta^2)}{\beta} \left( \hpl{+}{\beta} \hpl{+}{\sqrt{1-\beta^2}} -4 \hpl{+,0}{\sqrt{\frac{1+\beta}{1-\beta}}}\right) \nonumber \\
& - \frac{4 \pi^2\beta^2 }{1-\beta^2} \hpl{+}{\sqrt{1-\beta^2}} - \frac{2 \pi^4 (1-\beta^2)}{\beta} + \frac{8 \pi^2 (1+ 2\beta^2)}{ 3\sqrt{1-\beta^2} }.
\end{align}
The integration constant $C_-$ is given by
\begin{equation}
    C_- = - \frac{455}{8} - \frac{99}{4} \pi^2 + 24\pi^2 \log(2) + \frac{80}{3} \zeta_3
\end{equation}

\subsection{Real-virtual}
\label{sec:RVmasters}

In this section we set $m_e=1$. We use the photon momentum $\ell$, with $v\cdot\ell=|\vec\ell|$, and
\begin{equation}
P=p_e\cdot\ell=E_e|\vec\ell|(1-\beta y),\qquad s=2P,\qquad \omega=E_e+|\vec\ell|,\qquad M=\sqrt{\omega^2-1},
\end{equation}
$|\vec q|=\sqrt{M^2-s}$ with $\vec q=\vec p_e+\vec\ell$, and the rapidities $\cosh\theta_E=E_e$ and $\cosh\theta_\omega=\omega$, so that $\Lam=2\theta_E$. The integral families are
\begin{equation}
I^{(\eta)}[a_1,a_2,a_3,a_4]=e^{\gamma_E\varepsilon}\!\int\!\frac{d^Dk}{i\pi^{D/2}}\,\frac{1}{(\eta\,v\cdot k+i0)^{a_1}(k^2)^{a_2}\,D_3^{a_3}\,D_4^{a_4}},
\end{equation}
where $D_3=(k+p_e)^2-1$ and $D_4=(k+p_e+\ell)^2-1$. Here $\eta=+1$ ($\eta=-1$) for the static propagator of the final (initial) nucleus; we label the two families $(f)$ and $(i)$. All propagators carry $+i0$. The masters are
\begin{gather}
g_1=I[0,0,1,0],\quad g_2=I[1,0,1,0],\quad g_3=I[1,0,0,1],\quad g_4=I[0,1,0,1],\nonumber\\
g_5=I[1,1,0,1],\quad g_6=I[1,0,1,1],\quad g_7=I[0,1,1,1],\quad g_8=I[1,1,1,1],
\end{gather}
and $g_1$, $g_4$, $g_7$ are the same in both families. We find

\allowdisplaybreaks[1]
\begin{align}
g_1&=\frac1\varepsilon+1+\varepsilon\Big(1+\frac{\pi^2}{12}\Big),\\
g_2^{(f)}&=E_e\Big[-\frac2\varepsilon-4+2\beta\Lam+\varepsilon\Big(-8+4\beta\Lam+2\beta T_\beta-\frac{\pi^2}{6}\Big)\Big],\\
g_2^{(i)}&=-g_2^{(f)}+4\pi i\,E_e\beta\Big[1+\varepsilon\big(2+i\pi-2\log(2E_e\beta)\big)\Big],\\
g_3^{(f)}&=-\frac{2\omega}{\varepsilon}-4\omega+4M\theta_\omega,\\
g_3^{(i)}&=\frac{2\omega}{\varepsilon}+4\omega-4M\theta_\omega+4\pi i M,\\
g_4&=\frac1\varepsilon+2-\frac{s}{1+s}\big(\log s-i\pi\big),\\
g_5^{(f)}&=-\frac1\omega\sum_{c=\pm|\vec q|/\omega}\big[\Psi(1,c)-\Psi(-1,c)\big]-\frac{2\pi i}{|\vec q|}\arctanh\frac{|\vec q|}{\omega},\\
g_5^{(i)}&=-g_5^{(f)}-\frac{4\pi i}{|\vec q|}\arctanh\frac{|\vec q|}{M},\\
g_6^{(f)}&=-\frac{\theta_\omega^2-\theta_E^2}{|\vec\ell|},\\
g_6^{(i)}&=\frac{\theta_\omega^2-\theta_E^2}{|\vec\ell|}-2\pi i\,\frac{\theta_\omega-\theta_E}{|\vec\ell|},\\
g_7&=\frac1s\Big[\frac{\pi^2}{3}+\Li\Big(\frac{1}{1+s}\Big)+\frac12\big(\log(1+s)-i\pi\big)^2\Big],\\
g_8^{(f)}&=\frac1s\Big[\frac{\Lam}{2E_e\beta\,\varepsilon}+\frac{T_\beta}{2E_e\beta}-g_5^{(f)}+4\sum_jc_j\,G_j\Big],\\
g_8^{(i)}&=\frac1s\Big[\frac{2\pi i-\Lam}{2E_e\beta\,\varepsilon}-\frac{T_\beta+2\pi^2}{2E_e\beta}-\frac{2\pi i}{E_e\beta}\log\big(2E_e^2\beta(1-\beta y)\big)-g_5^{(i)}\nonumber\\
&\hspace{6cm}+4\sum_jc_j\Big(G_j-i\pi\log\Big|\frac{a_+-r_j}{a_--r_j}\Big|\Big)\Big],
\end{align}

where $g_1$ and $g_2$ are given to the order needed, and the other masters at $\mathcal O(\varepsilon^0)$. In $g_5$,
\begin{equation}
\Psi(a,c)=\frac1c\,\Re\Big[\log\Big(1-\frac ac\Big)\log\Big(1+\frac{c\,\omega}{M}\Big)-\Li\Big(\frac{a(M+c\,\omega)}{M(a-c)}\Big)+\Li\Big(\frac{a}{a-c}\Big)\Big].
\end{equation}
In $g_8$, the sum runs over $r_j\in-\eta\,\{e^{\pm\theta_E},\,\omega\pm|\vec q|\}$, with $a_\pm=-\eta\,e^{\pm\theta_\omega}$,
\begin{equation}
c_j=\frac{P+\eta\,r_j|\vec\ell|}{\prod_{k\neq j}(r_j-r_k)},\qquad
G_j=\sum_\pm\Phi(a_\pm,r_j)+(\log2P-i\pi)\log|r_j|,
\end{equation}
\begin{equation}
\Phi(a,b)=-\frac12\log^2|a-b|+\kappa-\log|a|\log\Big|\frac{b}{a-b}\Big|-\Re\,\Li\Big(\frac{a}{a-b}\Big),
\end{equation}
and $\kappa=\pi^2/3$ for $b>a$, $\kappa=-\pi^2/6$ for $b<a$.

\section{Ancillary files}
\label{app:ancillary}

The results of this paper are provided as a Python package, \texttt{alpha2num}, in the ancillary files. It requires
Python 3 with \texttt{numpy}, \texttt{scipy} and \texttt{mpmath} (and \texttt{matplotlib} for the figures); no
compilation or installation is needed. All functions use units $m_e=1$. The kinematics is specified by the electron
velocity $\beta$ and by $\bar E = E_0 - E_e$; the renormalization scale $\bar\mu$ is the $\overline{\rm MS}$ scale of
$\alpha$ with $n_\ell=1$. The coefficients refer to the decomposition of Eqs.~\eqref{eq:factorized} and of
Sec.~\ref{sec:tree}: $f^{(1)}$, $f^{(2)}$, $g^{(1)}$, $a^{(1)}$, $g^{(2)}$, $a^{(2)}$, $h^{(2)}$, $b^{(2)}$, with the
odd powers of $Z$ carrying the sign of $\beta^\mp$ decays; $a$ is the idealized $\beta$-$\nu$ correlation.

\paragraph{Spectral functions.} The function \texttt{alpha2} returns all coefficients at a given point:
\begin{verbatim}
from alpha2 import alpha2
r = alpha2(beta=0.6, Ebar=2.0, mubar=1.0, decay='beta-', precision='standard')
r['alpha^1 Z^0']     # {'g': g1, 'a': a1}
r['alpha^1 Z^1']     # {'F': f1}          (sign of the decay included)
r['alpha^2 Z^2']     # {'F': f2}
r['alpha^2 Z^1']     # {'g': g2, 'a': a2}
r['alpha^2 Z^0']     # {'g': h2, 'a': b2}
\end{verbatim}
The same is obtained from the command line with \texttt{python3 alpha2.py 0.6 2.0 1.0}. The analytic parts
($g^{(1)},a^{(1)},f^{(1,2)},g^{(2)},a^{(2)}$, the virtual--virtual and soft contributions to $h^{(2)}$, $b^{(2)}$, and
their full $\bar\mu$ dependence) are evaluated exactly; the hard real--virtual remainder, the hard double-real emission
and the $e^+e^-$ pair contribution are integrated numerically. One point takes a few seconds (about ten seconds for
$\beta<0.45$, where the coefficients of the real--virtual integrand are combined in multiple-precision arithmetic).
With \texttt{precision='standard'} the numerical uncertainty on $h^{(2)}$ and $b^{(2)}$ is about $10^{-6}$ in absolute
value for $\beta\lesssim 0.99$, and about $10^{-6}$ in relative terms closer to $\beta=1$; \texttt{precision='high'}
uses finer grids and can be used to check it. The option \texttt{numerics=False}
returns only the analytic parts. For example, at $\beta=0.6$, $\bar E=2m_e$ and $\bar\mu=m_e$ one finds
$h^{(2)}=-0.07789$ and $b^{(2)}=-0.31337$.

\paragraph{Individual contributions.} The function \texttt{sectors} returns the $Z^0$ parts of the four contributions of
Eq.~\eqref{eq:pieces}, i.e.\ the poles $P_{X,2}$, $P_{X,1}$ and the finite parts $F_X$, for $g$ and for $a$, in units of
$(\alpha/4\pi)^2$, at any $\beta$, $\bar E$ and $\bar\mu$:
\begin{verbatim}
from sectors import sectors
s = sectors(beta=0.6, Ebar=2.0, mubar=1.0)
s['VV']['g']    # (P_VV,2, P_VV,1, F_VV) for g ;  s['VV']['a'] for a
s['RV'], s['RR'], s['ee']              # same for RV, RR and e+e-
\end{verbatim}
At $\beta=0.6$, $\bar E=2m_e$ and $\bar\mu=m_e$ the finite parts for $g$ are $F_{\rm VV}=12.4999$, $F_{\rm RV}=-23.6613$,
$F_{\rm RR}=-1.1387$ and $F_{e^+e^-}=0$, which add up to $16\pi^2 h^{(2)}$. The finite parts are computed at
$\bar\mu=m_e$ and evolved analytically. With $L_\mu=\log(\bar\mu^2/m_e^2)$,
\begin{align}
F_{\rm VV}(\bar\mu) &= F_{\rm VV} + L_\mu\Big[\Big(\frac53+2S_0\Big)(v_0-4)-16\gamma_1\Big] + L_\mu^2\Big[\frac52+S_0^2+\frac52 S_0\Big],\nonumber\\
F_{\rm RV}(\bar\mu) &= F_{\rm RV} + L_\mu\Big[2P_{{\rm RV},1}+\frac53 R_0\Big] - L_\mu^2\Big[2S_0^2+\frac52 S_0\Big],\nonumber\\
F_{\rm RR}(\bar\mu) &= F_{\rm RR} + 2L_\mu P_{{\rm RR},1} + L_\mu^2 S_0^2,\qquad F_{e^+e^-}(\bar\mu)=F_{e^+e^-},
\end{align}
where $F_X$ and $P_{X,1}$ on the right-hand side are evaluated at $\bar\mu=m_e$, $R_0=-S_1+2S_0\log(\bar E/m_e)+2J_0$,
$\gamma_1$ is given in Eq.~\eqref{eq:gVRGE} with $\tilde n=1$, and $v_0$, $J_0$ are the $g$ or $a$ projections. RR carries an
overall factor $(\bar\mu/m_e)^{4\varepsilon}$, while RV contains in addition the one-loop counterterms multiplied by the
one-photon emission. The sum of the four contributions reproduces the $\bar\mu$ dependence of $h^{(2)}$ and $b^{(2)}$,
VV remains independent of $\bar E$, and the $L_\mu$ terms of VV plus the soft contributions reproduce those of the
closed form of $h^{(2)}_{\rm VV+S}$. The $Z$ and $Z^2$ parts of VV and RV are not split by \texttt{sectors}; their sums
are given by \texttt{alpha2}.

\paragraph{Nuclei and phase-space averages.} The file \texttt{nuclei.py} contains the electron-capture $\mathcal Q$
values and the charges of the superallowed emitters, and the neutron endpoint energy. The script \texttt{spectra.py}
evaluates the spectral functions of each emitter on a grid in the electron energy and writes them, together with their
phase-space averages, to the folder \texttt{spectra}; the values used in this paper are included. The quantities
$\overline P$ and $\overline A$ of Sec.~\ref{sec:pheno}, Tables~\ref{tab:Pbar} and \ref{tab:Abar} and
Figs.~\ref{fig:pbar} and \ref{fig:abar} are reproduced with
\begin{verbatim}
python3 pbar.py consistent        # Pbar, Abar at mu_ext = E0, 2E0, 4E0
python3 plot_pbar.py              # figures
python3 make_tables.py consistent # LaTeX tables
\end{verbatim}
The module \texttt{pbar.py} contains the evolution of $C_{\rm eff}^{(g_V)}$ and $g_V$, the matching at $\mu_\pi$ and the
input value of $g_V$; the scales, the order of the running and the set of nuclei can be changed there.

\paragraph{Proton-recoil migration.} The folder \texttt{recoil} contains the calculation of Sec.~\ref{sec:recoil}.
It uses the same squared amplitudes as \texttt{alpha2} and needs, in addition, \texttt{sympy} (version 1.11 or later).
The command
\begin{verbatim}
python3 recoil/run_recoil2.py 0.6431 1.2236 16 t02   # beta, Ebar, RV grid, tag
\end{verbatim}
computes the migration $\Delta_n$ at one electron energy, for the Fermi and Gamow--Teller integrands separately, at
$\mathcal O(\alpha)$ and $\mathcal O(\alpha^2)$, with the $Z^0$ and $Z^1$ terms kept apart. It returns the content of
the 20 bins in $c^*\in[-1,1]$, of the region $c^*<-1$, and the first two moments, together with the $1/\varepsilon$ poles
of the RV and single-soft RR terms, which cancel bin by bin. One point takes about six minutes. The results at the
16 electron energies used in this paper, and at $x=0.2$ and $0.8$, are included in \texttt{recoil/neutron\_grid}, which
also contains the scripts for the fits at fixed $E_e$ and over the full spectrum (Table~\ref{tab:recoil}). The script
\texttt{recoil/make\_recoil\_plots.py} reproduces Fig.~\ref{fig:recoilspec}. The $\mathcal O(\alpha)$ benchmark against
Fig.~6a of Ref.~\cite{Gluck:2022ogz} is reproduced by \texttt{recoil/gluck\_fig6.py}.

\bibliographystyle{JHEP} 
\bibliography{biblio}

\end{document}